\pdfoutput=1
\documentclass[10pt,letterpaper]{article}

\usepackage{mathrsi_report}
\renewcommand{\mrsirunningtitle}{251 Improved Lower Bounds on Binary Linear Codes}
\hypersetup{
  pdftitle={Improved Lower Bounds on Binary Linear Codes via Graded Construction X, Parity Extensions, and Shared-Check Puncturing},
  pdfauthor={Zuhao Zhang, Ruofeng Yang, Haitong Ma, Rasul Tutunov, Dimitris Tsaras, Zhinuo Zhou, Haitham Bou Ammar, Qiaosheng Zhang, Jun Wang, Shuai Li}
}
\newcommand{\F}{\mathbb{F}_2}
\newcommand{\wt}{\operatorname{wt}}
\newcommand{\cwt}{\omega}
\newcommand{\Short}{\operatorname{Short}}
\newcommand{\Punct}{\operatorname{Punct}}
\newcommand{\rank}{\operatorname{rank}}
\newcommand{\supp}{\operatorname{supp}}
\newcommand{\dopt}{d_2}
\newcommand{\Tr}{\operatorname{Tr}}
\newcommand{\Alt}{\operatorname{Alt}}
\newcommand{\Hull}{\operatorname{Hull}}
\newcommand{\hhull}{h_{\mathrm{hull}}}
\begin{document}
\newgeometry{left=1.02in, right=1.02in, top=0.52in, bottom=0.48in}
\thispagestyle{empty}
{\setlength{\parskip}{0pt}%
\noindent
\begin{minipage}[c]{0.55\linewidth}
  \raisebox{-0.30\height}{\includegraphics[height=0.80cm]{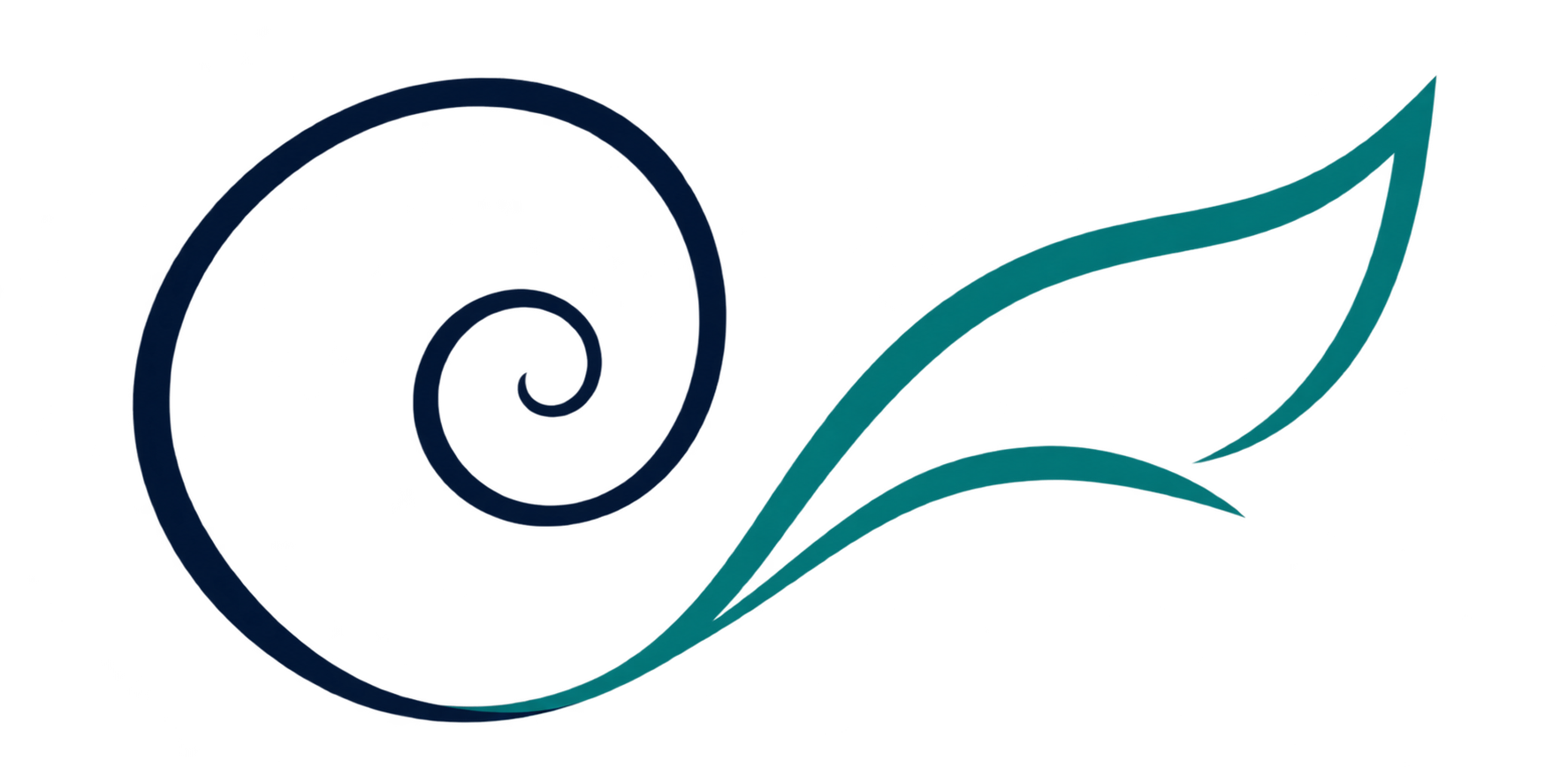}}%
  \hspace{6pt}%
  {\fontsize{14}{16}\selectfont\bfseries\color{mrsinavy}MathRSI}%
  \hspace{6pt}%
  \mrsibadge{MATH RESULT REPORT}
\end{minipage}%
\hfill
\begin{minipage}[c]{0.43\linewidth}
  \raggedleft
  {\footnotesize\color{mrsislate}December 2026}\\[1pt]
  {\footnotesize\href{https://github.com/lisresearchgroup/math-rsi}{\texttt{github.com/lisresearchgroup/math-rsi}}}
\end{minipage}\par
\vspace{3pt}
\noindent{\color{mrsinavy}\rule{0.68\linewidth}{1.5pt}}{\color{mrsiteal}\rule{0.32\linewidth}{1.5pt}}\par
\vspace{6pt}

{\raggedright
{\fontsize{16.4}{19.2}\selectfont\bfseries\boldmath\color{mrsinavy}
Improved Lower Bounds on Binary Linear Codes via Graded Construction~X, Parity Extensions, and Shared-Check Puncturing\par}
\vspace{3pt}
{\fontsize{11.0}{13.2}\selectfont\bfseries\boldmath\color{mrsiteal}
251 New Lower Bounds on $\dopt(n,k)$ ($72\le n\le 240$) and Four Exact Optimality Theorems\par}
\vspace{3.5pt}
{\normalsize\color{black}
Zuhao~Zhang, Ruofeng~Yang, Haitong~Ma, Rasul~Tutunov, Dimitris~Tsaras,\\
Zhinuo~Zhou, Haitham~Bou~Ammar, Qiaosheng~Zhang, Jun~Wang, and~Shuai~Li$^*$\par}
\vspace{2pt}
{\small\color{mrsislate}
$^*$Corresponding author: Shuai~Li (\texttt{shuaili@hku.hk}), The University of Hong Kong, Hong Kong, China, and Shanghai Innovation Institute, Shanghai, China.\\
Part of the SII MathRSI Research Program (\href{https://lisresearchgroup.github.io/math-rsi/}{\texttt{lisresearchgroup.github.io/math-rsi}}).\par}
}

\vspace{4.5pt}

\noindent\begin{minipage}{\linewidth}
  \centering
  \includegraphics[width=\linewidth]{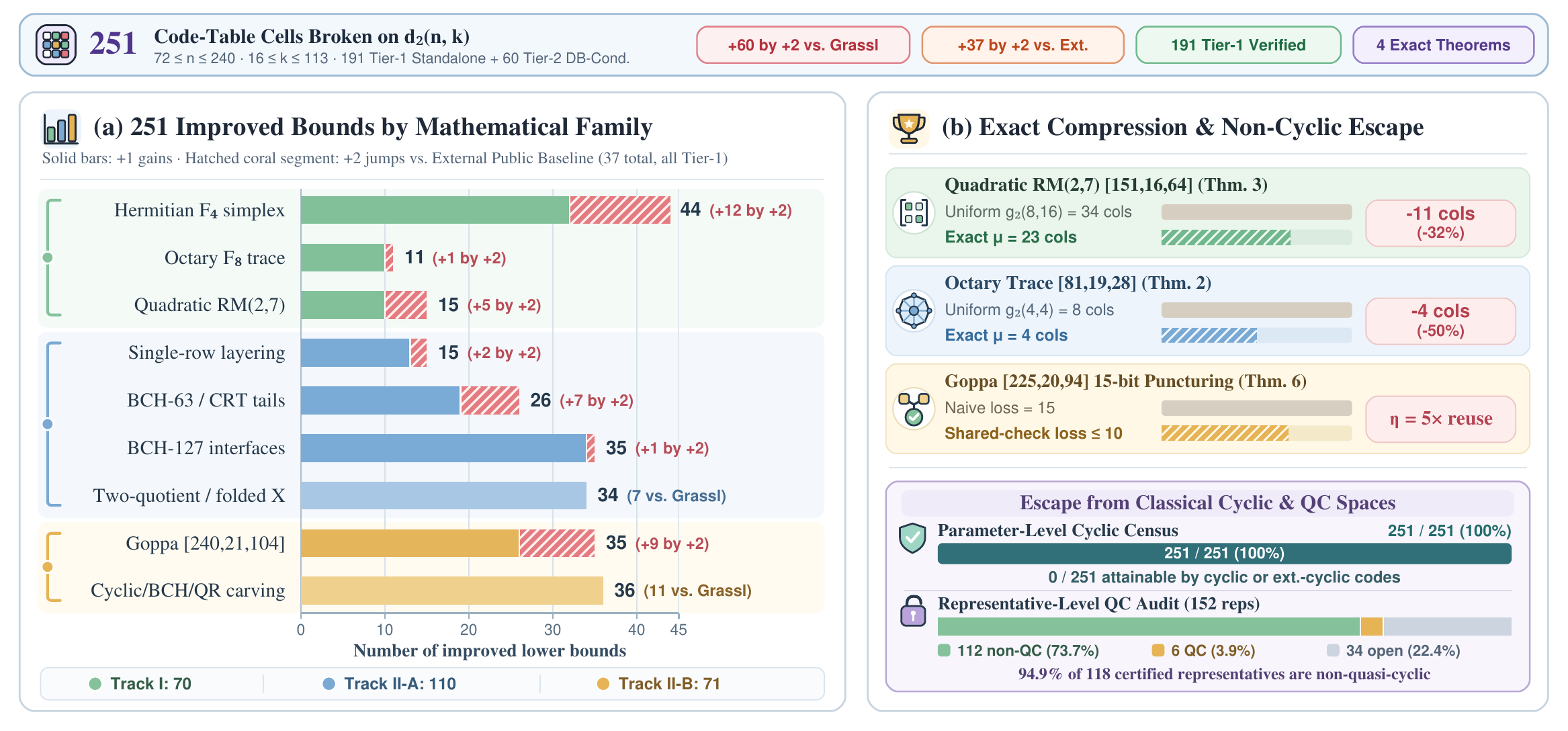}
  \vspace{-5pt}
  \captionof{figure}{Overview of all $251$ verified improved lower bounds on $\dopt(n,k)$ ($72\le n\le 240$; visual Record Wall on p.~2, full index in Appendix~\ref{app:all251}, Table~\ref{tab:all251}). (a)~Nine construction families ($70+110+71=251$; solid $+1$, hatched coral $+2$ vs.\ external baseline). (b)~Exact column compression ($\mu=23<34$, $\mu=4<8$), $5\times$ Goppa check reuse, and escape from cyclic ($0/251$) and quasi-cyclic ($112/152$ non-QC) codes.}
  \label{fig:family_breakdown}
\end{minipage}\par
\vspace{4.5pt}

\begin{mrsicard}[6pt]
{\fontsize{11.2}{12.8}\selectfont\bfseries\color{mrsinavy}Abstract}\\[2pt]
{\fontsize{9.2}{11.15}\selectfont
Determining the largest possible minimum distance $\dopt(n,k)$ of a binary linear $[n,k]$ code is a central open problem in coding theory. We establish \textbf{\boldmath $251$ verified improved lower bounds} on $\dopt(n,k)$ for $72\le n\le 240$ and $16\le k\le 113$ (visual Record Wall on p.~2; full $(n,k)$ ledger in Appendix~\ref{app:all251}). Compared with Grassl's code tables, $191$ bounds raise the best known minimum distance by $+1$ and $60$ raise it by $+2$; compared with a stricter propagated public baseline incorporating recent cyclic-code databases and search results, $214$ improve by $+1$ and $37$ improve by $+2$. Of these $251$ codes, $191$ are independently certified directly from explicit generator or parity-check matrices, while the remaining $60$ are explicitly constructed from parent codes whose distances are certified in Duplichan's published cyclic-code database.

\vspace{3.5pt}
Rather than collapsing structured code families to a single worst-case distance, we exploit direction-dependent metric structure along two complementary routes. First, on finite-field geometries---quaternary Hermitian codes, octary trace codes, and second-order Reed--Muller subcodes---we refine Construction~X by matching tail columns to exact coset weight deficits, yielding $70$ standalone bounds and two exact tail-length optimality theorems ($\mu=4$ vs.\ $8$ on an octary trace code; $\mu=23$ vs.\ $34$ on $\mathrm{RM}(2,7)$). Second, on classical cyclic, BCH, and Goppa codes, we combine syndrome-guided parity extensions with shared-check puncturing---using a single low-rank check to cap weight loss across multiple punctured blocks---yielding $181$ bounds and two exact maximal extension-length theorems on primitive BCH $[127,78,15]$ ($m=17$ and $m=15$).

\vspace{3.5pt}
Finally, we characterize the Euclidean hulls of the constructed codes and conduct a full structural census proving that none of the $251$ parameter triples can be achieved by any binary cyclic or extended-cyclic code, while $112$ of $152$ audited representatives are certified non-quasi-cyclic.
}
\end{mrsicard}
\vspace{3pt}
\noindent{\small\textbf{\color{mrsinavy}Keywords:} Binary linear codes, minimum distance lower bounds, Construction~X, Reed--Muller subcodes, BCH codes, Goppa codes, shared-check puncturing, Euclidean hull.\par}
}%
\clearpage
\clearpage
\newgeometry{left=0.48in, right=0.48in, top=0.42in, bottom=0.40in}
\thispagestyle{empty}
{\setlength{\parskip}{0pt}%
\noindent
\begin{minipage}[c]{0.44\linewidth}
  \raisebox{-0.28\height}{\includegraphics[height=0.44cm]{figures/mathrsi_logo.png}}%
  \hspace{5pt}%
  {\fontsize{11}{13}\selectfont\bfseries\color{mrsinavy}MathRSI}%
  \hspace{5pt}%
  \mrsibadge{251 VERIFIED RECORD WALL}
\end{minipage}%
\hfill
\begin{minipage}[c]{0.55\linewidth}
  \raggedleft
  {\scriptsize\color{mrsislate}Baselines: Grassl~\cite{grassl2007codetables} \& Propagated Public \texttt{Ext.}~\cite{duplichan2026database,seddas2026lincodeevolve,generalisedsi2026} (Frozen Dec.\ 8, 2026)}
\end{minipage}\par
\vspace{2.5pt}
\noindent{\color{mrsinavy}\rule{0.68\linewidth}{1.2pt}}{\color{mrsiteal}\rule{0.32\linewidth}{1.2pt}}\par
\vspace{3.5pt}

\noindent{\fontsize{12.8}{15.0}\selectfont\bfseries\boldmath\color{mrsinavy}Complete Visual Record Wall: All $251$ Improved Lower Bounds on $\dopt(n,k)$ ($72\le n\le 240$)}\\[1.5pt]
{\footnotesize\color{mrsislate}Grouped into $9$ construction families ($70$ Track~I finite-field $+$ $181$ Track~II cyclic/BCH/Goppa), ordered by $(n,k)$ within each block.}\par
\vspace{4pt}

\begin{mrsicard}[4.5pt]
\fontsize{7.5}{9.4}\selectfont
\textbf{\color{mrsinavy}Legend:}\enspace
\colorbox{mrsicrimbg}{\textbf{\boldmath\color{mrsicrim}{[}n,k{]}\; $d_G\,{\to}\,d$}} $= +2$ vs.\ \textbf{all} public baselines (\texttt{Ext.}; $37$ records, $100\%$ Tier-$1$)\quad$\cdot$\quad
\textbf{\boldmath\color{mrsinavy}{[}n,k{]}\; $d_G\,{\to}\,d$} $= +2$ vs.\ Grassl ($+1$ vs.\ \texttt{Ext.}; $23$ records, $60$ total $+2$ vs.\ Grassl)\quad$\cdot$\quad
$d^{\dagger} =$ Tier-$2$ conditional on Duplichan~\cite{duplichan2026database} ($60$ records; unmarked $= 191$ Tier-$1$ standalone).
\end{mrsicard}
\vspace{4.5pt}

\noindent
\begin{minipage}[t]{0.191\textwidth}
\setlength{\tabcolsep}{0pt}%
\renewcommand{\arraystretch}{1.05}%
\setlength{\fboxsep}{2.2pt}%
\fontsize{7.35}{8.5}\selectfont
\begin{tabular}{@{}p{0.51\linewidth}>{\raggedleft\arraybackslash}p{0.49\linewidth}@{}}
\cellcolor{bgnavy}\rule{0pt}{8.4pt}\hspace{3pt}\textbf{\color{mrsinavy}$[n,k]$} & \cellcolor{bgnavy}\textbf{\color{mrsinavy}$d_G\,{\to}\,d_{\mathrm{new}}$}\hspace{2pt} \\
\multicolumn{2}{@{}l@{}}{\colorbox{famHer}{\parbox{\dimexpr\linewidth-2\fboxsep\relax}{\rule{0pt}{6.7pt}\fontsize{6.85}{7.9}\selectfont\bfseries\boldmath\color{white}Hermitian $\mathbb{F}_4$ ($44$)}}}\\
\cellcolor{mrsizebra}\rule{0pt}{8.0pt}{\color{famHer}\vrule width 2.2pt}\hspace{2.5pt}{[}86,19{]} & \cellcolor{mrsizebra}28\hspace{1.2pt}$\to$\hspace{1.2pt}29\phantom{$^{\dagger}$}\hspace{2pt} \\
\cellcolor{mrsicrimbg}\rule{0pt}{8.0pt}{\color{famHer}\vrule width 2.2pt}\hspace{2.5pt}\textbf{\color{mrsicrim}{[}87,19{]}} & \cellcolor{mrsicrimbg}28\hspace{1.2pt}$\to$\hspace{1.2pt}\textbf{\color{mrsicrim}30}\phantom{$^{\dagger}$}\hspace{2pt} \\
\cellcolor{mrsizebra}\rule{0pt}{8.0pt}{\color{famHer}\vrule width 2.2pt}\hspace{2.5pt}{[}88,19{]} & \cellcolor{mrsizebra}29\hspace{1.2pt}$\to$\hspace{1.2pt}30\phantom{$^{\dagger}$}\hspace{2pt} \\
\cellcolor{white}\rule{0pt}{8.0pt}{\color{famHer}\vrule width 2.2pt}\hspace{2.5pt}{[}89,19{]} & \cellcolor{white}30\hspace{1.2pt}$\to$\hspace{1.2pt}31\phantom{$^{\dagger}$}\hspace{2pt} \\
\cellcolor{mrsicrimbg}\rule{0pt}{8.0pt}{\color{famHer}\vrule width 2.2pt}\hspace{2.5pt}\textbf{\color{mrsicrim}{[}90,19{]}} & \cellcolor{mrsicrimbg}30\hspace{1.2pt}$\to$\hspace{1.2pt}\textbf{\color{mrsicrim}32}\phantom{$^{\dagger}$}\hspace{2pt} \\
\cellcolor{white}\rule{0pt}{8.0pt}{\color{famHer}\vrule width 2.2pt}\hspace{2.5pt}{[}90,21{]} & \cellcolor{white}28\hspace{1.2pt}$\to$\hspace{1.2pt}29\phantom{$^{\dagger}$}\hspace{2pt} \\
\cellcolor{mrsizebra}\rule{0pt}{8.0pt}{\color{famHer}\vrule width 2.2pt}\hspace{2.5pt}{[}90,24{]} & \cellcolor{mrsizebra}26\hspace{1.2pt}$\to$\hspace{1.2pt}27\phantom{$^{\dagger}$}\hspace{2pt} \\
\cellcolor{white}\rule{0pt}{8.0pt}{\color{famHer}\vrule width 2.2pt}\hspace{2.5pt}{[}90,26{]} & \cellcolor{white}24\hspace{1.2pt}$\to$\hspace{1.2pt}25\phantom{$^{\dagger}$}\hspace{2pt} \\
\cellcolor{mrsizebra}\rule{0pt}{8.0pt}{\color{famHer}\vrule width 2.2pt}\hspace{2.5pt}{[}91,19{]} & \cellcolor{mrsizebra}31\hspace{1.2pt}$\to$\hspace{1.2pt}32\phantom{$^{\dagger}$}\hspace{2pt} \\
\cellcolor{white}\rule{0pt}{8.0pt}{\color{famHer}\vrule width 2.2pt}\hspace{2.5pt}{[}91,20{]} & \cellcolor{white}30\hspace{1.2pt}$\to$\hspace{1.2pt}31\phantom{$^{\dagger}$}\hspace{2pt} \\
\cellcolor{mrsizebra}\rule{0pt}{8.0pt}{\color{famHer}\vrule width 2.2pt}\hspace{2.5pt}{[}91,21{]} & \cellcolor{mrsizebra}29\hspace{1.2pt}$\to$\hspace{1.2pt}30\phantom{$^{\dagger}$}\hspace{2pt} \\
\cellcolor{white}\rule{0pt}{8.0pt}{\color{famHer}\vrule width 2.2pt}\hspace{2.5pt}{[}91,24{]} & \cellcolor{white}27\hspace{1.2pt}$\to$\hspace{1.2pt}28\phantom{$^{\dagger}$}\hspace{2pt} \\
\cellcolor{mrsizebra}\rule{0pt}{8.0pt}{\color{famHer}\vrule width 2.2pt}\hspace{2.5pt}{[}91,26{]} & \cellcolor{mrsizebra}25\hspace{1.2pt}$\to$\hspace{1.2pt}26\phantom{$^{\dagger}$}\hspace{2pt} \\
\cellcolor{white}\rule{0pt}{8.0pt}{\color{famHer}\vrule width 2.2pt}\hspace{2.5pt}{[}92,20{]} & \cellcolor{white}31\hspace{1.2pt}$\to$\hspace{1.2pt}32\phantom{$^{\dagger}$}\hspace{2pt} \\
\cellcolor{mrsizebra}\rule{0pt}{8.0pt}{\color{famHer}\vrule width 2.2pt}\hspace{2.5pt}{[}92,27{]} & \cellcolor{mrsizebra}24\hspace{1.2pt}$\to$\hspace{1.2pt}25\phantom{$^{\dagger}$}\hspace{2pt} \\
\cellcolor{white}\rule{0pt}{8.0pt}{\color{famHer}\vrule width 2.2pt}\hspace{2.5pt}{[}93,27{]} & \cellcolor{white}25\hspace{1.2pt}$\to$\hspace{1.2pt}26\phantom{$^{\dagger}$}\hspace{2pt} \\
\cellcolor{mrsizebra}\rule{0pt}{8.0pt}{\color{famHer}\vrule width 2.2pt}\hspace{2.5pt}{[}93,28{]} & \cellcolor{mrsizebra}24\hspace{1.2pt}$\to$\hspace{1.2pt}25\phantom{$^{\dagger}$}\hspace{2pt} \\
\cellcolor{white}\rule{0pt}{8.0pt}{\color{famHer}\vrule width 2.2pt}\hspace{2.5pt}{[}94,28{]} & \cellcolor{white}25\hspace{1.2pt}$\to$\hspace{1.2pt}26\phantom{$^{\dagger}$}\hspace{2pt} \\
\cellcolor{mrsizebra}\rule{0pt}{8.0pt}{\color{famHer}\vrule width 2.2pt}\hspace{2.5pt}{[}96,24{]} & \cellcolor{mrsizebra}28\hspace{1.2pt}$\to$\hspace{1.2pt}29\phantom{$^{\dagger}$}\hspace{2pt} \\
\cellcolor{white}\rule{0pt}{8.0pt}{\color{famHer}\vrule width 2.2pt}\hspace{2.5pt}{[}96,28{]} & \cellcolor{white}26\hspace{1.2pt}$\to$\hspace{1.2pt}27\phantom{$^{\dagger}$}\hspace{2pt} \\
\cellcolor{mrsizebra}\rule{0pt}{8.0pt}{\color{famHer}\vrule width 2.2pt}\hspace{2.5pt}{[}97,24{]} & \cellcolor{mrsizebra}29\hspace{1.2pt}$\to$\hspace{1.2pt}30\phantom{$^{\dagger}$}\hspace{2pt} \\
\cellcolor{mrsicrimbg}\rule{0pt}{8.0pt}{\color{famHer}\vrule width 2.2pt}\hspace{2.5pt}\textbf{\color{mrsicrim}{[}97,28{]}} & \cellcolor{mrsicrimbg}26\hspace{1.2pt}$\to$\hspace{1.2pt}\textbf{\color{mrsicrim}28}\phantom{$^{\dagger}$}\hspace{2pt} \\
\cellcolor{mrsicrimbg}\rule{0pt}{8.0pt}{\color{famHer}\vrule width 2.2pt}\hspace{2.5pt}\textbf{\color{mrsicrim}{[}98,28{]}} & \cellcolor{mrsicrimbg}26\hspace{1.2pt}$\to$\hspace{1.2pt}\textbf{\color{mrsicrim}28}\phantom{$^{\dagger}$}\hspace{2pt} \\
\cellcolor{white}\rule{0pt}{8.0pt}{\color{famHer}\vrule width 2.2pt}\hspace{2.5pt}{[}98,29{]} & \cellcolor{white}26\hspace{1.2pt}$\to$\hspace{1.2pt}27\phantom{$^{\dagger}$}\hspace{2pt} \\
\cellcolor{mrsicrimbg}\rule{0pt}{8.0pt}{\color{famHer}\vrule width 2.2pt}\hspace{2.5pt}\textbf{\color{mrsicrim}{[}99,28{]}} & \cellcolor{mrsicrimbg}26\hspace{1.2pt}$\to$\hspace{1.2pt}\textbf{\color{mrsicrim}28}\phantom{$^{\dagger}$}\hspace{2pt} \\
\cellcolor{mrsicrimbg}\rule{0pt}{8.0pt}{\color{famHer}\vrule width 2.2pt}\hspace{2.5pt}\textbf{\color{mrsicrim}{[}99,29{]}} & \cellcolor{mrsicrimbg}26\hspace{1.2pt}$\to$\hspace{1.2pt}\textbf{\color{mrsicrim}28}\phantom{$^{\dagger}$}\hspace{2pt} \\
\cellcolor{mrsizebra}\rule{0pt}{8.0pt}{\color{famHer}\vrule width 2.2pt}\hspace{2.5pt}{[}100,28{]} & \cellcolor{mrsizebra}27\hspace{1.2pt}$\to$\hspace{1.2pt}28\phantom{$^{\dagger}$}\hspace{2pt} \\
\cellcolor{mrsicrimbg}\rule{0pt}{8.0pt}{\color{famHer}\vrule width 2.2pt}\hspace{2.5pt}\textbf{\color{mrsicrim}{[}100,29{]}} & \cellcolor{mrsicrimbg}26\hspace{1.2pt}$\to$\hspace{1.2pt}\textbf{\color{mrsicrim}28}\phantom{$^{\dagger}$}\hspace{2pt} \\
\cellcolor{mrsizebra}\rule{0pt}{8.0pt}{\color{famHer}\vrule width 2.2pt}\hspace{2.5pt}{[}100,30{]} & \cellcolor{mrsizebra}26\hspace{1.2pt}$\to$\hspace{1.2pt}27\phantom{$^{\dagger}$}\hspace{2pt} \\
\cellcolor{white}\rule{0pt}{8.0pt}{\color{famHer}\vrule width 2.2pt}\hspace{2.5pt}{[}101,29{]} & \cellcolor{white}27\hspace{1.2pt}$\to$\hspace{1.2pt}28\phantom{$^{\dagger}$}\hspace{2pt} \\
\cellcolor{mrsicrimbg}\rule{0pt}{8.0pt}{\color{famHer}\vrule width 2.2pt}\hspace{2.5pt}\textbf{\color{mrsicrim}{[}101,30{]}} & \cellcolor{mrsicrimbg}26\hspace{1.2pt}$\to$\hspace{1.2pt}\textbf{\color{mrsicrim}28}\phantom{$^{\dagger}$}\hspace{2pt} \\
\cellcolor{mrsicrimbg}\rule{0pt}{8.0pt}{\color{famHer}\vrule width 2.2pt}\hspace{2.5pt}\textbf{\color{mrsicrim}{[}102,30{]}} & \cellcolor{mrsicrimbg}26\hspace{1.2pt}$\to$\hspace{1.2pt}\textbf{\color{mrsicrim}28}\phantom{$^{\dagger}$}\hspace{2pt} \\
\cellcolor{mrsizebra}\rule{0pt}{8.0pt}{\color{famHer}\vrule width 2.2pt}\hspace{2.5pt}{[}102,31{]} & \cellcolor{mrsizebra}26\hspace{1.2pt}$\to$\hspace{1.2pt}27\phantom{$^{\dagger}$}\hspace{2pt} \\
\cellcolor{white}\rule{0pt}{8.0pt}{\color{famHer}\vrule width 2.2pt}\hspace{2.5pt}{[}103,30{]} & \cellcolor{white}27\hspace{1.2pt}$\to$\hspace{1.2pt}28\phantom{$^{\dagger}$}\hspace{2pt} \\
\cellcolor{mrsicrimbg}\rule{0pt}{8.0pt}{\color{famHer}\vrule width 2.2pt}\hspace{2.5pt}\textbf{\color{mrsicrim}{[}103,31{]}} & \cellcolor{mrsicrimbg}26\hspace{1.2pt}$\to$\hspace{1.2pt}\textbf{\color{mrsicrim}28}\phantom{$^{\dagger}$}\hspace{2pt} \\
\cellcolor{white}\rule{0pt}{8.0pt}{\color{famHer}\vrule width 2.2pt}\hspace{2.5pt}{[}103,32{]} & \cellcolor{white}26\hspace{1.2pt}$\to$\hspace{1.2pt}27\phantom{$^{\dagger}$}\hspace{2pt} \\
\cellcolor{mrsizebra}\rule{0pt}{8.0pt}{\color{famHer}\vrule width 2.2pt}\hspace{2.5pt}{[}104,31{]} & \cellcolor{mrsizebra}27\hspace{1.2pt}$\to$\hspace{1.2pt}28\phantom{$^{\dagger}$}\hspace{2pt} \\
\cellcolor{mrsicrimbg}\rule{0pt}{8.0pt}{\color{famHer}\vrule width 2.2pt}\hspace{2.5pt}\textbf{\color{mrsicrim}{[}104,32{]}} & \cellcolor{mrsicrimbg}26\hspace{1.2pt}$\to$\hspace{1.2pt}\textbf{\color{mrsicrim}28}\phantom{$^{\dagger}$}\hspace{2pt} \\
\cellcolor{mrsizebra}\rule{0pt}{8.0pt}{\color{famHer}\vrule width 2.2pt}\hspace{2.5pt}{[}105,32{]} & \cellcolor{mrsizebra}27\hspace{1.2pt}$\to$\hspace{1.2pt}28\phantom{$^{\dagger}$}\hspace{2pt} \\
\cellcolor{white}\rule{0pt}{8.0pt}{\color{famHer}\vrule width 2.2pt}\hspace{2.5pt}{[}105,33{]} & \cellcolor{white}26\hspace{1.2pt}$\to$\hspace{1.2pt}27\phantom{$^{\dagger}$}\hspace{2pt} \\
\cellcolor{mrsicrimbg}\rule{0pt}{8.0pt}{\color{famHer}\vrule width 2.2pt}\hspace{2.5pt}\textbf{\color{mrsicrim}{[}106,33{]}} & \cellcolor{mrsicrimbg}26\hspace{1.2pt}$\to$\hspace{1.2pt}\textbf{\color{mrsicrim}28}\phantom{$^{\dagger}$}\hspace{2pt} \\
\cellcolor{white}\rule{0pt}{8.0pt}{\color{famHer}\vrule width 2.2pt}\hspace{2.5pt}{[}107,33{]} & \cellcolor{white}27\hspace{1.2pt}$\to$\hspace{1.2pt}28\phantom{$^{\dagger}$}\hspace{2pt} \\
\cellcolor{mrsizebra}\rule{0pt}{8.0pt}{\color{famHer}\vrule width 2.2pt}\hspace{2.5pt}{[}107,34{]} & \cellcolor{mrsizebra}26\hspace{1.2pt}$\to$\hspace{1.2pt}27\phantom{$^{\dagger}$}\hspace{2pt} \\
\cellcolor{white}\rule{0pt}{8.0pt}{\color{famHer}\vrule width 2.2pt}\hspace{2.5pt}{[}108,34{]} & \cellcolor{white}27\hspace{1.2pt}$\to$\hspace{1.2pt}28\phantom{$^{\dagger}$}\hspace{2pt} \\
\multicolumn{2}{@{}l@{}}{\colorbox{famOct}{\parbox{\dimexpr\linewidth-2\fboxsep\relax}{\rule{0pt}{6.7pt}\fontsize{6.85}{7.9}\selectfont\bfseries\boldmath\color{white}Octary $\mathbb{F}_8$ Trace ($11$)}}}\\
\cellcolor{mrsizebra}\rule{0pt}{8.0pt}{\color{famOct}\vrule width 2.2pt}\hspace{2.5pt}{[}79,20{]} & \cellcolor{mrsizebra}24\hspace{1.2pt}$\to$\hspace{1.2pt}25\phantom{$^{\dagger}$}\hspace{2pt} \\
\cellcolor{white}\rule{0pt}{8.0pt}{\color{famOct}\vrule width 2.2pt}\hspace{2.5pt}{[}80,19{]} & \cellcolor{white}26\hspace{1.2pt}$\to$\hspace{1.2pt}27\phantom{$^{\dagger}$}\hspace{2pt} \\
\cellcolor{mrsizebra}\rule{0pt}{8.0pt}{\color{famOct}\vrule width 2.2pt}\hspace{2.5pt}{[}80,20{]} & \cellcolor{mrsizebra}25\hspace{1.2pt}$\to$\hspace{1.2pt}26\phantom{$^{\dagger}$}\hspace{2pt} \\
\cellcolor{mrsicrimbg}\rule{0pt}{8.0pt}{\color{famOct}\vrule width 2.2pt}\hspace{2.5pt}\textbf{\color{mrsicrim}{[}81,19{]}} & \cellcolor{mrsicrimbg}26\hspace{1.2pt}$\to$\hspace{1.2pt}\textbf{\color{mrsicrim}28}\phantom{$^{\dagger}$}\hspace{2pt} \\
\cellcolor{mrsizebra}\rule{0pt}{8.0pt}{\color{famOct}\vrule width 2.2pt}\hspace{2.5pt}{[}82,19{]} & \cellcolor{mrsizebra}27\hspace{1.2pt}$\to$\hspace{1.2pt}28\phantom{$^{\dagger}$}\hspace{2pt} \\
\cellcolor{white}\rule{0pt}{8.0pt}{\color{famOct}\vrule width 2.2pt}\hspace{2.5pt}{[}82,20{]} & \cellcolor{white}26\hspace{1.2pt}$\to$\hspace{1.2pt}27\phantom{$^{\dagger}$}\hspace{2pt} \\
\cellcolor{mrsizebra}\rule{0pt}{8.0pt}{\color{famOct}\vrule width 2.2pt}\hspace{2.5pt}{[}83,20{]} & \cellcolor{mrsizebra}27\hspace{1.2pt}$\to$\hspace{1.2pt}28\phantom{$^{\dagger}$}\hspace{2pt} \\
\end{tabular}
\end{minipage}
\hfill
\begin{minipage}[t]{0.191\textwidth}
\setlength{\tabcolsep}{0pt}%
\renewcommand{\arraystretch}{1.05}%
\setlength{\fboxsep}{2.2pt}%
\fontsize{7.35}{8.5}\selectfont
\begin{tabular}{@{}p{0.51\linewidth}>{\raggedleft\arraybackslash}p{0.49\linewidth}@{}}
\cellcolor{bgnavy}\rule{0pt}{8.4pt}\hspace{3pt}\textbf{\color{mrsinavy}$[n,k]$} & \cellcolor{bgnavy}\textbf{\color{mrsinavy}$d_G\,{\to}\,d_{\mathrm{new}}$}\hspace{2pt} \\
\multicolumn{2}{@{}l@{}}{\colorbox{famOct!82}{\parbox{\dimexpr\linewidth-2\fboxsep\relax}{\rule{0pt}{6.7pt}\fontsize{6.85}{7.9}\selectfont\bfseries\boldmath\color{white}Octary $\mathbb{F}_8$ (cont.)}}}\\
\cellcolor{mrsizebra}\rule{0pt}{8.0pt}{\color{famOct}\vrule width 2.2pt}\hspace{2.5pt}{[}84,18{]} & \cellcolor{mrsizebra}28\hspace{1.2pt}$\to$\hspace{1.2pt}29\phantom{$^{\dagger}$}\hspace{2pt} \\
\cellcolor{white}\rule{0pt}{8.0pt}{\color{famOct}\vrule width 2.2pt}\hspace{2.5pt}{[}85,18{]} & \cellcolor{white}29\hspace{1.2pt}$\to$\hspace{1.2pt}30\phantom{$^{\dagger}$}\hspace{2pt} \\
\cellcolor{mrsizebra}\rule{0pt}{8.0pt}{\color{famOct}\vrule width 2.2pt}\hspace{2.5pt}{[}87,18{]} & \cellcolor{mrsizebra}30\hspace{1.2pt}$\to$\hspace{1.2pt}31\phantom{$^{\dagger}$}\hspace{2pt} \\
\cellcolor{white}\rule{0pt}{8.0pt}{\color{famOct}\vrule width 2.2pt}\hspace{2.5pt}{[}88,18{]} & \cellcolor{white}31\hspace{1.2pt}$\to$\hspace{1.2pt}32\phantom{$^{\dagger}$}\hspace{2pt} \\
\multicolumn{2}{@{}l@{}}{\colorbox{famRM}{\parbox{\dimexpr\linewidth-2\fboxsep\relax}{\rule{0pt}{6.7pt}\fontsize{6.85}{7.9}\selectfont\bfseries\boldmath\color{white}Quad.\ $\mathrm{RM}(2,7)$ ($15$)}}}\\
\cellcolor{mrsizebra}\rule{0pt}{8.0pt}{\color{famRM}\vrule width 2.2pt}\hspace{2.5pt}{[}140,16{]} & \cellcolor{mrsizebra}56\hspace{1.2pt}$\to$\hspace{1.2pt}57\phantom{$^{\dagger}$}\hspace{2pt} \\
\cellcolor{mrsicrimbg}\rule{0pt}{8.0pt}{\color{famRM}\vrule width 2.2pt}\hspace{2.5pt}\textbf{\color{mrsicrim}{[}141,16{]}} & \cellcolor{mrsicrimbg}56\hspace{1.2pt}$\to$\hspace{1.2pt}\textbf{\color{mrsicrim}58}\phantom{$^{\dagger}$}\hspace{2pt} \\
\cellcolor{mrsizebra}\rule{0pt}{8.0pt}{\color{famRM}\vrule width 2.2pt}\hspace{2.5pt}{[}142,16{]} & \cellcolor{mrsizebra}57\hspace{1.2pt}$\to$\hspace{1.2pt}58\phantom{$^{\dagger}$}\hspace{2pt} \\
\cellcolor{white}\rule{0pt}{8.0pt}{\color{famRM}\vrule width 2.2pt}\hspace{2.5pt}{[}143,16{]} & \cellcolor{white}58\hspace{1.2pt}$\to$\hspace{1.2pt}59\phantom{$^{\dagger}$}\hspace{2pt} \\
\cellcolor{mrsicrimbg}\rule{0pt}{8.0pt}{\color{famRM}\vrule width 2.2pt}\hspace{2.5pt}\textbf{\color{mrsicrim}{[}144,16{]}} & \cellcolor{mrsicrimbg}58\hspace{1.2pt}$\to$\hspace{1.2pt}\textbf{\color{mrsicrim}60}\phantom{$^{\dagger}$}\hspace{2pt} \\
\cellcolor{white}\rule{0pt}{8.0pt}{\color{famRM}\vrule width 2.2pt}\hspace{2.5pt}{[}145,16{]} & \cellcolor{white}59\hspace{1.2pt}$\to$\hspace{1.2pt}60\phantom{$^{\dagger}$}\hspace{2pt} \\
\cellcolor{mrsizebra}\rule{0pt}{8.0pt}{\color{famRM}\vrule width 2.2pt}\hspace{2.5pt}{[}147,16{]} & \cellcolor{mrsizebra}60\hspace{1.2pt}$\to$\hspace{1.2pt}61\phantom{$^{\dagger}$}\hspace{2pt} \\
\cellcolor{mrsicrimbg}\rule{0pt}{8.0pt}{\color{famRM}\vrule width 2.2pt}\hspace{2.5pt}\textbf{\color{mrsicrim}{[}148,16{]}} & \cellcolor{mrsicrimbg}60\hspace{1.2pt}$\to$\hspace{1.2pt}\textbf{\color{mrsicrim}62}\phantom{$^{\dagger}$}\hspace{2pt} \\
\cellcolor{mrsizebra}\rule{0pt}{8.0pt}{\color{famRM}\vrule width 2.2pt}\hspace{2.5pt}{[}149,16{]} & \cellcolor{mrsizebra}61\hspace{1.2pt}$\to$\hspace{1.2pt}62\phantom{$^{\dagger}$}\hspace{2pt} \\
\cellcolor{white}\rule{0pt}{8.0pt}{\color{famRM}\vrule width 2.2pt}\hspace{2.5pt}{[}150,16{]} & \cellcolor{white}62\hspace{1.2pt}$\to$\hspace{1.2pt}63\phantom{$^{\dagger}$}\hspace{2pt} \\
\cellcolor{mrsicrimbg}\rule{0pt}{8.0pt}{\color{famRM}\vrule width 2.2pt}\hspace{2.5pt}\textbf{\color{mrsicrim}{[}151,16{]}} & \cellcolor{mrsicrimbg}62\hspace{1.2pt}$\to$\hspace{1.2pt}\textbf{\color{mrsicrim}64}\phantom{$^{\dagger}$}\hspace{2pt} \\
\cellcolor{white}\rule{0pt}{8.0pt}{\color{famRM}\vrule width 2.2pt}\hspace{2.5pt}{[}152,16{]} & \cellcolor{white}63\hspace{1.2pt}$\to$\hspace{1.2pt}64\phantom{$^{\dagger}$}\hspace{2pt} \\
\cellcolor{mrsizebra}\rule{0pt}{8.0pt}{\color{famRM}\vrule width 2.2pt}\hspace{2.5pt}{[}158,16{]} & \cellcolor{mrsizebra}64\hspace{1.2pt}$\to$\hspace{1.2pt}65\phantom{$^{\dagger}$}\hspace{2pt} \\
\cellcolor{mrsicrimbg}\rule{0pt}{8.0pt}{\color{famRM}\vrule width 2.2pt}\hspace{2.5pt}\textbf{\color{mrsicrim}{[}159,16{]}} & \cellcolor{mrsicrimbg}64\hspace{1.2pt}$\to$\hspace{1.2pt}\textbf{\color{mrsicrim}66}\phantom{$^{\dagger}$}\hspace{2pt} \\
\cellcolor{mrsizebra}\rule{0pt}{8.0pt}{\color{famRM}\vrule width 2.2pt}\hspace{2.5pt}{[}160,16{]} & \cellcolor{mrsizebra}65\hspace{1.2pt}$\to$\hspace{1.2pt}66\phantom{$^{\dagger}$}\hspace{2pt} \\
\multicolumn{2}{@{}l@{}}{\colorbox{famLay}{\parbox{\dimexpr\linewidth-2\fboxsep\relax}{\rule{0pt}{6.7pt}\fontsize{6.85}{7.9}\selectfont\bfseries\boldmath\color{white}Coset Layering ($15$)}}}\\
\cellcolor{mrsizebra}\rule{0pt}{8.0pt}{\color{famLay}\vrule width 2.2pt}\hspace{2.5pt}{[}72,43{]} & \cellcolor{mrsizebra}10\hspace{1.2pt}$\to$\hspace{1.2pt}11\phantom{$^{\dagger}$}\hspace{2pt} \\
\cellcolor{mrsicrimbg}\rule{0pt}{8.0pt}{\color{famLay}\vrule width 2.2pt}\hspace{2.5pt}\textbf{\color{mrsicrim}{[}73,43{]}} & \cellcolor{mrsicrimbg}10\hspace{1.2pt}$\to$\hspace{1.2pt}\textbf{\color{mrsicrim}12}\phantom{$^{\dagger}$}\hspace{2pt} \\
\cellcolor{mrsizebra}\rule{0pt}{8.0pt}{\color{famLay}\vrule width 2.2pt}\hspace{2.5pt}{[}74,43{]} & \cellcolor{mrsizebra}11\hspace{1.2pt}$\to$\hspace{1.2pt}12\phantom{$^{\dagger}$}\hspace{2pt} \\
\cellcolor{white}\rule{0pt}{8.0pt}{\color{famLay}\vrule width 2.2pt}\hspace{2.5pt}{[}74,44{]} & \cellcolor{white}10\hspace{1.2pt}$\to$\hspace{1.2pt}11\phantom{$^{\dagger}$}\hspace{2pt} \\
\cellcolor{mrsizebra}\rule{0pt}{8.0pt}{\color{famLay}\vrule width 2.2pt}\hspace{2.5pt}{[}75,37{]} & \cellcolor{mrsizebra}14\hspace{1.2pt}$\to$\hspace{1.2pt}15\phantom{$^{\dagger}$}\hspace{2pt} \\
\cellcolor{mrsicrimbg}\rule{0pt}{8.0pt}{\color{famLay}\vrule width 2.2pt}\hspace{2.5pt}\textbf{\color{mrsicrim}{[}75,44{]}} & \cellcolor{mrsicrimbg}10\hspace{1.2pt}$\to$\hspace{1.2pt}\textbf{\color{mrsicrim}12}\phantom{$^{\dagger}$}\hspace{2pt} \\
\cellcolor{mrsizebra}\rule{0pt}{8.0pt}{\color{famLay}\vrule width 2.2pt}\hspace{2.5pt}{[}76,37{]} & \cellcolor{mrsizebra}15\hspace{1.2pt}$\to$\hspace{1.2pt}16\phantom{$^{\dagger}$}\hspace{2pt} \\
\cellcolor{white}\rule{0pt}{8.0pt}{\color{famLay}\vrule width 2.2pt}\hspace{2.5pt}{[}76,44{]} & \cellcolor{white}11\hspace{1.2pt}$\to$\hspace{1.2pt}12\phantom{$^{\dagger}$}\hspace{2pt} \\
\cellcolor{mrsizebra}\rule{0pt}{8.0pt}{\color{famLay}\vrule width 2.2pt}\hspace{2.5pt}{[}77,45{]} & \cellcolor{mrsizebra}11\hspace{1.2pt}$\to$\hspace{1.2pt}12\phantom{$^{\dagger}$}\hspace{2pt} \\
\cellcolor{white}\rule{0pt}{8.0pt}{\color{famLay}\vrule width 2.2pt}\hspace{2.5pt}{[}78,46{]} & \cellcolor{white}11\hspace{1.2pt}$\to$\hspace{1.2pt}12\phantom{$^{\dagger}$}\hspace{2pt} \\
\cellcolor{mrsizebra}\rule{0pt}{8.0pt}{\color{famLay}\vrule width 2.2pt}\hspace{2.5pt}{[}80,47{]} & \cellcolor{mrsizebra}11\hspace{1.2pt}$\to$\hspace{1.2pt}12\phantom{$^{\dagger}$}\hspace{2pt} \\
\cellcolor{white}\rule{0pt}{8.0pt}{\color{famLay}\vrule width 2.2pt}\hspace{2.5pt}{[}81,43{]} & \cellcolor{white}12\hspace{1.2pt}$\to$\hspace{1.2pt}13\phantom{$^{\dagger}$}\hspace{2pt} \\
\cellcolor{mrsizebra}\rule{0pt}{8.0pt}{\color{famLay}\vrule width 2.2pt}\hspace{2.5pt}{[}82,43{]} & \cellcolor{mrsizebra}13\hspace{1.2pt}$\to$\hspace{1.2pt}14\phantom{$^{\dagger}$}\hspace{2pt} \\
\cellcolor{white}\rule{0pt}{8.0pt}{\color{famLay}\vrule width 2.2pt}\hspace{2.5pt}{[}136,100{]} & \cellcolor{white}10\hspace{1.2pt}$\to$\hspace{1.2pt}11\phantom{$^{\dagger}$}\hspace{2pt} \\
\cellcolor{mrsizebra}\rule{0pt}{8.0pt}{\color{famLay}\vrule width 2.2pt}\hspace{2.5pt}{[}137,100{]} & \cellcolor{mrsizebra}11\hspace{1.2pt}$\to$\hspace{1.2pt}12\phantom{$^{\dagger}$}\hspace{2pt} \\
\multicolumn{2}{@{}l@{}}{\colorbox{famB63}{\parbox{\dimexpr\linewidth-2\fboxsep\relax}{\rule{0pt}{6.7pt}\fontsize{6.85}{7.9}\selectfont\bfseries\boldmath\color{white}BCH-$63$ / CRT ($26$)}}}\\
\cellcolor{mrsizebra}\rule{0pt}{8.0pt}{\color{famB63}\vrule width 2.2pt}\hspace{2.5pt}{[}75,45{]} & \cellcolor{mrsizebra}10\hspace{1.2pt}$\to$\hspace{1.2pt}11\phantom{$^{\dagger}$}\hspace{2pt} \\
\cellcolor{mrsicrimbg}\rule{0pt}{8.0pt}{\color{famB63}\vrule width 2.2pt}\hspace{2.5pt}\textbf{\color{mrsicrim}{[}76,45{]}} & \cellcolor{mrsicrimbg}10\hspace{1.2pt}$\to$\hspace{1.2pt}\textbf{\color{mrsicrim}12}\phantom{$^{\dagger}$}\hspace{2pt} \\
\cellcolor{mrsizebra}\rule{0pt}{8.0pt}{\color{famB63}\vrule width 2.2pt}\hspace{2.5pt}{[}76,46{]} & \cellcolor{mrsizebra}10\hspace{1.2pt}$\to$\hspace{1.2pt}11\phantom{$^{\dagger}$}\hspace{2pt} \\
\cellcolor{mrsicrimbg}\rule{0pt}{8.0pt}{\color{famB63}\vrule width 2.2pt}\hspace{2.5pt}\textbf{\color{mrsicrim}{[}77,46{]}} & \cellcolor{mrsicrimbg}10\hspace{1.2pt}$\to$\hspace{1.2pt}\textbf{\color{mrsicrim}12}\phantom{$^{\dagger}$}\hspace{2pt} \\
\cellcolor{mrsizebra}\rule{0pt}{8.0pt}{\color{famB63}\vrule width 2.2pt}\hspace{2.5pt}{[}77,47{]} & \cellcolor{mrsizebra}10\hspace{1.2pt}$\to$\hspace{1.2pt}11\phantom{$^{\dagger}$}\hspace{2pt} \\
\cellcolor{mrsicrimbg}\rule{0pt}{8.0pt}{\color{famB63}\vrule width 2.2pt}\hspace{2.5pt}\textbf{\color{mrsicrim}{[}78,47{]}} & \cellcolor{mrsicrimbg}10\hspace{1.2pt}$\to$\hspace{1.2pt}\textbf{\color{mrsicrim}12}\phantom{$^{\dagger}$}\hspace{2pt} \\
\cellcolor{mrsicrimbg}\rule{0pt}{8.0pt}{\color{famB63}\vrule width 2.2pt}\hspace{2.5pt}\textbf{\color{mrsicrim}{[}79,47{]}} & \cellcolor{mrsicrimbg}10\hspace{1.2pt}$\to$\hspace{1.2pt}\textbf{\color{mrsicrim}12}\phantom{$^{\dagger}$}\hspace{2pt} \\
\cellcolor{white}\rule{0pt}{8.0pt}{\color{famB63}\vrule width 2.2pt}\hspace{2.5pt}{[}79,48{]} & \cellcolor{white}10\hspace{1.2pt}$\to$\hspace{1.2pt}11\phantom{$^{\dagger}$}\hspace{2pt} \\
\cellcolor{mrsicrimbg}\rule{0pt}{8.0pt}{\color{famB63}\vrule width 2.2pt}\hspace{2.5pt}\textbf{\color{mrsicrim}{[}80,48{]}} & \cellcolor{mrsicrimbg}10\hspace{1.2pt}$\to$\hspace{1.2pt}\textbf{\color{mrsicrim}12}\phantom{$^{\dagger}$}\hspace{2pt} \\
\cellcolor{white}\rule{0pt}{8.0pt}{\color{famB63}\vrule width 2.2pt}\hspace{2.5pt}{[}80,49{]} & \cellcolor{white}10\hspace{1.2pt}$\to$\hspace{1.2pt}11\phantom{$^{\dagger}$}\hspace{2pt} \\
\cellcolor{mrsizebra}\rule{0pt}{8.0pt}{\color{famB63}\vrule width 2.2pt}\hspace{2.5pt}{[}81,48{]} & \cellcolor{mrsizebra}11\hspace{1.2pt}$\to$\hspace{1.2pt}12\phantom{$^{\dagger}$}\hspace{2pt} \\
\cellcolor{mrsicrimbg}\rule{0pt}{8.0pt}{\color{famB63}\vrule width 2.2pt}\hspace{2.5pt}\textbf{\color{mrsicrim}{[}81,49{]}} & \cellcolor{mrsicrimbg}10\hspace{1.2pt}$\to$\hspace{1.2pt}\textbf{\color{mrsicrim}12}\phantom{$^{\dagger}$}\hspace{2pt} \\
\cellcolor{mrsizebra}\rule{0pt}{8.0pt}{\color{famB63}\vrule width 2.2pt}\hspace{2.5pt}{[}81,50{]} & \cellcolor{mrsizebra}10\hspace{1.2pt}$\to$\hspace{1.2pt}11\phantom{$^{\dagger}$}\hspace{2pt} \\
\cellcolor{white}\rule{0pt}{8.0pt}{\color{famB63}\vrule width 2.2pt}\hspace{2.5pt}{[}82,44{]} & \cellcolor{white}12\hspace{1.2pt}$\to$\hspace{1.2pt}13\phantom{$^{\dagger}$}\hspace{2pt} \\
\cellcolor{mrsizebra}\rule{0pt}{8.0pt}{\color{famB63}\vrule width 2.2pt}\hspace{2.5pt}{[}82,49{]} & \cellcolor{mrsizebra}11\hspace{1.2pt}$\to$\hspace{1.2pt}12\phantom{$^{\dagger}$}\hspace{2pt} \\
\end{tabular}
\end{minipage}
\hfill
\begin{minipage}[t]{0.191\textwidth}
\setlength{\tabcolsep}{0pt}%
\renewcommand{\arraystretch}{1.05}%
\setlength{\fboxsep}{2.2pt}%
\fontsize{7.35}{8.5}\selectfont
\begin{tabular}{@{}p{0.51\linewidth}>{\raggedleft\arraybackslash}p{0.49\linewidth}@{}}
\cellcolor{bgnavy}\rule{0pt}{8.4pt}\hspace{3pt}\textbf{\color{mrsinavy}$[n,k]$} & \cellcolor{bgnavy}\textbf{\color{mrsinavy}$d_G\,{\to}\,d_{\mathrm{new}}$}\hspace{2pt} \\
\multicolumn{2}{@{}l@{}}{\colorbox{famB63!82}{\parbox{\dimexpr\linewidth-2\fboxsep\relax}{\rule{0pt}{6.7pt}\fontsize{6.85}{7.9}\selectfont\bfseries\boldmath\color{white}BCH-$63$ / CRT (cont.)}}}\\
\cellcolor{mrsicrimbg}\rule{0pt}{8.0pt}{\color{famB63}\vrule width 2.2pt}\hspace{2.5pt}\textbf{\color{mrsicrim}{[}82,50{]}} & \cellcolor{mrsicrimbg}10\hspace{1.2pt}$\to$\hspace{1.2pt}\textbf{\color{mrsicrim}12}\phantom{$^{\dagger}$}\hspace{2pt} \\
\cellcolor{white}\rule{0pt}{8.0pt}{\color{famB63}\vrule width 2.2pt}\hspace{2.5pt}{[}83,44{]} & \cellcolor{white}13\hspace{1.2pt}$\to$\hspace{1.2pt}14\phantom{$^{\dagger}$}\hspace{2pt} \\
\cellcolor{mrsizebra}\rule{0pt}{8.0pt}{\color{famB63}\vrule width 2.2pt}\hspace{2.5pt}{[}83,45{]} & \cellcolor{mrsizebra}12\hspace{1.2pt}$\to$\hspace{1.2pt}13\phantom{$^{\dagger}$}\hspace{2pt} \\
\cellcolor{white}\rule{0pt}{8.0pt}{\color{famB63}\vrule width 2.2pt}\hspace{2.5pt}{[}83,50{]} & \cellcolor{white}11\hspace{1.2pt}$\to$\hspace{1.2pt}12\phantom{$^{\dagger}$}\hspace{2pt} \\
\cellcolor{mrsizebra}\rule{0pt}{8.0pt}{\color{famB63}\vrule width 2.2pt}\hspace{2.5pt}{[}83,51{]} & \cellcolor{mrsizebra}10\hspace{1.2pt}$\to$\hspace{1.2pt}11\phantom{$^{\dagger}$}\hspace{2pt} \\
\cellcolor{white}\rule{0pt}{8.0pt}{\color{famB63}\vrule width 2.2pt}\hspace{2.5pt}{[}84,45{]} & \cellcolor{white}13\hspace{1.2pt}$\to$\hspace{1.2pt}14\phantom{$^{\dagger}$}\hspace{2pt} \\
\cellcolor{mrsizebra}\rule{0pt}{8.0pt}{\color{famB63}\vrule width 2.2pt}\hspace{2.5pt}{[}84,46{]} & \cellcolor{mrsizebra}12\hspace{1.2pt}$\to$\hspace{1.2pt}13\phantom{$^{\dagger}$}\hspace{2pt} \\
\cellcolor{white}\rule{0pt}{8.0pt}{\color{famB63}\vrule width 2.2pt}\hspace{2.5pt}{[}84,51{]} & \cellcolor{white}11\hspace{1.2pt}$\to$\hspace{1.2pt}12\phantom{$^{\dagger}$}\hspace{2pt} \\
\cellcolor{mrsizebra}\rule{0pt}{8.0pt}{\color{famB63}\vrule width 2.2pt}\hspace{2.5pt}{[}84,52{]} & \cellcolor{mrsizebra}10\hspace{1.2pt}$\to$\hspace{1.2pt}11\phantom{$^{\dagger}$}\hspace{2pt} \\
\cellcolor{white}\rule{0pt}{8.0pt}{\color{famB63}\vrule width 2.2pt}\hspace{2.5pt}{[}85,46{]} & \cellcolor{white}13\hspace{1.2pt}$\to$\hspace{1.2pt}14\phantom{$^{\dagger}$}\hspace{2pt} \\
\cellcolor{mrsizebra}\rule{0pt}{8.0pt}{\color{famB63}\vrule width 2.2pt}\hspace{2.5pt}{[}85,52{]} & \cellcolor{mrsizebra}11\hspace{1.2pt}$\to$\hspace{1.2pt}12\phantom{$^{\dagger}$}\hspace{2pt} \\
\multicolumn{2}{@{}l@{}}{\colorbox{famB127}{\parbox{\dimexpr\linewidth-2\fboxsep\relax}{\rule{0pt}{6.7pt}\fontsize{6.85}{7.9}\selectfont\bfseries\boldmath\color{white}BCH-$127$ Intf.\ ($35$)}}}\\
\cellcolor{mrsizebra}\rule{0pt}{8.0pt}{\color{famB127}\vrule width 2.2pt}\hspace{2.5pt}{[}136,86{]} & \cellcolor{mrsizebra}14\hspace{1.2pt}$\to$\hspace{1.2pt}15\phantom{$^{\dagger}$}\hspace{2pt} \\
\cellcolor{white}\rule{0pt}{8.0pt}{\color{famB127}\vrule width 2.2pt}\hspace{2.5pt}{[}137,86{]} & \cellcolor{white}15\hspace{1.2pt}$\to$\hspace{1.2pt}16\phantom{$^{\dagger}$}\hspace{2pt} \\
\cellcolor{mrsizebra}\rule{0pt}{8.0pt}{\color{famB127}\vrule width 2.2pt}\hspace{2.5pt}{[}137,87{]} & \cellcolor{mrsizebra}14\hspace{1.2pt}$\to$\hspace{1.2pt}15\phantom{$^{\dagger}$}\hspace{2pt} \\
\cellcolor{white}\rule{0pt}{8.0pt}{\color{famB127}\vrule width 2.2pt}\hspace{2.5pt}{[}137,101{]} & \cellcolor{white}10\hspace{1.2pt}$\to$\hspace{1.2pt}11\phantom{$^{\dagger}$}\hspace{2pt} \\
\cellcolor{mrsizebra}\rule{0pt}{8.0pt}{\color{famB127}\vrule width 2.2pt}\hspace{2.5pt}{[}138,87{]} & \cellcolor{mrsizebra}15\hspace{1.2pt}$\to$\hspace{1.2pt}16\phantom{$^{\dagger}$}\hspace{2pt} \\
\cellcolor{white}\rule{0pt}{8.0pt}{\color{famB127}\vrule width 2.2pt}\hspace{2.5pt}{[}138,88{]} & \cellcolor{white}14\hspace{1.2pt}$\to$\hspace{1.2pt}15\phantom{$^{\dagger}$}\hspace{2pt} \\
\cellcolor{mrsizebra}\rule{0pt}{8.0pt}{\color{famB127}\vrule width 2.2pt}\hspace{2.5pt}{[}138,101{]} & \cellcolor{mrsizebra}11\hspace{1.2pt}$\to$\hspace{1.2pt}12\phantom{$^{\dagger}$}\hspace{2pt} \\
\cellcolor{white}\rule{0pt}{8.0pt}{\color{famB127}\vrule width 2.2pt}\hspace{2.5pt}{[}138,102{]} & \cellcolor{white}10\hspace{1.2pt}$\to$\hspace{1.2pt}11\phantom{$^{\dagger}$}\hspace{2pt} \\
\cellcolor{mrsizebra}\rule{0pt}{8.0pt}{\color{famB127}\vrule width 2.2pt}\hspace{2.5pt}{[}139,88{]} & \cellcolor{mrsizebra}15\hspace{1.2pt}$\to$\hspace{1.2pt}16\phantom{$^{\dagger}$}\hspace{2pt} \\
\cellcolor{white}\rule{0pt}{8.0pt}{\color{famB127}\vrule width 2.2pt}\hspace{2.5pt}{[}139,89{]} & \cellcolor{white}14\hspace{1.2pt}$\to$\hspace{1.2pt}15\phantom{$^{\dagger}$}\hspace{2pt} \\
\cellcolor{mrsizebra}\rule{0pt}{8.0pt}{\color{famB127}\vrule width 2.2pt}\hspace{2.5pt}{[}139,102{]} & \cellcolor{mrsizebra}11\hspace{1.2pt}$\to$\hspace{1.2pt}12\phantom{$^{\dagger}$}\hspace{2pt} \\
\cellcolor{white}\rule{0pt}{8.0pt}{\color{famB127}\vrule width 2.2pt}\hspace{2.5pt}{[}139,103{]} & \cellcolor{white}10\hspace{1.2pt}$\to$\hspace{1.2pt}11\phantom{$^{\dagger}$}\hspace{2pt} \\
\cellcolor{mrsizebra}\rule{0pt}{8.0pt}{\color{famB127}\vrule width 2.2pt}\hspace{2.5pt}{[}140,89{]} & \cellcolor{mrsizebra}15\hspace{1.2pt}$\to$\hspace{1.2pt}16\phantom{$^{\dagger}$}\hspace{2pt} \\
\cellcolor{white}\rule{0pt}{8.0pt}{\color{famB127}\vrule width 2.2pt}\hspace{2.5pt}{[}140,90{]} & \cellcolor{white}14\hspace{1.2pt}$\to$\hspace{1.2pt}15\phantom{$^{\dagger}$}\hspace{2pt} \\
\cellcolor{mrsizebra}\rule{0pt}{8.0pt}{\color{famB127}\vrule width 2.2pt}\hspace{2.5pt}{[}140,103{]} & \cellcolor{mrsizebra}11\hspace{1.2pt}$\to$\hspace{1.2pt}12\phantom{$^{\dagger}$}\hspace{2pt} \\
\cellcolor{white}\rule{0pt}{8.0pt}{\color{famB127}\vrule width 2.2pt}\hspace{2.5pt}{[}140,104{]} & \cellcolor{white}10\hspace{1.2pt}$\to$\hspace{1.2pt}11\phantom{$^{\dagger}$}\hspace{2pt} \\
\cellcolor{mrsizebra}\rule{0pt}{8.0pt}{\color{famB127}\vrule width 2.2pt}\hspace{2.5pt}{[}141,90{]} & \cellcolor{mrsizebra}15\hspace{1.2pt}$\to$\hspace{1.2pt}16\phantom{$^{\dagger}$}\hspace{2pt} \\
\cellcolor{white}\rule{0pt}{8.0pt}{\color{famB127}\vrule width 2.2pt}\hspace{2.5pt}{[}141,91{]} & \cellcolor{white}14\hspace{1.2pt}$\to$\hspace{1.2pt}15\phantom{$^{\dagger}$}\hspace{2pt} \\
\cellcolor{mrsizebra}\rule{0pt}{8.0pt}{\color{famB127}\vrule width 2.2pt}\hspace{2.5pt}{[}141,104{]} & \cellcolor{mrsizebra}11\hspace{1.2pt}$\to$\hspace{1.2pt}12\phantom{$^{\dagger}$}\hspace{2pt} \\
\cellcolor{white}\rule{0pt}{8.0pt}{\color{famB127}\vrule width 2.2pt}\hspace{2.5pt}{[}141,105{]} & \cellcolor{white}10\hspace{1.2pt}$\to$\hspace{1.2pt}11\phantom{$^{\dagger}$}\hspace{2pt} \\
\cellcolor{mrsizebra}\rule{0pt}{8.0pt}{\color{famB127}\vrule width 2.2pt}\hspace{2.5pt}{[}142,91{]} & \cellcolor{mrsizebra}15\hspace{1.2pt}$\to$\hspace{1.2pt}16\phantom{$^{\dagger}$}\hspace{2pt} \\
\cellcolor{white}\rule{0pt}{8.0pt}{\color{famB127}\vrule width 2.2pt}\hspace{2.5pt}{[}142,92{]} & \cellcolor{white}14\hspace{1.2pt}$\to$\hspace{1.2pt}15\phantom{$^{\dagger}$}\hspace{2pt} \\
\cellcolor{mrsizebra}\rule{0pt}{8.0pt}{\color{famB127}\vrule width 2.2pt}\hspace{2.5pt}{[}142,105{]} & \cellcolor{mrsizebra}11\hspace{1.2pt}$\to$\hspace{1.2pt}12\phantom{$^{\dagger}$}\hspace{2pt} \\
\cellcolor{white}\rule{0pt}{8.0pt}{\color{famB127}\vrule width 2.2pt}\hspace{2.5pt}{[}142,106{]} & \cellcolor{white}10\hspace{1.2pt}$\to$\hspace{1.2pt}11\phantom{$^{\dagger}$}\hspace{2pt} \\
\cellcolor{mrsizebra}\rule{0pt}{8.0pt}{\color{famB127}\vrule width 2.2pt}\hspace{2.5pt}{[}143,92{]} & \cellcolor{mrsizebra}15\hspace{1.2pt}$\to$\hspace{1.2pt}16\phantom{$^{\dagger}$}\hspace{2pt} \\
\cellcolor{white}\rule{0pt}{8.0pt}{\color{famB127}\vrule width 2.2pt}\hspace{2.5pt}{[}143,106{]} & \cellcolor{white}11\hspace{1.2pt}$\to$\hspace{1.2pt}12\phantom{$^{\dagger}$}\hspace{2pt} \\
\cellcolor{mrsizebra}\rule{0pt}{8.0pt}{\color{famB127}\vrule width 2.2pt}\hspace{2.5pt}{[}143,107{]} & \cellcolor{mrsizebra}10\hspace{1.2pt}$\to$\hspace{1.2pt}11\phantom{$^{\dagger}$}\hspace{2pt} \\
\cellcolor{white}\rule{0pt}{8.0pt}{\color{famB127}\vrule width 2.2pt}\hspace{2.5pt}{[}144,93{]} & \cellcolor{white}14\hspace{1.2pt}$\to$\hspace{1.2pt}15\phantom{$^{\dagger}$}\hspace{2pt} \\
\cellcolor{mrsicrimbg}\rule{0pt}{8.0pt}{\color{famB127}\vrule width 2.2pt}\hspace{2.5pt}\textbf{\color{mrsicrim}{[}144,107{]}} & \cellcolor{mrsicrimbg}10\hspace{1.2pt}$\to$\hspace{1.2pt}\textbf{\color{mrsicrim}12}\phantom{$^{\dagger}$}\hspace{2pt} \\
\cellcolor{white}\rule{0pt}{8.0pt}{\color{famB127}\vrule width 2.2pt}\hspace{2.5pt}{[}145,93{]} & \cellcolor{white}15\hspace{1.2pt}$\to$\hspace{1.2pt}16\phantom{$^{\dagger}$}\hspace{2pt} \\
\cellcolor{mrsizebra}\rule{0pt}{8.0pt}{\color{famB127}\vrule width 2.2pt}\hspace{2.5pt}{[}145,94{]} & \cellcolor{mrsizebra}14\hspace{1.2pt}$\to$\hspace{1.2pt}15\phantom{$^{\dagger}$}\hspace{2pt} \\
\cellcolor{white}\rule{0pt}{8.0pt}{\color{famB127}\vrule width 2.2pt}\hspace{2.5pt}{[}145,107{]} & \cellcolor{white}11\hspace{1.2pt}$\to$\hspace{1.2pt}12\phantom{$^{\dagger}$}\hspace{2pt} \\
\cellcolor{mrsizebra}\rule{0pt}{8.0pt}{\color{famB127}\vrule width 2.2pt}\hspace{2.5pt}{[}145,108{]} & \cellcolor{mrsizebra}10\hspace{1.2pt}$\to$\hspace{1.2pt}11\phantom{$^{\dagger}$}\hspace{2pt} \\
\cellcolor{white}\rule{0pt}{8.0pt}{\color{famB127}\vrule width 2.2pt}\hspace{2.5pt}{[}146,94{]} & \cellcolor{white}15\hspace{1.2pt}$\to$\hspace{1.2pt}16\phantom{$^{\dagger}$}\hspace{2pt} \\
\cellcolor{mrsizebra}\rule{0pt}{8.0pt}{\color{famB127}\vrule width 2.2pt}\hspace{2.5pt}{[}146,108{]} & \cellcolor{mrsizebra}11\hspace{1.2pt}$\to$\hspace{1.2pt}12\phantom{$^{\dagger}$}\hspace{2pt} \\
\multicolumn{2}{@{}l@{}}{\colorbox{famFldX}{\parbox{\dimexpr\linewidth-2\fboxsep\relax}{\rule{0pt}{6.7pt}\fontsize{6.85}{7.9}\selectfont\bfseries\boldmath\color{white}Folded Constr.\ X ($34$)}}}\\
\cellcolor{mrsizebra}\rule{0pt}{8.0pt}{\color{famFldX}\vrule width 2.2pt}\hspace{2.5pt}{[}139,37{]} & \cellcolor{mrsizebra}36\hspace{1.2pt}$\to$\hspace{1.2pt}37$^{\dagger}$\hspace{2pt} \\
\cellcolor{white}\rule{0pt}{8.0pt}{\color{famFldX}\vrule width 2.2pt}\hspace{2.5pt}{[}140,37{]} & \cellcolor{white}37\hspace{1.2pt}$\to$\hspace{1.2pt}38$^{\dagger}$\hspace{2pt} \\
\cellcolor{mrsizebra}\rule{0pt}{8.0pt}{\color{famFldX}\vrule width 2.2pt}\hspace{2.5pt}{[}141,38{]} & \cellcolor{mrsizebra}36\hspace{1.2pt}$\to$\hspace{1.2pt}37$^{\dagger}$\hspace{2pt} \\
\cellcolor{white}\rule{0pt}{8.0pt}{\color{famFldX}\vrule width 2.2pt}\hspace{2.5pt}\textbf{\color{mrsinavy}{[}142,38{]}} & \cellcolor{white}36\hspace{1.2pt}$\to$\hspace{1.2pt}\textbf{\color{mrsinavy}38}$^{\dagger}$\hspace{2pt} \\
\end{tabular}
\end{minipage}
\hfill
\begin{minipage}[t]{0.191\textwidth}
\setlength{\tabcolsep}{0pt}%
\renewcommand{\arraystretch}{1.05}%
\setlength{\fboxsep}{2.2pt}%
\fontsize{7.35}{8.5}\selectfont
\begin{tabular}{@{}p{0.51\linewidth}>{\raggedleft\arraybackslash}p{0.49\linewidth}@{}}
\cellcolor{bgnavy}\rule{0pt}{8.4pt}\hspace{3pt}\textbf{\color{mrsinavy}$[n,k]$} & \cellcolor{bgnavy}\textbf{\color{mrsinavy}$d_G\,{\to}\,d_{\mathrm{new}}$}\hspace{2pt} \\
\multicolumn{2}{@{}l@{}}{\colorbox{famFldX!82}{\parbox{\dimexpr\linewidth-2\fboxsep\relax}{\rule{0pt}{6.7pt}\fontsize{6.85}{7.9}\selectfont\bfseries\boldmath\color{white}Folded Constr.\ X (cont.)}}}\\
\cellcolor{mrsizebra}\rule{0pt}{8.0pt}{\color{famFldX}\vrule width 2.2pt}\hspace{2.5pt}{[}142,39{]} & \cellcolor{mrsizebra}36\hspace{1.2pt}$\to$\hspace{1.2pt}37$^{\dagger}$\hspace{2pt} \\
\cellcolor{white}\rule{0pt}{8.0pt}{\color{famFldX}\vrule width 2.2pt}\hspace{2.5pt}{[}143,37{]} & \cellcolor{white}38\hspace{1.2pt}$\to$\hspace{1.2pt}39$^{\dagger}$\hspace{2pt} \\
\cellcolor{mrsizebra}\rule{0pt}{8.0pt}{\color{famFldX}\vrule width 2.2pt}\hspace{2.5pt}\textbf{\color{mrsinavy}{[}143,39{]}} & \cellcolor{mrsizebra}36\hspace{1.2pt}$\to$\hspace{1.2pt}\textbf{\color{mrsinavy}38}$^{\dagger}$\hspace{2pt} \\
\cellcolor{white}\rule{0pt}{8.0pt}{\color{famFldX}\vrule width 2.2pt}\hspace{2.5pt}{[}143,40{]} & \cellcolor{white}36\hspace{1.2pt}$\to$\hspace{1.2pt}37$^{\dagger}$\hspace{2pt} \\
\cellcolor{mrsizebra}\rule{0pt}{8.0pt}{\color{famFldX}\vrule width 2.2pt}\hspace{2.5pt}{[}143,113{]} & \cellcolor{mrsizebra}8\hspace{1.2pt}$\to$\hspace{1.2pt}9$^{\dagger}$\hspace{2pt} \\
\cellcolor{white}\rule{0pt}{8.0pt}{\color{famFldX}\vrule width 2.2pt}\hspace{2.5pt}{[}144,37{]} & \cellcolor{white}39\hspace{1.2pt}$\to$\hspace{1.2pt}40$^{\dagger}$\hspace{2pt} \\
\cellcolor{mrsizebra}\rule{0pt}{8.0pt}{\color{famFldX}\vrule width 2.2pt}\hspace{2.5pt}\textbf{\color{mrsinavy}{[}144,40{]}} & \cellcolor{mrsizebra}36\hspace{1.2pt}$\to$\hspace{1.2pt}\textbf{\color{mrsinavy}38}$^{\dagger}$\hspace{2pt} \\
\cellcolor{white}\rule{0pt}{8.0pt}{\color{famFldX}\vrule width 2.2pt}\hspace{2.5pt}{[}144,113{]} & \cellcolor{white}9\hspace{1.2pt}$\to$\hspace{1.2pt}10$^{\dagger}$\hspace{2pt} \\
\cellcolor{mrsizebra}\rule{0pt}{8.0pt}{\color{famFldX}\vrule width 2.2pt}\hspace{2.5pt}{[}145,38{]} & \cellcolor{mrsizebra}38\hspace{1.2pt}$\to$\hspace{1.2pt}39$^{\dagger}$\hspace{2pt} \\
\cellcolor{white}\rule{0pt}{8.0pt}{\color{famFldX}\vrule width 2.2pt}\hspace{2.5pt}\textbf{\color{mrsinavy}{[}146,38{]}} & \cellcolor{white}38\hspace{1.2pt}$\to$\hspace{1.2pt}\textbf{\color{mrsinavy}40}$^{\dagger}$\hspace{2pt} \\
\cellcolor{mrsizebra}\rule{0pt}{8.0pt}{\color{famFldX}\vrule width 2.2pt}\hspace{2.5pt}{[}146,39{]} & \cellcolor{mrsizebra}38\hspace{1.2pt}$\to$\hspace{1.2pt}39$^{\dagger}$\hspace{2pt} \\
\cellcolor{white}\rule{0pt}{8.0pt}{\color{famFldX}\vrule width 2.2pt}\hspace{2.5pt}{[}146,61{]} & \cellcolor{white}26\hspace{1.2pt}$\to$\hspace{1.2pt}27$^{\dagger}$\hspace{2pt} \\
\cellcolor{mrsizebra}\rule{0pt}{8.0pt}{\color{famFldX}\vrule width 2.2pt}\hspace{2.5pt}\textbf{\color{mrsinavy}{[}147,39{]}} & \cellcolor{mrsizebra}38\hspace{1.2pt}$\to$\hspace{1.2pt}\textbf{\color{mrsinavy}40}$^{\dagger}$\hspace{2pt} \\
\cellcolor{white}\rule{0pt}{8.0pt}{\color{famFldX}\vrule width 2.2pt}\hspace{2.5pt}{[}147,40{]} & \cellcolor{white}38\hspace{1.2pt}$\to$\hspace{1.2pt}39$^{\dagger}$\hspace{2pt} \\
\cellcolor{mrsizebra}\rule{0pt}{8.0pt}{\color{famFldX}\vrule width 2.2pt}\hspace{2.5pt}{[}147,61{]} & \cellcolor{mrsizebra}27\hspace{1.2pt}$\to$\hspace{1.2pt}28$^{\dagger}$\hspace{2pt} \\
\cellcolor{white}\rule{0pt}{8.0pt}{\color{famFldX}\vrule width 2.2pt}\hspace{2.5pt}{[}147,82{]} & \cellcolor{white}18\hspace{1.2pt}$\to$\hspace{1.2pt}19$^{\dagger}$\hspace{2pt} \\
\cellcolor{mrsizebra}\rule{0pt}{8.0pt}{\color{famFldX}\vrule width 2.2pt}\hspace{2.5pt}\textbf{\color{mrsinavy}{[}148,40{]}} & \cellcolor{mrsizebra}38\hspace{1.2pt}$\to$\hspace{1.2pt}\textbf{\color{mrsinavy}40}$^{\dagger}$\hspace{2pt} \\
\cellcolor{white}\rule{0pt}{8.0pt}{\color{famFldX}\vrule width 2.2pt}\hspace{2.5pt}{[}148,82{]} & \cellcolor{white}19\hspace{1.2pt}$\to$\hspace{1.2pt}20$^{\dagger}$\hspace{2pt} \\
\cellcolor{mrsizebra}\rule{0pt}{8.0pt}{\color{famFldX}\vrule width 2.2pt}\hspace{2.5pt}{[}148,83{]} & \cellcolor{mrsizebra}18\hspace{1.2pt}$\to$\hspace{1.2pt}19$^{\dagger}$\hspace{2pt} \\
\cellcolor{white}\rule{0pt}{8.0pt}{\color{famFldX}\vrule width 2.2pt}\hspace{2.5pt}{[}149,83{]} & \cellcolor{white}19\hspace{1.2pt}$\to$\hspace{1.2pt}20$^{\dagger}$\hspace{2pt} \\
\cellcolor{mrsizebra}\rule{0pt}{8.0pt}{\color{famFldX}\vrule width 2.2pt}\hspace{2.5pt}{[}153,39{]} & \cellcolor{mrsizebra}40\hspace{1.2pt}$\to$\hspace{1.2pt}41$^{\dagger}$\hspace{2pt} \\
\cellcolor{white}\rule{0pt}{8.0pt}{\color{famFldX}\vrule width 2.2pt}\hspace{2.5pt}\textbf{\color{mrsinavy}{[}154,39{]}} & \cellcolor{white}40\hspace{1.2pt}$\to$\hspace{1.2pt}\textbf{\color{mrsinavy}42}$^{\dagger}$\hspace{2pt} \\
\cellcolor{mrsizebra}\rule{0pt}{8.0pt}{\color{famFldX}\vrule width 2.2pt}\hspace{2.5pt}{[}161,46{]} & \cellcolor{mrsizebra}38\hspace{1.2pt}$\to$\hspace{1.2pt}39$^{\dagger}$\hspace{2pt} \\
\cellcolor{white}\rule{0pt}{8.0pt}{\color{famFldX}\vrule width 2.2pt}\hspace{2.5pt}{[}162,46{]} & \cellcolor{white}39\hspace{1.2pt}$\to$\hspace{1.2pt}40$^{\dagger}$\hspace{2pt} \\
\cellcolor{mrsizebra}\rule{0pt}{8.0pt}{\color{famFldX}\vrule width 2.2pt}\hspace{2.5pt}{[}162,47{]} & \cellcolor{mrsizebra}38\hspace{1.2pt}$\to$\hspace{1.2pt}39$^{\dagger}$\hspace{2pt} \\
\cellcolor{white}\rule{0pt}{8.0pt}{\color{famFldX}\vrule width 2.2pt}\hspace{2.5pt}{[}163,47{]} & \cellcolor{white}39\hspace{1.2pt}$\to$\hspace{1.2pt}40$^{\dagger}$\hspace{2pt} \\
\cellcolor{mrsizebra}\rule{0pt}{8.0pt}{\color{famFldX}\vrule width 2.2pt}\hspace{2.5pt}{[}163,48{]} & \cellcolor{mrsizebra}38\hspace{1.2pt}$\to$\hspace{1.2pt}39$^{\dagger}$\hspace{2pt} \\
\cellcolor{white}\rule{0pt}{8.0pt}{\color{famFldX}\vrule width 2.2pt}\hspace{2.5pt}{[}164,48{]} & \cellcolor{white}39\hspace{1.2pt}$\to$\hspace{1.2pt}40$^{\dagger}$\hspace{2pt} \\
\cellcolor{mrsizebra}\rule{0pt}{8.0pt}{\color{famFldX}\vrule width 2.2pt}\hspace{2.5pt}{[}172,30{]} & \cellcolor{mrsizebra}54\hspace{1.2pt}$\to$\hspace{1.2pt}55$^{\dagger}$\hspace{2pt} \\
\cellcolor{white}\rule{0pt}{8.0pt}{\color{famFldX}\vrule width 2.2pt}\hspace{2.5pt}{[}173,30{]} & \cellcolor{white}55\hspace{1.2pt}$\to$\hspace{1.2pt}56$^{\dagger}$\hspace{2pt} \\
\multicolumn{2}{@{}l@{}}{\colorbox{famGop}{\parbox{\dimexpr\linewidth-2\fboxsep\relax}{\rule{0pt}{6.7pt}\fontsize{6.85}{7.9}\selectfont\bfseries\boldmath\color{white}Goppa-$240$ Carve ($35$)}}}\\
\cellcolor{mrsizebra}\rule{0pt}{8.0pt}{\color{famGop}\vrule width 2.2pt}\hspace{2.5pt}{[}218,19{]} & \cellcolor{mrsizebra}88\hspace{1.2pt}$\to$\hspace{1.2pt}89\phantom{$^{\dagger}$}\hspace{2pt} \\
\cellcolor{white}\rule{0pt}{8.0pt}{\color{famGop}\vrule width 2.2pt}\hspace{2.5pt}{[}219,19{]} & \cellcolor{white}89\hspace{1.2pt}$\to$\hspace{1.2pt}90\phantom{$^{\dagger}$}\hspace{2pt} \\
\cellcolor{mrsizebra}\rule{0pt}{8.0pt}{\color{famGop}\vrule width 2.2pt}\hspace{2.5pt}{[}219,20{]} & \cellcolor{mrsizebra}88\hspace{1.2pt}$\to$\hspace{1.2pt}89\phantom{$^{\dagger}$}\hspace{2pt} \\
\cellcolor{mrsicrimbg}\rule{0pt}{8.0pt}{\color{famGop}\vrule width 2.2pt}\hspace{2.5pt}\textbf{\color{mrsicrim}{[}220,20{]}} & \cellcolor{mrsicrimbg}88\hspace{1.2pt}$\to$\hspace{1.2pt}\textbf{\color{mrsicrim}90}\phantom{$^{\dagger}$}\hspace{2pt} \\
\cellcolor{mrsizebra}\rule{0pt}{8.0pt}{\color{famGop}\vrule width 2.2pt}\hspace{2.5pt}{[}221,19{]} & \cellcolor{mrsizebra}90\hspace{1.2pt}$\to$\hspace{1.2pt}91\phantom{$^{\dagger}$}\hspace{2pt} \\
\cellcolor{white}\rule{0pt}{8.0pt}{\color{famGop}\vrule width 2.2pt}\hspace{2.5pt}{[}221,20{]} & \cellcolor{white}89\hspace{1.2pt}$\to$\hspace{1.2pt}90\phantom{$^{\dagger}$}\hspace{2pt} \\
\cellcolor{mrsizebra}\rule{0pt}{8.0pt}{\color{famGop}\vrule width 2.2pt}\hspace{2.5pt}{[}222,19{]} & \cellcolor{mrsizebra}91\hspace{1.2pt}$\to$\hspace{1.2pt}92\phantom{$^{\dagger}$}\hspace{2pt} \\
\cellcolor{white}\rule{0pt}{8.0pt}{\color{famGop}\vrule width 2.2pt}\hspace{2.5pt}{[}222,20{]} & \cellcolor{white}90\hspace{1.2pt}$\to$\hspace{1.2pt}91\phantom{$^{\dagger}$}\hspace{2pt} \\
\cellcolor{mrsizebra}\rule{0pt}{8.0pt}{\color{famGop}\vrule width 2.2pt}\hspace{2.5pt}{[}223,19{]} & \cellcolor{mrsizebra}92\hspace{1.2pt}$\to$\hspace{1.2pt}93\phantom{$^{\dagger}$}\hspace{2pt} \\
\cellcolor{mrsicrimbg}\rule{0pt}{8.0pt}{\color{famGop}\vrule width 2.2pt}\hspace{2.5pt}\textbf{\color{mrsicrim}{[}223,20{]}} & \cellcolor{mrsicrimbg}90\hspace{1.2pt}$\to$\hspace{1.2pt}\textbf{\color{mrsicrim}92}\phantom{$^{\dagger}$}\hspace{2pt} \\
\cellcolor{mrsicrimbg}\rule{0pt}{8.0pt}{\color{famGop}\vrule width 2.2pt}\hspace{2.5pt}\textbf{\color{mrsicrim}{[}224,19{]}} & \cellcolor{mrsicrimbg}92\hspace{1.2pt}$\to$\hspace{1.2pt}\textbf{\color{mrsicrim}94}\phantom{$^{\dagger}$}\hspace{2pt} \\
\cellcolor{mrsicrimbg}\rule{0pt}{8.0pt}{\color{famGop}\vrule width 2.2pt}\hspace{2.5pt}\textbf{\color{mrsicrim}{[}224,20{]}} & \cellcolor{mrsicrimbg}91\hspace{1.2pt}$\to$\hspace{1.2pt}\textbf{\color{mrsicrim}93}\phantom{$^{\dagger}$}\hspace{2pt} \\
\cellcolor{mrsizebra}\rule{0pt}{8.0pt}{\color{famGop}\vrule width 2.2pt}\hspace{2.5pt}{[}225,19{]} & \cellcolor{mrsizebra}93\hspace{1.2pt}$\to$\hspace{1.2pt}94\phantom{$^{\dagger}$}\hspace{2pt} \\
\cellcolor{mrsicrimbg}\rule{0pt}{8.0pt}{\color{famGop}\vrule width 2.2pt}\hspace{2.5pt}\textbf{\color{mrsicrim}{[}225,20{]}} & \cellcolor{mrsicrimbg}92\hspace{1.2pt}$\to$\hspace{1.2pt}\textbf{\color{mrsicrim}94}\phantom{$^{\dagger}$}\hspace{2pt} \\
\cellcolor{mrsizebra}\rule{0pt}{8.0pt}{\color{famGop}\vrule width 2.2pt}\hspace{2.5pt}{[}226,17{]} & \cellcolor{mrsizebra}96\hspace{1.2pt}$\to$\hspace{1.2pt}97\phantom{$^{\dagger}$}\hspace{2pt} \\
\cellcolor{white}\rule{0pt}{8.0pt}{\color{famGop}\vrule width 2.2pt}\hspace{2.5pt}{[}226,19{]} & \cellcolor{white}94\hspace{1.2pt}$\to$\hspace{1.2pt}95\phantom{$^{\dagger}$}\hspace{2pt} \\
\cellcolor{mrsicrimbg}\rule{0pt}{8.0pt}{\color{famGop}\vrule width 2.2pt}\hspace{2.5pt}\textbf{\color{mrsicrim}{[}226,20{]}} & \cellcolor{mrsicrimbg}92\hspace{1.2pt}$\to$\hspace{1.2pt}\textbf{\color{mrsicrim}94}\phantom{$^{\dagger}$}\hspace{2pt} \\
\cellcolor{white}\rule{0pt}{8.0pt}{\color{famGop}\vrule width 2.2pt}\hspace{2.5pt}\textbf{\color{mrsinavy}{[}227,17{]}} & \cellcolor{white}96\hspace{1.2pt}$\to$\hspace{1.2pt}\textbf{\color{mrsinavy}98}\phantom{$^{\dagger}$}\hspace{2pt} \\
\cellcolor{mrsizebra}\rule{0pt}{8.0pt}{\color{famGop}\vrule width 2.2pt}\hspace{2.5pt}{[}227,18{]} & \cellcolor{mrsizebra}96\hspace{1.2pt}$\to$\hspace{1.2pt}97\phantom{$^{\dagger}$}\hspace{2pt} \\
\cellcolor{white}\rule{0pt}{8.0pt}{\color{famGop}\vrule width 2.2pt}\hspace{2.5pt}\textbf{\color{mrsinavy}{[}227,19{]}} & \cellcolor{white}94\hspace{1.2pt}$\to$\hspace{1.2pt}\textbf{\color{mrsinavy}96}\phantom{$^{\dagger}$}\hspace{2pt} \\
\cellcolor{mrsicrimbg}\rule{0pt}{8.0pt}{\color{famGop}\vrule width 2.2pt}\hspace{2.5pt}\textbf{\color{mrsicrim}{[}227,20{]}} & \cellcolor{mrsicrimbg}93\hspace{1.2pt}$\to$\hspace{1.2pt}\textbf{\color{mrsicrim}95}\phantom{$^{\dagger}$}\hspace{2pt} \\
\end{tabular}
\end{minipage}
\hfill
\begin{minipage}[t]{0.191\textwidth}
\setlength{\tabcolsep}{0pt}%
\renewcommand{\arraystretch}{1.05}%
\setlength{\fboxsep}{2.2pt}%
\fontsize{7.35}{8.5}\selectfont
\begin{tabular}{@{}p{0.51\linewidth}>{\raggedleft\arraybackslash}p{0.49\linewidth}@{}}
\cellcolor{bgnavy}\rule{0pt}{8.4pt}\hspace{3pt}\textbf{\color{mrsinavy}$[n,k]$} & \cellcolor{bgnavy}\textbf{\color{mrsinavy}$d_G\,{\to}\,d_{\mathrm{new}}$}\hspace{2pt} \\
\multicolumn{2}{@{}l@{}}{\colorbox{famGop!82}{\parbox{\dimexpr\linewidth-2\fboxsep\relax}{\rule{0pt}{6.7pt}\fontsize{6.85}{7.9}\selectfont\bfseries\boldmath\color{white}Goppa-$240$ Carve (cont.)}}}\\
\cellcolor{mrsicrimbg}\rule{0pt}{8.0pt}{\color{famGop}\vrule width 2.2pt}\hspace{2.5pt}\textbf{\color{mrsicrim}{[}228,18{]}} & \cellcolor{mrsicrimbg}96\hspace{1.2pt}$\to$\hspace{1.2pt}\textbf{\color{mrsicrim}98}\phantom{$^{\dagger}$}\hspace{2pt} \\
\cellcolor{mrsicrimbg}\rule{0pt}{8.0pt}{\color{famGop}\vrule width 2.2pt}\hspace{2.5pt}\textbf{\color{mrsicrim}{[}228,20{]}} & \cellcolor{mrsicrimbg}94\hspace{1.2pt}$\to$\hspace{1.2pt}\textbf{\color{mrsicrim}96}\phantom{$^{\dagger}$}\hspace{2pt} \\
\cellcolor{mrsizebra}\rule{0pt}{8.0pt}{\color{famGop}\vrule width 2.2pt}\hspace{2.5pt}{[}229,17{]} & \cellcolor{mrsizebra}98\hspace{1.2pt}$\to$\hspace{1.2pt}99\phantom{$^{\dagger}$}\hspace{2pt} \\
\cellcolor{white}\rule{0pt}{8.0pt}{\color{famGop}\vrule width 2.2pt}\hspace{2.5pt}{[}229,18{]} & \cellcolor{white}97\hspace{1.2pt}$\to$\hspace{1.2pt}98\phantom{$^{\dagger}$}\hspace{2pt} \\
\cellcolor{mrsizebra}\rule{0pt}{8.0pt}{\color{famGop}\vrule width 2.2pt}\hspace{2.5pt}{[}229,19{]} & \cellcolor{mrsizebra}96\hspace{1.2pt}$\to$\hspace{1.2pt}97\phantom{$^{\dagger}$}\hspace{2pt} \\
\cellcolor{white}\rule{0pt}{8.0pt}{\color{famGop}\vrule width 2.2pt}\hspace{2.5pt}\textbf{\color{mrsinavy}{[}229,20{]}} & \cellcolor{white}94\hspace{1.2pt}$\to$\hspace{1.2pt}\textbf{\color{mrsinavy}96}\phantom{$^{\dagger}$}\hspace{2pt} \\
\cellcolor{mrsizebra}\rule{0pt}{8.0pt}{\color{famGop}\vrule width 2.2pt}\hspace{2.5pt}{[}230,16{]} & \cellcolor{mrsizebra}100\hspace{1.2pt}$\to$\hspace{1.2pt}101\phantom{$^{\dagger}$}\hspace{2pt} \\
\cellcolor{white}\rule{0pt}{8.0pt}{\color{famGop}\vrule width 2.2pt}\hspace{2.5pt}{[}230,17{]} & \cellcolor{white}99\hspace{1.2pt}$\to$\hspace{1.2pt}100\phantom{$^{\dagger}$}\hspace{2pt} \\
\cellcolor{mrsizebra}\rule{0pt}{8.0pt}{\color{famGop}\vrule width 2.2pt}\hspace{2.5pt}{[}230,18{]} & \cellcolor{mrsizebra}98\hspace{1.2pt}$\to$\hspace{1.2pt}99\phantom{$^{\dagger}$}\hspace{2pt} \\
\cellcolor{white}\rule{0pt}{8.0pt}{\color{famGop}\vrule width 2.2pt}\hspace{2.5pt}{[}230,19{]} & \cellcolor{white}97\hspace{1.2pt}$\to$\hspace{1.2pt}98\phantom{$^{\dagger}$}\hspace{2pt} \\
\cellcolor{mrsizebra}\rule{0pt}{8.0pt}{\color{famGop}\vrule width 2.2pt}\hspace{2.5pt}\textbf{\color{mrsinavy}{[}230,20{]}} & \cellcolor{mrsizebra}95\hspace{1.2pt}$\to$\hspace{1.2pt}\textbf{\color{mrsinavy}97}\phantom{$^{\dagger}$}\hspace{2pt} \\
\cellcolor{white}\rule{0pt}{8.0pt}{\color{famGop}\vrule width 2.2pt}\hspace{2.5pt}{[}231,16{]} & \cellcolor{white}101\hspace{1.2pt}$\to$\hspace{1.2pt}102\phantom{$^{\dagger}$}\hspace{2pt} \\
\cellcolor{mrsizebra}\rule{0pt}{8.0pt}{\color{famGop}\vrule width 2.2pt}\hspace{2.5pt}{[}231,18{]} & \cellcolor{mrsizebra}99\hspace{1.2pt}$\to$\hspace{1.2pt}100\phantom{$^{\dagger}$}\hspace{2pt} \\
\cellcolor{white}\rule{0pt}{8.0pt}{\color{famGop}\vrule width 2.2pt}\hspace{2.5pt}\textbf{\color{mrsinavy}{[}231,20{]}} & \cellcolor{white}96\hspace{1.2pt}$\to$\hspace{1.2pt}\textbf{\color{mrsinavy}98}\phantom{$^{\dagger}$}\hspace{2pt} \\
\multicolumn{2}{@{}l@{}}{\colorbox{famCrv}{\parbox{\dimexpr\linewidth-2\fboxsep\relax}{\rule{0pt}{6.7pt}\fontsize{6.85}{7.9}\selectfont\bfseries\boldmath\color{white}Cyclic/QR Carve ($36$)}}}\\
\cellcolor{mrsizebra}\rule{0pt}{8.0pt}{\color{famCrv}\vrule width 2.2pt}\hspace{2.5pt}{[}78,41{]} & \cellcolor{mrsizebra}12\hspace{1.2pt}$\to$\hspace{1.2pt}13\phantom{$^{\dagger}$}\hspace{2pt} \\
\cellcolor{white}\rule{0pt}{8.0pt}{\color{famCrv}\vrule width 2.2pt}\hspace{2.5pt}{[}79,41{]} & \cellcolor{white}13\hspace{1.2pt}$\to$\hspace{1.2pt}14\phantom{$^{\dagger}$}\hspace{2pt} \\
\cellcolor{mrsizebra}\rule{0pt}{8.0pt}{\color{famCrv}\vrule width 2.2pt}\hspace{2.5pt}{[}79,42{]} & \cellcolor{mrsizebra}12\hspace{1.2pt}$\to$\hspace{1.2pt}13\phantom{$^{\dagger}$}\hspace{2pt} \\
\cellcolor{white}\rule{0pt}{8.0pt}{\color{famCrv}\vrule width 2.2pt}\hspace{2.5pt}{[}80,42{]} & \cellcolor{white}13\hspace{1.2pt}$\to$\hspace{1.2pt}14\phantom{$^{\dagger}$}\hspace{2pt} \\
\cellcolor{mrsizebra}\rule{0pt}{8.0pt}{\color{famCrv}\vrule width 2.2pt}\hspace{2.5pt}{[}119,31{]} & \cellcolor{mrsizebra}32\hspace{1.2pt}$\to$\hspace{1.2pt}33\phantom{$^{\dagger}$}\hspace{2pt} \\
\cellcolor{white}\rule{0pt}{8.0pt}{\color{famCrv}\vrule width 2.2pt}\hspace{2.5pt}{[}120,18{]} & \cellcolor{white}44\hspace{1.2pt}$\to$\hspace{1.2pt}45\phantom{$^{\dagger}$}\hspace{2pt} \\
\cellcolor{mrsizebra}\rule{0pt}{8.0pt}{\color{famCrv}\vrule width 2.2pt}\hspace{2.5pt}{[}120,31{]} & \cellcolor{mrsizebra}33\hspace{1.2pt}$\to$\hspace{1.2pt}34\phantom{$^{\dagger}$}\hspace{2pt} \\
\cellcolor{white}\rule{0pt}{8.0pt}{\color{famCrv}\vrule width 2.2pt}\hspace{2.5pt}{[}121,18{]} & \cellcolor{white}45\hspace{1.2pt}$\to$\hspace{1.2pt}46\phantom{$^{\dagger}$}\hspace{2pt} \\
\cellcolor{mrsizebra}\rule{0pt}{8.0pt}{\color{famCrv}\vrule width 2.2pt}\hspace{2.5pt}{[}164,110{]} & \cellcolor{mrsizebra}14\hspace{1.2pt}$\to$\hspace{1.2pt}15\phantom{$^{\dagger}$}\hspace{2pt} \\
\cellcolor{white}\rule{0pt}{8.0pt}{\color{famCrv}\vrule width 2.2pt}\hspace{2.5pt}{[}165,110{]} & \cellcolor{white}15\hspace{1.2pt}$\to$\hspace{1.2pt}16\phantom{$^{\dagger}$}\hspace{2pt} \\
\cellcolor{mrsizebra}\rule{0pt}{8.0pt}{\color{famCrv}\vrule width 2.2pt}\hspace{2.5pt}{[}166,70{]} & \cellcolor{mrsizebra}28\hspace{1.2pt}$\to$\hspace{1.2pt}29$^{\dagger}$\hspace{2pt} \\
\cellcolor{white}\rule{0pt}{8.0pt}{\color{famCrv}\vrule width 2.2pt}\hspace{2.5pt}{[}167,70{]} & \cellcolor{white}29\hspace{1.2pt}$\to$\hspace{1.2pt}30$^{\dagger}$\hspace{2pt} \\
\cellcolor{mrsizebra}\rule{0pt}{8.0pt}{\color{famCrv}\vrule width 2.2pt}\hspace{2.5pt}{[}167,71{]} & \cellcolor{mrsizebra}28\hspace{1.2pt}$\to$\hspace{1.2pt}29$^{\dagger}$\hspace{2pt} \\
\cellcolor{white}\rule{0pt}{8.0pt}{\color{famCrv}\vrule width 2.2pt}\hspace{2.5pt}{[}168,71{]} & \cellcolor{white}29\hspace{1.2pt}$\to$\hspace{1.2pt}30$^{\dagger}$\hspace{2pt} \\
\cellcolor{mrsizebra}\rule{0pt}{8.0pt}{\color{famCrv}\vrule width 2.2pt}\hspace{2.5pt}{[}230,77{]} & \cellcolor{mrsizebra}46\hspace{1.2pt}$\to$\hspace{1.2pt}47$^{\dagger}$\hspace{2pt} \\
\cellcolor{white}\rule{0pt}{8.0pt}{\color{famCrv}\vrule width 2.2pt}\hspace{2.5pt}\textbf{\color{mrsinavy}{[}231,77{]}} & \cellcolor{white}46\hspace{1.2pt}$\to$\hspace{1.2pt}\textbf{\color{mrsinavy}48}$^{\dagger}$\hspace{2pt} \\
\cellcolor{mrsizebra}\rule{0pt}{8.0pt}{\color{famCrv}\vrule width 2.2pt}\hspace{2.5pt}{[}231,78{]} & \cellcolor{mrsizebra}46\hspace{1.2pt}$\to$\hspace{1.2pt}47$^{\dagger}$\hspace{2pt} \\
\cellcolor{white}\rule{0pt}{8.0pt}{\color{famCrv}\vrule width 2.2pt}\hspace{2.5pt}\textbf{\color{mrsinavy}{[}232,78{]}} & \cellcolor{white}46\hspace{1.2pt}$\to$\hspace{1.2pt}\textbf{\color{mrsinavy}48}$^{\dagger}$\hspace{2pt} \\
\cellcolor{mrsizebra}\rule{0pt}{8.0pt}{\color{famCrv}\vrule width 2.2pt}\hspace{2.5pt}{[}232,79{]} & \cellcolor{mrsizebra}46\hspace{1.2pt}$\to$\hspace{1.2pt}47$^{\dagger}$\hspace{2pt} \\
\cellcolor{white}\rule{0pt}{8.0pt}{\color{famCrv}\vrule width 2.2pt}\hspace{2.5pt}\textbf{\color{mrsinavy}{[}233,79{]}} & \cellcolor{white}46\hspace{1.2pt}$\to$\hspace{1.2pt}\textbf{\color{mrsinavy}48}$^{\dagger}$\hspace{2pt} \\
\cellcolor{mrsizebra}\rule{0pt}{8.0pt}{\color{famCrv}\vrule width 2.2pt}\hspace{2.5pt}{[}233,80{]} & \cellcolor{mrsizebra}46\hspace{1.2pt}$\to$\hspace{1.2pt}47$^{\dagger}$\hspace{2pt} \\
\cellcolor{white}\rule{0pt}{8.0pt}{\color{famCrv}\vrule width 2.2pt}\hspace{2.5pt}\textbf{\color{mrsinavy}{[}234,80{]}} & \cellcolor{white}46\hspace{1.2pt}$\to$\hspace{1.2pt}\textbf{\color{mrsinavy}48}$^{\dagger}$\hspace{2pt} \\
\cellcolor{mrsizebra}\rule{0pt}{8.0pt}{\color{famCrv}\vrule width 2.2pt}\hspace{2.5pt}{[}234,81{]} & \cellcolor{mrsizebra}46\hspace{1.2pt}$\to$\hspace{1.2pt}47$^{\dagger}$\hspace{2pt} \\
\cellcolor{white}\rule{0pt}{8.0pt}{\color{famCrv}\vrule width 2.2pt}\hspace{2.5pt}\textbf{\color{mrsinavy}{[}235,81{]}} & \cellcolor{white}46\hspace{1.2pt}$\to$\hspace{1.2pt}\textbf{\color{mrsinavy}48}$^{\dagger}$\hspace{2pt} \\
\cellcolor{mrsizebra}\rule{0pt}{8.0pt}{\color{famCrv}\vrule width 2.2pt}\hspace{2.5pt}{[}235,82{]} & \cellcolor{mrsizebra}46\hspace{1.2pt}$\to$\hspace{1.2pt}47$^{\dagger}$\hspace{2pt} \\
\cellcolor{white}\rule{0pt}{8.0pt}{\color{famCrv}\vrule width 2.2pt}\hspace{2.5pt}\textbf{\color{mrsinavy}{[}236,82{]}} & \cellcolor{white}46\hspace{1.2pt}$\to$\hspace{1.2pt}\textbf{\color{mrsinavy}48}$^{\dagger}$\hspace{2pt} \\
\cellcolor{mrsizebra}\rule{0pt}{8.0pt}{\color{famCrv}\vrule width 2.2pt}\hspace{2.5pt}{[}236,83{]} & \cellcolor{mrsizebra}46\hspace{1.2pt}$\to$\hspace{1.2pt}47$^{\dagger}$\hspace{2pt} \\
\cellcolor{white}\rule{0pt}{8.0pt}{\color{famCrv}\vrule width 2.2pt}\hspace{2.5pt}\textbf{\color{mrsinavy}{[}237,83{]}} & \cellcolor{white}46\hspace{1.2pt}$\to$\hspace{1.2pt}\textbf{\color{mrsinavy}48}$^{\dagger}$\hspace{2pt} \\
\cellcolor{mrsizebra}\rule{0pt}{8.0pt}{\color{famCrv}\vrule width 2.2pt}\hspace{2.5pt}{[}237,84{]} & \cellcolor{mrsizebra}46\hspace{1.2pt}$\to$\hspace{1.2pt}47$^{\dagger}$\hspace{2pt} \\
\cellcolor{white}\rule{0pt}{8.0pt}{\color{famCrv}\vrule width 2.2pt}\hspace{2.5pt}\textbf{\color{mrsinavy}{[}238,84{]}} & \cellcolor{white}46\hspace{1.2pt}$\to$\hspace{1.2pt}\textbf{\color{mrsinavy}48}$^{\dagger}$\hspace{2pt} \\
\cellcolor{mrsizebra}\rule{0pt}{8.0pt}{\color{famCrv}\vrule width 2.2pt}\hspace{2.5pt}{[}238,85{]} & \cellcolor{mrsizebra}46\hspace{1.2pt}$\to$\hspace{1.2pt}47$^{\dagger}$\hspace{2pt} \\
\cellcolor{white}\rule{0pt}{8.0pt}{\color{famCrv}\vrule width 2.2pt}\hspace{2.5pt}{[}239,56{]} & \cellcolor{white}62\hspace{1.2pt}$\to$\hspace{1.2pt}63$^{\dagger}$\hspace{2pt} \\
\cellcolor{mrsizebra}\rule{0pt}{8.0pt}{\color{famCrv}\vrule width 2.2pt}\hspace{2.5pt}\textbf{\color{mrsinavy}{[}239,85{]}} & \cellcolor{mrsizebra}46\hspace{1.2pt}$\to$\hspace{1.2pt}\textbf{\color{mrsinavy}48}$^{\dagger}$\hspace{2pt} \\
\cellcolor{white}\rule{0pt}{8.0pt}{\color{famCrv}\vrule width 2.2pt}\hspace{2.5pt}{[}239,86{]} & \cellcolor{white}46\hspace{1.2pt}$\to$\hspace{1.2pt}47$^{\dagger}$\hspace{2pt} \\
\cellcolor{mrsizebra}\rule{0pt}{8.0pt}{\color{famCrv}\vrule width 2.2pt}\hspace{2.5pt}\textbf{\color{mrsinavy}{[}240,56{]}} & \cellcolor{mrsizebra}62\hspace{1.2pt}$\to$\hspace{1.2pt}\textbf{\color{mrsinavy}64}$^{\dagger}$\hspace{2pt} \\
\cellcolor{white}\rule{0pt}{8.0pt}{\color{famCrv}\vrule width 2.2pt}\hspace{2.5pt}\textbf{\color{mrsinavy}{[}240,86{]}} & \cellcolor{white}46\hspace{1.2pt}$\to$\hspace{1.2pt}\textbf{\color{mrsinavy}48}$^{\dagger}$\hspace{2pt} \\
\multicolumn{2}{@{}l@{}}{\colorbox{mrsinavy}{\parbox{\dimexpr\linewidth-2\fboxsep\relax}{\rule{0pt}{6.7pt}\fontsize{6.85}{7.9}\selectfont\bfseries\boldmath\color{white}Total: $251$ ($191$ T1 $\cdot$ $60$ T2)}}}\\
\end{tabular}
\end{minipage}

\vspace{6pt}
\noindent{\color{bordergray}\rule{\linewidth}{0.6pt}}\par
\vspace{3pt}
\noindent{\fontsize{7.4}{9.0}\selectfont\color{mrsislate}%
\textbf{\color{mrsinavy}Reading Guide:}\enspace
Track~I finite-field proofs: Sections~\ref{sec:simplex}--\ref{sec:quad} ($\mu=4$, $\mu=23$)\enspace$\cdot$\enspace
Track~II parity-interface \& carving proofs: Sections~\ref{sec:cyclic}--\ref{sec:carve} ($m=17$, $m=15$, $\eta=5$)\enspace$\cdot$\enspace
Hull attribution \& $0/251$ cyclic census: Section~\ref{sec:ledger} (Table~\ref{tab:master251})\enspace$\cdot$\enspace
$37$ flagship $+2$ certificates \& SHA-256 ledger: Appendix~\ref{app:records}\enspace$\cdot$\enspace
$(n,k)$-sorted full table: Appendix~\ref{app:all251}.\par}
}%
\clearpage
\restoregeometry

\section{Introduction}
\label{sec:intro}

Determining the largest minimum nonzero Hamming weight $\dopt(n,k)$ of a binary linear $[n,k]$ code is one of the oldest finite extremal problems in coding theory \cite{brouwer1993updated,grassl2007codetables}.
Despite five decades of algebraic constructions and computer searches, wide gaps between lower and upper bounds persist even for moderate block lengths $72 \le n \le 240$.
A recurring obstacle in classical lower-bound constructions is not the absence of strong algebraic parent codes---primitive BCH codes, binary Goppa codes \cite{berlekamp1973goppa}, quaternary Hermitian codes, finite-field trace codes \cite{delsarte1975subfield}, and second-order Reed--Muller subcodes \cite{sloane1970weight,macwilliams1977theory} all provide rich distance reserves---but rather the \emph{loss of metric information} incurred when a structured family of cosets or coordinate projections is summarized by a single worst-case minimum distance.

Consider, for instance, Construction~X \cite{sloane1972new} and its multilevel generalizations \cite{blokh1974coding,kasahara1975new}. Given a nested pair of binary linear codes $K \subset V \le \F^N$ with quotient $Q := V/K$ of dimension $r_Q$, standard uniform Construction~X appends an auxiliary $[m, r_Q, d_{\mathrm{aux}}]$ tail code, guaranteeing minimum distance $\min\{d(K), d(V) + d_{\mathrm{aux}}\}$.
When the cosets $q \in Q\setminus\{0\}$ have strongly \emph{nonuniform} coset minimum weights $\cwt_K(q)$---so that only a small fraction attain $d(V)$ while most sit much closer to a target distance $D$---protecting every nonzero direction uniformly by $d_{\mathrm{aux}} = D - d(V)$ pays the full Griesmer penalty $m_{\mathrm{uniform}} \ge g_2(r_Q, D - d(V))$ \cite{griesmer1960bound}.
Similarly, when puncturing or shortening a high-distance parent code, naive coordinate deletion loses up to one distance unit per deleted bit, whereas imposing a low-rank set of shared local parity checks caps the maximum weight on the deleted block strictly below its cardinality.

\subsection{Unified Research Problem, Breakthrough Overview, and Main Contributions}
We study \emph{structured linear extensions and projections under exact distance constraints} (Figs.~\ref{fig:family_breakdown}--\ref{fig:breakthrough_map}; visual Record Wall on p.~2; complete $(n,k)$-indexed table in Appendix~\ref{app:all251}).
Rather than claiming a single tautological algebraic equivalence across heterogeneous constructions, we formulate two complementary constructive paradigms---\emph{graded quotient completion} (primal coset-deficit optimization on finite-field geometries) and \emph{parity-interface extension and dual-parity carving} (dual syndrome-subspace and dual-support optimization on classical cyclic, BCH, and Goppa scaffolds)---that share a common metric-compression principle: algebraic structure compresses an exponential ($2^k$) distance problem onto a low-dimensional quotient, syndrome, or column-sum space on which exact optimization and sharp converse bounds become tractable.

\begin{figure}[htbp]
  \centering
  \includegraphics[width=\textwidth]{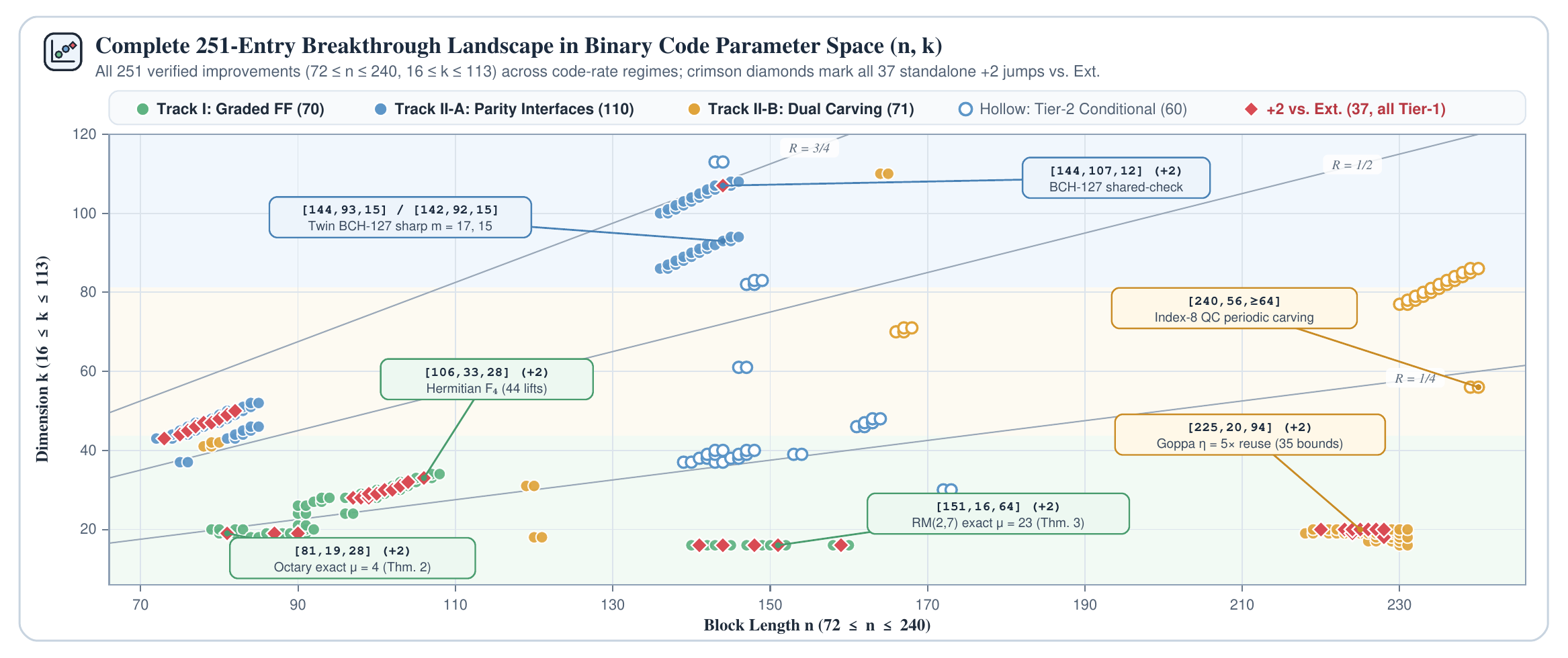}
  \vspace{-6pt}
  \caption{Complete $251$-entry breakthrough landscape across binary code parameter space $(n, k)$ ($72\le n\le 240$, $16\le k\le 113$). Filled circles mark $191$ Tier-$1$ standalone verified bounds; hollow circles mark $60$ Tier-$2$ database-conditional bounds; crimson diamonds highlight all $37$ standalone $+2$ minimum-distance jumps over the propagated external public baseline (\texttt{Ext.}).}
  \label{fig:breakthrough_map}
\end{figure}
Our contributions are fivefold:
\begin{enumerate}
  \item \textbf{Closed-form block-simplex support metrics and octary rigidity (Section~\ref{sec:simplex}, $55$ standalone bounds).}
  Theorem~\ref{thm:simplex} proves a closed-form coset weight formula over $\mathbb{F}_{2^s}$ for blockwise $[2^s-1,s,2^{s-1}]$ simplex expansions, governing $44$ quaternary Hermitian simplex lifts ($[90,19,32]$ through $[108,34,28]$, $12$ by $+2$). On an opposite-shift $\mathbb{F}_8$ trace core ($11$ octary bounds), Theorem~\ref{thm:t8_rigid} proves exact graded-completion optimality $\mu = 4 < 8 = g_2(4,4)$ for $[81,19,28]$ ($+2$) and establishes uniqueness: all $24$ optimal linear maps have image $E_4$ and form a single regular orbit under $S_4$.
  \item \textbf{Extremal alternating-form geometry and exact optimality $\mu=23$ on $\mathrm{RM}(2,7)$ (Section~\ref{sec:quad}, $15$ standalone bounds).}
  For $16$-dimensional quadratic evaluation subcodes $V_{u,v}\subset\mathrm{RM}(2,7)$ over $\mathbb{F}_{128}$, Theorem~\ref{thm:quad} establishes rank-$2$ exclusion, extremal radical incidence $\rho_{\mathrm{rad}}(x)=3$, forced rank distribution $(M_4,M_6)=(21,234)$, prefix dual distance $d^\perp=6$ ($A_6^\perp=169{,}344$), and rank-preserving non-equivalence of $\mathcal{A}_{3,5}$ ($N_{\mathrm{CR6}}=1$) versus $\mathcal{A}_{3,9}$ ($N_{\mathrm{CR6}}=2$, linked to the rank-$1$ APN switching neighbor $x^3+\Tr(x^9)$ \cite{edel2009new}). Moreover, combining a two-weight dual bound ($m\ge 22$) with pair-sum counting on the $7$ trace-$1$ pairs of $R_4$, the Griesmer bound $g_2(7,8)=18$, and Walsh orthogonality, we exclude $m=22$ and prove \emph{exact graded optimality} $\mu(\mathrm{RM}(1,7),V_{3,5};64)=23 < 34 = g_2(8,16)$, strictly saving at least $11$ columns over uniform Construction~X and yielding $[151,16,64]$ ($+2$).
  \item \textbf{Parity-interface extensions and twin sharpness on BCH $[127,78,15]$ (Section~\ref{sec:cyclic}, $110$ verified bounds).}
  Across single-row exact coset layering ($\rho\le 40$, densities down to $3/2^{33}$), hidden primitive BCH $[63,29,14]\subset [63,36,11]$ cores inside stored \texttt{BKLC} tables \cite{bosma1997magma}, nested $[63,29,14]\subset[63,44,8]$ CRT extensions, BCH-$127$ extensions, and folded two-quotient Construction~X, we prove \emph{two sharp interface-length maxima on the exact same parent $[127,78,15]$}: Theorem~\ref{thm:sharp17} proves $m=17$ ($[144,93,15]$, explicitly witnessed by $17$ packed $14$-bit labels) is exact maximum in the $14$-dimensional syndrome space ($a\le 2$) via local rank-$2$ capacity; Lemma~\ref{lem:bisect} (Cyclic Window Bisection) and Theorem~\ref{thm:sharp15} prove $m=15$ ($[142,92,15]$) is exact maximum in the $21$-dimensional syndrome space of $[127,99,7]$ for any single square-stable even group via lossless orbit-graph pruning ($299{,}592\to 13{,}904$ orbits, $1{,}360$ edges, $0$ triangles, $0$ feasible $16$-sets).
  \item \textbf{Dual-parity carving and low-rank constraint reuse (Section~\ref{sec:carve}, $71$ verified bounds).}
  Theorem~\ref{thm:carve} formalizes dual-support mixed carving and shared-check multi-block puncturing with reuse efficiency $\eta = t/r_\sigma$, yielding $\eta=5$ on $8$-divisible Goppa $[240,21,104]$ ($[225,20,94]$, $+2$, and $35$ Goppa bounds) alongside periodic and $|R|=3$ cyclic carvings.
  \item \textbf{Unified hull attribution, structural census, and $251$-entry verified ledger (Section~\ref{sec:ledger} and Appendix~\ref{app:records}).}
  Theorem~\ref{thm:hull} analytically explains observed nontrivial Euclidean hulls \cite{massey1992linear} via core inheritance, doubly-even Gram cancellation, Reed--Muller self-orthogonality, and cyclic hull degrees $\deg\gcd(g,h^*)$. We consolidate all $251$ verified lower bounds ($191$ independently certified Tier-$1$, $60$ conditional Tier-$2$ on Duplichan \cite{duplichan2026database}) against two unified public baselines (Grassl \cite{grassl2007codetables} and the propagated external public baseline \cite{grassl2007codetables,duplichan2026database,seddas2026lincodeevolve,generalisedsi2026}) and prove parameter-level cyclic non-attainability across the entire ledger ($0/251$) alongside representative-level quasi-cyclic audits ($112/152$ non-QC).
\end{enumerate}

\subsection{Relationship to Prior Art}
Our graded completion framework refines classical Construction~X \cite{sloane1972new}, generalized concatenated codes \cite{blokh1974coding,kasahara1975new}, and linear unequal error protection (UEP) codes \cite{masnick1967linear} by keeping exact coset-dependent distance deficits rather than uniform or coarse multi-level bounds, and pairing constructions with exact optimality converses ($\mu=4$ and $\mu=23$). Our quadratic-form analysis builds on second-order Reed--Muller weight distributions \cite{sloane1970weight}, alternating bilinear forms over finite fields \cite{delsarte1975alternating}, Gold sequences \cite{gold1968maximal}, and rank-$1$ APN switching \cite{edel2009new}. Our cyclic/BCH interface bounds complement classical cyclic minimum-distance bounds \cite{vanlint1986minimum,castagnoli1991repeated}, covering-radius theory \cite{cohen1997covering}, and large-scale cyclic-code databases \cite{duplichan2026database}. Importantly, every sharpness or optimality theorem in this paper (Theorems~\ref{thm:t8_rigid}, \ref{thm:quad}, \ref{thm:sharp17}, and~\ref{thm:sharp15}) explicitly states its exact optimization domain and quantifiers; none claims unrestricted global nonexistence beyond its specified fixed-parent interface.

\section{Preliminaries, Global Notation, and Optimization Framework}
\label{sec:framework}

All codes are binary linear unless subscripted by a field cardinality (e.g., $[n,k,d]_q$ over $\mathbb{F}_q$). To avoid notation collisions across finite-field, quadratic, cyclic, and Goppa constructions, Table~\ref{tab:notation} fixes disjoint global symbols enforced throughout Sections~\ref{sec:framework}--\ref{sec:conclusion}.

\begin{table}[htbp]
\centering
\caption{Disjoint Global Notation Enforced Throughout Sections~\ref{sec:framework}--\ref{sec:conclusion}}
\label{tab:notation}
\setlength{\tabcolsep}{10pt}
\renewcommand{\arraystretch}{1.38}
\small
\begin{tabular}{@{}ll@{}}
\toprule
\textbf{Symbol} & \textbf{Reserved Global Meaning} \\
\midrule
$[n,k,d]$, $[n,k,\ge d]$ & Binary linear code ($d(C)=d$ or $\ge d$; $d(\{0\}):=+\infty$) \\
$\dopt(n,k)$, $g_2(k,d)$ & Max.\ binary distance; Griesmer bound $\sum_{i=0}^{k-1}\lceil d/2^i\rceil$ \\
$K \subset V \le \F^N$ & Nested binary core ($\dim K = \kappa$) and ambient prefix $V$ \\
$Q := V/K$, $r_Q$ & Quotient space and its dimension $r_Q := \dim V - \dim K$ \\
$\mathcal{Q} \le \mathbb{F}_{2^s}^n$, $\mathcal{S}(\mathcal{Q})$ & Nonbinary outer code and support set $\{\supp(q):q\in\mathcal{Q}\}$ \\
$H$, $\rho = N-\kappa$ & Full-row-rank parity-check matrix and redundancy \\
$M \in \F^{a\times m}$ & Auxiliary parity-interface check matrix ($a$ rows, $m$ cols) \\
$\cwt_K(s)$, $\cwt_K(x)$ & Coset weight via $\F^N/K \cong \F^\rho$ ($s=Hx^\top$, $x+K\in\F^N/K$) \\
$\Delta_D(q)$, $\mu(K,V;D)$ & Deficit $[D-\cwt_K(q)]_+$; optimal graded tail length \\
$\beta_q$, $\mathcal{A}_{u,v}$, $M_{2\ell}$ & Polar alternating form; $8$-dim form space; rank-$2\ell$ count \\
$N_{\mathrm{CR6}}$, $\mathscr{H}_\lambda$, $\rho_{\mathrm{rad}}(x)$ & Constant-rank-$6$ hyperplane count; hyperplane; radical incidence \\
$g(x), h(x)$ & Cyclic generator \& check polynomials ($g(x)h(x)=x^N-1$) \\
$d_{13}(s)$, $\overline{d}_{14}(s)$ & Quotient-restricted depth $\min\{13,\min_{u\in D,\,L(u)=s}\wt(u)\}$ \& ext.\ depth \\
$\Gamma(\mathcal{L},\gamma)$ & Binary Goppa code (locator $\mathcal{L}$, Goppa polynomial $\gamma$) \\
$B = \bigsqcup B_i$, $r_\sigma$, $\eta$ & Disjoint carving blocks; check rank; reuse efficiency $\eta:=t/r_\sigma$ \\
$\Hull(C)$, $\hhull(C)$ & Euclidean hull $C\cap C^\perp$ and its dimension $\dim\Hull(C)$ \\
$A_w(C)$, $A_w^\perp(C)$ & Primal and dual ($A_w(C^\perp)$) weight enumerators \\
\bottomrule
\end{tabular}
\end{table}

\subsection{Admissible Linear Extensions and Graded Deficit Optimization}
We first record the exact distance identities underlying both our primal quotient completions (Sections~\ref{sec:simplex}--\ref{sec:quad}) and our dual parity-interface extensions (Section~\ref{sec:cyclic}).

\begin{proposition}[Exact Parity-Interface and Quotient Extensions]
\label{prop:ext}
Let $K = \ker H \le \F^N$ have full-row-rank $H \in \F^{\rho\times N}$ ($\rho = N-\kappa$) and minimum distance $d(K) = \delta$.
\begin{enumerate}
  \item[(a)] \emph{(Block-check parity interface.)} For $X \in \F^{\rho\times m}$ and $M \in \F^{a\times m}$, set $H' := \bigl[\begin{smallmatrix}H & X\\ 0 & M\end{smallmatrix}\bigr] \in \F^{(\rho+a)\times(N+m)}$. Then $K' := \ker H'$ has dimension $\kappa + m - \rank M$ and exact minimum distance (with $\min\varnothing := +\infty$)
  \begin{equation}
    \label{eq:ext_id}
    d(K') = \min\Bigl\{\,\delta,\; \min_{0\ne t\in\ker M}\bigl[\wt(t) + \cwt_K(Xt^\top)\bigr]\,\Bigr\}.
  \end{equation}
  \item[(b)] \emph{(General quotient extension.)} Let $W$ be an $\F$-vector space and let $f:W\to\F^N$, $g:W\to\F^m$ be linear maps with $\bar{f}(w) := f(w)+K \in \F^N/K$ satisfying $\ker\bar{f}\cap\ker g = \{0\}$. Then $C := \{(k+f(w), g(w)) : k\in K, w\in W\} \le \F^{N+m}$ has dimension $\kappa + \dim W$ and exact minimum distance
  \begin{equation}
    \label{eq:quot_ext}
    d(C) = \min\Bigl\{\,\delta,\; \min_{0\ne w\in W}\bigl[d_H(f(w),K) + \wt(g(w))\bigr]\,\Bigr\}.
  \end{equation}
\end{enumerate}
\end{proposition}

\begin{proof}
(a) Full row rank of $H$ gives $\rank H' = \rho + \rank M$, so $\dim K' = (N+m)-(\rho+\rank M) = \kappa+m-\rank M$. Any nonzero $(u,t)\in\ker H'$ satisfies $Hu^\top = Xt^\top$ and $Mt^\top = 0$; minimizing $\wt(u)+\wt(t)$ over $t=0$ ($u\in K\setminus\{0\}$) and $t\in\ker M\setminus\{0\}$ gives \eqref{eq:ext_id}.
(b) The linear map $(k,w)\mapsto(k+f(w),g(w))$ is injective iff $k+f(w)=0$ and $g(w)=0$ imply $w=0$, which is precisely $\ker\bar{f}\cap\ker g = \{0\}$. Grouping nonzero codewords by $w=0$ versus $w\ne 0$ gives \eqref{eq:quot_ext}.
\end{proof}

Note two critical domain boundaries of Proposition~\ref{prop:ext}: (i)~both \eqref{eq:ext_id} and \eqref{eq:quot_ext} embed $K\times\{0\}$ as a subcode, so $d(K'), d(C) \le \delta$; lifting an odd distance $\delta\to\delta+1$ requires breaking the zero-tail embedding of $K$ (e.g., via an overall parity-check extension); (ii)~setting $m=0$ ($\ker g = W$) in \eqref{eq:quot_ext} covers fixed-length augmentation ($K \subset C \le \F^N$), whereas $\ker\bar{f}\ne\{0\}$ covers pure-tail codewords (as in Theorem~\ref{thm:sharp17}).

Specializing \eqref{eq:quot_ext} to a fixed nested pair $K\subset V\le \F^N$ with quotient $Q := V/K$ ($\dim Q = r_Q \ge 1$), target distance $D \in \mathbb{Z}_{\ge 1}$ with $D \le d(K)$, and linear tail map $\tau:Q\to\F^m$ ($C_\tau := \{(v,\tau(v+K)):v\in V\}$) yields the \emph{graded quotient-completion optimization problem}:
\begin{equation}
  \label{eq:mu_def}
  \begin{aligned}
    \mu(K,V;D) := \min\bigl\{m\in\mathbb{Z}_{\ge 0} :&\ \exists\,\text{linear }\tau:Q\to\F^m,\\
    &\wt(\tau(q))\ge \Delta_D(q)\ \forall q\ne 0\bigr\},
  \end{aligned}
\end{equation}
where $\Delta_D(q) := \max(0, D - \cwt_K(q))$. By comparison, uniform Construction~X on the same fixed pair $(K,V)$ requires a tail code of minimum distance $\Delta_{\max}:=\max_{q\ne 0}\Delta_D(q)$, incurring the Griesmer lower bound $m_{\mathrm{uniform}} \ge g_2(r_Q, \Delta_{\max})$.

\begin{proposition}[Averaging Lower Bound for Graded Completion]
\label{prop:avg}
Let $K \subset V \le \F^N$ satisfy $d(K)\ge D$ and $\dim(V/K)=r_Q\ge 1$. Then
\begin{equation}
  \label{eq:avg_lb}
  \mu(K,V;D) \ge \left\lceil \frac{1}{2^{r_Q-1}} \sum_{0\ne q\in Q} \Delta_D(q) \right\rceil.
\end{equation}
If $2^{r_Q-1} \mid \sum_{q\ne 0}\Delta_D(q)$, equality forces every coordinate functional of an optimal $\tau$ to be nonzero and every deficit constraint to hold with equality.
\end{proposition}

\begin{proof}
Each coordinate $j\in\{1,\dots,m\}$ of $\tau$ is a linear functional $\alpha_j\in Q^*$ whose support $\supp(\alpha_j):=\{q\in Q:\alpha_j(q)=1\}$ has size $2^{r_Q-1}$ if $\alpha_j\ne 0$ and $0$ otherwise. Summing $\wt(\tau(q))\ge \Delta_D(q)$ over $q\in Q\setminus\{0\}$ gives $m\cdot 2^{r_Q-1} \ge \sum_{j=1}^m |\supp(\alpha_j)| = \sum_{q\ne 0}\wt(\tau(q)) \ge \sum_{q\ne 0}\Delta_D(q)$, yielding \eqref{eq:avg_lb} and the divisibility-tightness condition.
\end{proof}

\subsection{Complement-Coset Projection Ceiling for Inward Carving}
Complementary to extending a core $K$ outward, inward carving deletes a coordinate block $B \subset \{1,\dots,n\}$ from a low-codimension subcode $C_0 \subseteq C$:

\begin{proposition}[Complement-Coset Projection Ceiling]
\label{prop:proj_ceil}
Let $C_0 \le \F^n$ be a binary linear code, let $B\subset\{1,\dots,n\}$, and set $P := \pi_B(C_0) \le \F^{|B|}$. Then
\begin{equation}
  \label{eq:proj_ceil}
  \max_{c\in C_0} \wt(c_B) = |B| - d_H(\mathbf{1}_B, P),
\end{equation}
and consequently $d(\Punct_B(C_0)) \ge d(C_0) - |B| + d_H(\mathbf{1}_B, P)$.
\end{proposition}

\begin{proof}
For every $p\in P$, $\wt(p) = |B| - d_H(p,\mathbf{1}_B)$; maximizing over $p\in P$ yields \eqref{eq:proj_ceil}. For any $c\in C_0$ with $c|_{\bar B}\ne 0$, $\wt(c|_{\bar B}) = \wt(c) - \wt(c_B) \ge d(C_0) - \max_{c'\in C_0}\wt(c'_B)$.
\end{proof}

Propositions~\ref{prop:ext}--\ref{prop:proj_ceil} provide a clean, non-tautological optimization language: outward extensions lower-bound coset weights $\cwt_K(s)$, while inward carvings lower-bound the all-one complement-coset distance $d_H(\mathbf{1}_B, P)$. Note that outward and inward constructions are not claimed to be categorically dual; rather, both exploit exact local metric structure.

\section{Graded Completions via Block-Simplex Metrics and Octary Trace Rigidity}
\label{sec:simplex}

We now instantiate graded quotient completion on finite-field scaffolds over $\mathbb{F}_4$ and $\mathbb{F}_8$, establishing a closed-form support metric for blockwise simplex expansions and an exact optimality and rigidity theorem for an octary trace extension ($55$ standalone Tier-$1$ lower bounds total).

\subsection{Closed-Form Block-Simplex Support Metric over $\mathbb{F}_{2^s}$}

\begin{theorem}[Block-Simplex Support Metric]
\label{thm:simplex}
Let $s \ge 2$, let $\mathcal{Q} \le \mathbb{F}_{2^s}^n$ be an $\mathbb{F}_{2^s}$-linear code of minimum distance $d(\mathcal{Q})$, and let $\phi:\mathbb{F}_{2^s}^n \to \F^{(2^s-1)n}$ apply the $\F$-linear $[2^s-1, s, 2^{s-1}]$ binary simplex embedding coordinatewise (mapping $0\mapsto \mathbf{0}_{2^s-1}$ and each nonzero symbol to a distinct weight-$2^{s-1}$ simplex codeword). Set $K := \phi(\mathcal{Q})$ ($\dim K = s\dim_{\mathbb{F}_{2^s}}(\mathcal{Q})$, $d(K) = 2^{s-1}d(\mathcal{Q})$), and let $\mathcal{S}(\mathcal{Q}) := \{\supp(q) : q\in\mathcal{Q}\} \subseteq \F^n$ identify each codeword support with its binary indicator. Then for every binary block mask $b \in \F^n$:
\begin{equation}
  \label{eq:simplex_metric}
  \cwt_K(b \otimes \mathbf{1}_{2^s-1}) = (2^{s-1}-1)\wt(b) + 2^{s-1}\min_{S\in\mathcal{S}(\mathcal{Q})} d_H(b, S).
\end{equation}
Moreover, if $b \ne 0$, then $b \otimes \mathbf{1}_{2^s-1} \notin K$.
\end{theorem}

\begin{proof}
Since $s\ge 2$, every nonzero codeword of the $[2^s-1,s,2^{s-1}]$ simplex code has even weight $2^{s-1}$. Hence every $(2^s-1)$-bit block of $\phi(q)$ has even weight ($0$ or $2^{s-1}$), whereas every active block ($b_j=1$) of $b\otimes\mathbf{1}_{2^s-1}$ has odd weight $2^s-1$; thus $b\otimes\mathbf{1}_{2^s-1}\notin K$ whenever $b\ne 0$.
Fix $q\in\mathcal{Q}$ with support $S := \supp(q)$ and let $A := \supp(b)$. On each block $j\in\{1,\dots,n\}$, the binary weight of $(b\otimes\mathbf{1}_{2^s-1}+\phi(q))_j$ is:
$0$ if $j\notin A\cup S$; $2^{s-1}$ if $j\in S\setminus A$; $2^s-1$ if $j\in A\setminus S$; and $(2^s-1)-2^{s-1} = 2^{s-1}-1$ if $j\in A\cap S$. Summing over $j=1,\dots,n$:
\begin{align*}
  &\wt\bigl(b\otimes\mathbf{1}_{2^s-1} + \phi(q)\bigr) \\
  &\quad = (2^s-1)|A\setminus S| + (2^{s-1}-1)|A\cap S| + 2^{s-1}|S\setminus A| \\
  &\quad = (2^{s-1}-1)\bigl(|A\setminus S|+|A\cap S|\bigr) + 2^{s-1}|A\triangle S| \\
  &\quad = (2^{s-1}-1)\wt(b) + 2^{s-1} d_H(b, S).
\end{align*}
Minimizing over all $q\in\mathcal{Q}$ (equivalently over $S\in\mathcal{S}(\mathcal{Q})$) establishes \eqref{eq:simplex_metric}.
\end{proof}

\subsection{Quaternary Hermitian Simplex Lifts ($44$ Standalone Bounds, $12$ by $+2$)}
Specializing Theorem~\ref{thm:simplex} to $s=2$ ($q=4$) gives $\cwt_{\phi(\mathcal{Q})}(b\otimes\mathbf{1}_3) = \wt(b) + 2\min_{S\in\mathcal{S}(\mathcal{Q})} d_H(b, S)$. In particular, for $b = \mathbf{1}_n$ (and replacing $\phi(q)$ by $\phi(v+q)$ for a fixed $v\in\mathbb{F}_4^n$), we recover the complemented simplex formula $d(\langle\phi(\mathcal{Q}), \mathbf{1}_{3n}+\phi(v)\rangle) = \min\{2d(\mathcal{Q}),\, 3n - 2\max_{q\in\mathcal{Q}}\wt_4(v+q)\}$.

Starting from a single quaternary Hermitian self-orthogonal $[30,9,16]_4$ code $\mathcal{Q}$ (generating an $18$-dimensional doubly-even binary core $K=\phi(\mathcal{Q})$ of exact minimum distance $32$), we obtain a unified family of $44$ standalone Tier-$1$ lower bounds ($12$ by $+2$) spanning two dimension regimes:
\begin{enumerate}
  \item \emph{Single-coset complement lifts ($k=19$, $6$ bounds, $2$ by $+2$):} For any odd-weight $v\in \mathcal{Q}^{\perp_H}$ (necessarily $v\notin\mathcal{Q}$ since Hermitian self-orthogonality forces every codeword of $\mathcal{Q}$ to have even weight), $\langle x,x\rangle_H = \wt_4(x)\bmod 2$ yields $\langle v+q,v+q\rangle_H = 1$, so $\wt_4(v+q) \le 29$ for every $q\in\mathcal{Q}$. Thus $3(30)-2(29)=32=2d(\mathcal{Q})$, yielding $[90,19,32]$ ($+2$, exact $2^{19}$ enumeration) and $5$ punctured/extended descendants across $n=86..91$ (including $[87,19,30]$, $+2$).
  \item \emph{Continuous multi-dimensional block-mask chains ($k=20..34$, $38$ bounds, $10$ by $+2$):} Appending $r_Q \in \{2,\dots,16\}$ independent block-constant masks $b_i\in\F^{30}$ with short binary tails yields a nested chain across $n=90..108$: for $k=20..28$ ($19$ bounds, all independently verified by both full $2^k$ Gray-code enumeration and Theorem~\ref{thm:simplex}), this reaches $[90,21,29]$, $[90,24,27]$, $[90,26,25]$, $[92,27,25]$, $[93,28,25]$, $[96,24,29]$, and $[96,28,27]$ (using $r_Q=10$ masks with two $[3,2,2]$ simplex tail blocks), whose overall parity extension gives $[97,28,28]$ ($+2$) and coordinate copies yield $[98,28,28]$ ($+2$), $[99,28,28]$ ($+2$), and $[100,28,28]$ ($+1$). Extending the same $28$-row $[96,28,27]$ base by $1$--$6$ additional block-constant mask rows ($k=29..34$, $19$ bounds) yields six odd-distance parents $[98,29,27]$, $[100,30,27]$, $[102,31,27]$, $[103,32,27]$, $[105,33,27]$, and $[107,34,27]$, whose overall parity extensions and zero-core tail-column copies yield $13$ distance-$28$ codes up to $[108,34,28]$, including seven $+2$ improvements ($[99,29,28]$, $[100,29,28]$, $[101,30,28]$, $[102,30,28]$, $[103,31,28]$, $[104,32,28]$, $[106,33,28]$).
\end{enumerate}

Because nonzero $\mathbb{F}_4$-scalar multiples share identical supports, $|\mathcal{S}(\mathcal{Q})| \le 1 + (4^9-1)/3 = 87{,}382$ (explicitly $84{,}422$ distinct supports for our matrix, archived with all generator matrices and mask chains in the supplementary verification bundle). Evaluating \eqref{eq:simplex_metric} deterministically across all $75{,}775$ distinct masks generated by the $k=29..34$ mask-chain codes independently certifies exact minimum distances for all $19/19$ high-dimension codes without approximating or relying on any external database.

\subsection{Opposite-Shift Octary Trace Codes and Exact Four-Column Rigidity ($11$ Standalone Bounds)}
Distinct from the single-simplex core of Theorem~\ref{thm:simplex}, our opposite-shift octary trace family ($11$ standalone bounds across $n=79..88$, $k=18..20$, including $[81,19,28]$ ($+2$), $[82,20,27]$, and $[83,20,28]$; all $11/11$ independently verified by full $2^k$ Gray-code enumeration) constructs $11$ cyclic $7$-bit blocks over $\mathbb{F}_8 = \F[x]/(x^3+x+1)$ ($\alpha = x\bmod (x^3+x+1)$) by superposing \emph{opposite} cyclic trace shifts \cite{delsarte1975subfield}: on block $j$, a $2$-dimensional $\mathbb{F}_8$-linear message evaluates $\Tr_{\mathbb{F}_8/\F}(v_j \alpha^{+h})$ while an independent $3$-dimensional $\mathbb{F}_8$-linear message evaluates $\Tr_{\mathbb{F}_8/\F}(w_j \alpha^{-h})$ ($h=0,\dots,6$).
Because the forward and reverse traces span complementary $3$-dimensional simplex codes inside the $6$-dimensional even-weight hyperplane of $\F^7$, the resulting $15$-dimensional core $K \le \F^{77}$ ($d(K)=28$) is \emph{not} governed by a single $[7,3,4]$ simplex block (indeed, an $[11,5,7]_8$ single-simplex code could never produce a weight-$26$ block-constant coset), yet admits a $4$-dimensional block-constant quotient $Q = V/K \cong \F^4$ whose deficit geometry is algebraically rigid:

\begin{theorem}[Exact Optimality and Rigidity of Octary ${[81,19,28]}$]
\label{thm:t8_rigid}
Fix $\mathbb{F}_8 = \F[x]/(x^3+x+1)$ ($x\leftrightarrow 2$, encoding $3$ bits per $\mathbb{F}_8$ coordinate LSB-first so entry $(r,j)$ unpacks from column integer $p_{\pm,j}$ as $G_{\pm,rj} = (p_{\pm,j} \gg 3(r-1))\mathbin{\&}7$), and define the $77$-bit opposite-shift octary trace core $K\le\F^{77}$ ($\dim K=15$) via the $11$ packed columns of $G_+\in\mathbb{F}_8^{2\times 11}$ and $G_-\in\mathbb{F}_8^{3\times 11}$:
\begin{align*}
  G_+ &= (39, 51, 21, 34, 52, 22, 21, 39, 51, 8, 1), \\
  G_- &= (428, 190, 282, 390, 130, 260, 228, 374, 466, 8, 64),
\end{align*}
together with the $4$-dimensional block-constant quotient $Q = V/K \cong \F^4$ generated by the four $11$-bit block masks $F = (1599, 245, 350, 915)$ (expanding each $1$-bit to $\mathbf{1}_7$). Then $d(K)=28$, and the $15$ nonzero coset minima $\cwt_K(q)$ take value $28$ at a unique $q_0$ ($\Delta_{28}=0$), $24$ at exactly two elements $q_1,q_2$ ($\Delta_{28}=4$), and $26$ at the remaining $12$ elements ($\Delta_{28}=2$), satisfying the additive compatibility relation $q_1 \oplus q_2 = q_0$. Consequently:
\begin{enumerate}
  \item[(a)] The optimal graded tail length is exact: $\mu(K,V;28) = 4$, strictly half the uniform Construction~X Griesmer lower bound $g_2(4,4) = 8$.
  \item[(b)] Every optimal $4$-column linear completion $\tau:Q\to\F^4$ satisfies $\ker\tau = \langle q_0\rangle$, $\tau(q_1)=\tau(q_2)=\mathbf{1}_4$, and $\operatorname{Im}(\tau) = E_4$ (the $[4,3,2]$ even-weight hyperplane). All $24$ optimal maps form a single regular orbit under the tail coordinate permutation group $S_4$.
\end{enumerate}
\end{theorem}

\begin{proof}
From the explicit matrices $(G_+, G_-, F)$ above, direct enumeration over all $2^{15}$ codewords of $K$ and all $15$ nonzero cosets in the LSB-first basis $(1,2,4,8)$ of $Q$ (corresponding to the four masks $F$) verifies $d(K)=28$, $q_0 = 1$, $\{q_1,q_2\} = \{14,15\}$, and $\cwt_K(q)=26$ for the remaining $12$ cosets, so $q_1 \oplus q_2 = 14 \oplus 15 = 1 = q_0$.

(a) Since $\Delta_{28}(q_1) = 4$, every feasible linear completion $\tau:Q\to\F^m$ satisfies $m \ge \wt(\tau(q_1)) \ge 4$. Conversely, mapping the basis $(1,2,4,8)$ of $Q$ to $(0000, 1100, 1010, 1001)$ satisfies $\wt(\tau(q)) \ge \Delta_{28}(q)$ for all $q\ne 0$ and yields $[81,19,28]$ ($+2$, confirmed by full $2^{19}$ enumeration), proving $\mu(K,V;28) = 4$.
(b) Let $\tau:Q\to\F^4$ be any feasible $4$-column completion. Because $\wt(\tau(q_1)), \wt(\tau(q_2)) \ge 4$ in $\F^4$, necessarily $\tau(q_1) = \tau(q_2) = \mathbf{1}_4$. By linearity, $\tau(q_0) = \tau(q_1\oplus q_2) = \mathbf{1}_4 \oplus \mathbf{1}_4 = 0$, so $\langle q_0\rangle \subseteq \ker\tau$. Every $q\in Q\setminus\{0,q_0\}$ has $\Delta_{28}(q)\ge 2$, forcing $\tau(q)\ne 0$; thus $\ker\tau = \langle q_0\rangle$, $\dim\operatorname{Im}\tau = 3$, and every nonzero word in $\operatorname{Im}\tau$ has weight $\ge 2$. The unique binary $[4,3,\ge 2]$ code is $E_4$, proving $\operatorname{Im}\tau = E_4$.

Finally, extend $\{q_0,q_1\}$ to a basis $\{q_0,q_1,u,v\}$ of $Q$. With $\tau(q_0)=0$ and $\tau(q_1)=\mathbf{1}_4$ fixed, $\tau$ is uniquely determined by an isomorphism $\langle u,v\rangle \xrightarrow{\sim} E_4/\langle\mathbf{1}_4\rangle \cong \F^2$ ($|\mathrm{GL}_2(\F)|=6$ choices) together with independent lifts of $\tau(u)$ and $\tau(v)$ modulo $\mathbf{1}_4$ ($2^2=4$ choices), yielding exactly $6\cdot 4 = 24$ optimal linear maps. Any coordinate permutation $\pi\in S_4$ fixing a surjective map $\tau:Q\to E_4$ must fix $E_4$ pointwise (in particular all six weight-$2$ vectors), hence $\pi = \mathrm{id}$. Since $S_4$ preserves Hamming weight and has order $24$, its action on the $24$ optimal completions is simply transitive.
\end{proof}

\begin{figure}[htbp]
  \centering
  \includegraphics[width=\textwidth]{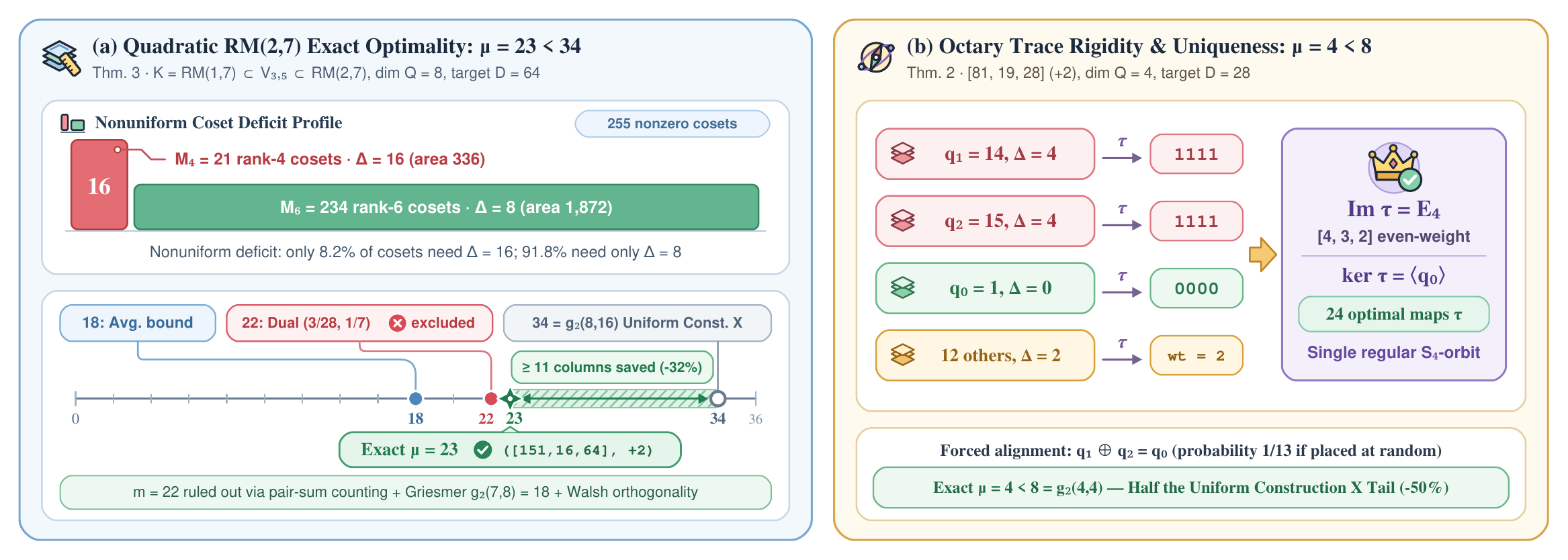}
  \vspace{-4pt}
  \caption{Two exact graded-completion optimality theorems on distinct finite-field scaffolds. Left (Theorem~\ref{thm:quad}): on $K=\mathrm{RM}(1,7)\subset V_{3,5}\subset\mathrm{RM}(2,7)$ ($D=64$), averaging gives $\mu\ge 18$, a two-weight dual bound gives $\mu\ge 22$, and pair-sum counting with the Griesmer bound $g_2(7,8)=18$ and Walsh orthogonality excludes $m=22$, proving exact $\mu=23 < 34 = g_2(8,16)$. Right (Theorem~\ref{thm:t8_rigid}): on the octary trace completion $[81,19,28]$ ($D=28$), $q_1\oplus q_2=q_0$ forces exact $\mu=4 < 8 = g_2(4,4)$ and unique image $E_4$.}
  \label{fig:graded_opt}
\end{figure}

\begin{remark}
Under a uniform random placement of two deficit-$4$ elements and one deficit-$0$ element among the $15$ nonzero vectors of $\F^4$, the relation $q_1\oplus q_2 = q_0$ holds with probability $1/13$ (once $\{q_1,q_2\}$ is fixed, only $q_1\oplus q_2$ among the remaining $13$ vectors works). The enumerated octary trace profile realizes this exact additive compatibility (Fig.~\ref{fig:graded_opt}, right).
\end{remark}

\section{Quadratic Subcodes of $\mathrm{RM}(2,7)$: Extremal Alternating-Form Geometry and Exact Optimality $\mu=23$}
\label{sec:quad}

Our strongest graded-versus-uniform separation---and our second exact graded-completion optimality theorem---arises on $128$-bit quadratic evaluation subcodes of the second-order Reed--Muller code $\mathrm{RM}(2,7)$ \cite{sloane1970weight,macwilliams1977theory}.

\subsection{Polarization Quotient and Exact Affine-Coset Spectrum}
Identify $E := \F^7 \cong \mathbb{F}_{128} = \F[X]/(X^7+X+1)$ (integer representation $x = \sum_{j=0}^6 x_j 2^j$ matching $\sum_{j=0}^6 x_j X^j$) and let $\Tr:\mathbb{F}_{128}\to\F$ be the absolute trace. For exponent pairs $(u,v) \in \{(3,5),(3,9),(9,5)\}$, define the $16$-dimensional binary code $V_{u,v} \subset \mathrm{RM}(2,7)$ of length $128$ consisting of all evaluations
\begin{equation}
  \label{eq:quad_eval}
  f_{a,b,c,e}(x) := \Tr(ax + bx^u + cx^v) + e \quad (x\in\mathbb{F}_{128}),
\end{equation}
with $a,b\in\mathbb{F}_{128}$ and $c,e\in\F$. Setting $b=c=0$ recovers the exact $8$-dimensional first-order Reed--Muller core $K := \mathrm{RM}(1,7) = [128,8,64]$ (nonzero weights $\{64^{254}, 128^1\}$). Each $q = (b,c) \in Q := V_{u,v}/K \cong \F^8$ defines the quadratic representative $f_q := f_{0,b,c,0}$ and its polar alternating bilinear form $\beta_q \in \Alt(E)$:
\begin{equation}
  \label{eq:polar}
  \beta_q(x,y) := f_q(x+y) + f_q(x) + f_q(y) + f_q(0).
\end{equation}

\begin{lemma}[Polarization Quotient and Affine-Coset Spectrum \cite{sloane1970weight,delsarte1975alternating,macwilliams1977theory}]
\label{lem:pol_spec}
The polarization map $f \mapsto \beta_f$ induces a linear isomorphism $\mathrm{RM}(2,7)/\mathrm{RM}(1,7) \xrightarrow{\sim} \Alt(\F^7)$ ($\dim \Alt(\F^7) = \binom{7}{2} = 21$). For every $q\in Q$, $\rank(\beta_q) = 2\ell \in \{0,2,4,6\}$ is even, the Walsh transform values satisfy $|\widehat{f}_q(a)| \in \{0, 2^{7-\ell}\}$, and the affine coset $f_q + \mathrm{RM}(1,7)$ has exact weight distribution:
\begin{itemize}
  \item $2^{2\ell}$ codewords of weight $64 - 2^{6-\ell}$ and $2^{2\ell}$ of weight $64 + 2^{6-\ell}$;
  \item $256 - 2^{2\ell+1}$ codewords of weight $64$.
\end{itemize}
In particular, $\cwt_K(q) = 64 - 2^{6-\ell}$ (giving coset minima $0, 32, 48, 56$ for ranks $0, 2, 4, 6$).
\end{lemma}

\begin{proof}
Every alternating bilinear form over $\F$ has even rank $2\ell$ and arises as the polarization of a quadratic polynomial $f\in\mathrm{RM}(2,7)$ whose kernel under $f\mapsto\beta_f$ is precisely $\mathrm{RM}(1,7)$; since $\dim(\mathrm{RM}(2,7)/\mathrm{RM}(1,7)) = \binom{7}{2} = \dim\Alt(\F^7)$, polarization is an isomorphism. For any $q\in Q$ with radical $R := \operatorname{rad}(\beta_q)$ ($\dim R = 7-2\ell$), squaring the Walsh transform $\widehat{f}_q(a) := \sum_{x\in E}(-1)^{f_q(x)+\Tr(ax)}$ and substituting $y = x+z$ yields
\begin{align*}
  |\widehat{f}_q(a)|^2 &= \sum_{z\in E}(-1)^{f_q(z)+\Tr(az)}\sum_{x\in E}(-1)^{\beta_q(x,z)} \\
  &= 2^7\sum_{z\in R}(-1)^{f_q(z)+\Tr(az)}.
\end{align*}
Because $\beta_q$ vanishes on $R$ and $f_q(0)=0$, $z\mapsto f_q(z)+\Tr(az)$ is linear on $R$; hence the inner sum is either $0$ or $|R| = 2^{7-2\ell}$, giving $|\widehat{f}_q(a)|^2 \in \{0, 2^{14-2\ell}\}$ and $|\widehat{f}_q(a)| \in \{0, 2^{7-\ell}\}$. By Parseval's identity $\sum_{a\in E}|\widehat{f}_q(a)|^2 = 2^{14}$, exactly $2^{2\ell}$ values of $a$ attain $|\widehat{f}_q(a)| = 2^{7-\ell}$ and the remaining $128 - 2^{2\ell}$ vanish. Since $\wt(f_q + \Tr(ax) + e) = 64 - \frac{1}{2}(-1)^e \widehat{f}_q(a)$, varying $e\in\F$ yields $2^{2\ell}$ words each of weight $64\pm 2^{6-\ell}$ and $2(128 - 2^{2\ell}) = 256 - 2^{2\ell+1}$ words of weight $64$ (valid uniformly for $\ell=0$ as well, yielding $A_0=A_{128}=1, A_{64}=254$).
\end{proof}

Let $\mathcal{A}_{u,v} := \{\beta_q : q\in Q\} \le \Alt(E)$, let $M_{2\ell} := |\{q\ne 0 : \rank(\beta_q)=2\ell\}|$, let $R_4 := \{q\ne 0 : \rank(\beta_q)=4\}$, and for each $x\in E\setminus\{0\}$ let $\rho_{\mathrm{rad}}(x) := |\{q\ne 0 : \beta_q(x,\cdot)=0\}|$ denote its radical incidence count. Let $N_{\mathrm{CR6}}$ count $7$-dimensional hyperplanes $\mathscr{H} \subset \mathcal{A}_{u,v}$ whose $127$ nonzero forms all have constant rank $6$.

\subsection{Extremal Geometry, Hyperplane Invariant, and Exact Optimality $\mu=23$}

\begin{theorem}[Extremal Alternating-Form Geometry, Hyperplane Invariant, and Exact Optimality]
\label{thm:quad}
For all three exponent pairs $(u,v) \in \{(3,5),(3,9),(9,5)\}$ on $\mathbb{F}_{128}$:
\begin{enumerate}
  \item[(a)] \emph{(Injectivity, rank-$2$ exclusion, and forced spectrum.)} The map $q\mapsto \beta_q$ is injective ($\dim\mathcal{A}_{u,v}=8$), the Gold hyperplane $\mathscr{H}_{\mathrm{G}} = \{c=0\}$ has constant rank $6$ \cite{gold1968maximal}, and $\mathcal{A}_{u,v}$ contains no rank-$2$ forms ($M_2=0$). Consequently, $\rho_{\mathrm{rad}}(x)=3$ for every $x\in\F^7\setminus\{0\}$, uniquely forcing $(M_4,M_6)=(21,234)$, the exact $6$-weight prefix enumerator $\{48^{336}, 56^{14976}, 64^{34910}, 72^{14976}, 80^{336}, 128^1\}$, and exact prefix dual distance $d^\perp(V_{u,v}) = 6$ ($A_2^\perp = A_4^\perp = 0$, $A_6^\perp = 169{,}344$).
  \item[(b)] \emph{(Hyperplane count and space non-equivalence.)} $N_{\mathrm{CR6}} = 2^{8-\dim\langle R_4\rangle}$. Explicitly, $N_{\mathrm{CR6}}(3,5) = N_{\mathrm{CR6}}(9,5) = 1$ ($\dim\langle R_4\rangle = 8$), whereas $N_{\mathrm{CR6}}(3,9) = 2$ ($\dim\langle R_4\rangle = 7$, intersecting in $63$ nonzero rank-$6$ forms and linked to the rank-$1$ APN switching neighbor $x^3+\Tr(x^9)$ \cite{edel2009new}). Hence $\mathcal{A}_{3,5}$ and $\mathcal{A}_{3,9}$ are non-equivalent under rank-preserving linear equivalence despite sharing identical weight spectra and radical incidence.
  \item[(c)] \emph{(Exact graded optimality and $11$-column separation.)} For the fixed nested pair $(K, V_{3,5}) = (\mathrm{RM}(1,7), V_{3,5})$ at target distance $D=64$, the optimal graded tail length is exact:
  \begin{equation}
    \label{eq:exact_mu23}
    \mu\bigl(\mathrm{RM}(1,7),\, V_{3,5};\, 64\bigr) = 23 < 34 = g_2(8,16),
  \end{equation}
  attained by $[151,16,64]$ ($+2$) and strictly saving at least $11$ columns over uniform Construction~X on $(K,V_{3,5})$.
\end{enumerate}
\end{theorem}

\begin{proof}
\textbf{Part (a).} Write $u=2^i+1$ and $v=2^j+1$ with $i\ne j\in\{1,2,3\}$. Expanding $\beta_q(x,y) = \Tr(y\, L_{b,c}(x))$ yields the polar linearized polynomial
\begin{equation}
  \label{eq:polar_lin}
  L_{b,c}(X) = b X^{2^i} + b^{2^{7-i}} X^{2^{7-i}} + c\bigl(X^{2^j} + X^{2^{7-j}}\bigr).
\end{equation}
The four exponents $\{i, 7-i, j, 7-j\}$ are distinct modulo $7$ and omit a Frobenius pair $\{t, 7-t\}$; hence $L_{b,c} \equiv 0 \iff b=c=0$, proving injectivity of $q\mapsto \beta_q$ and $\dim\mathcal{A}_{u,v}=8$. On the Gold hyperplane $\mathscr{H}_{\mathrm{G}}=\{c=0\}$ ($b\ne 0$), raising $L_{b,0}(x) = b x^{2^i} + b^{2^{7-i}} x^{2^{7-i}} = 0$ to the $2^i$-th power gives $b^{2^i} x^{2^{2i}} + b x = 0$, i.e., $x^{2^{2i}-1} = b^{1-2^i}$ for $x\ne 0$. Because $\gcd(2^{2i}-1, 127) = 1$, this has a unique nonzero root in $\mathbb{F}_{128}$, proving $\dim\operatorname{rad}(\beta_{b,0}) = 1$ and constant rank $6$ on $\mathscr{H}_{\mathrm{G}}$. Conversely, any rank-$2$ alternating form $\Tr(\xi x)\Tr(\zeta y)+\Tr(\zeta x)\Tr(\xi y)$ ($\xi,\zeta\in\mathbb{F}_{128}$ $\F$-independent) has polar linearized polynomial $\sum_{t=1}^6 (\xi\zeta^{2^t}+\zeta\xi^{2^t}) X^{2^t}$. Setting $z := \xi/\zeta \notin \F$, any vanishing coefficient requires $z^{2^t} = z$, hence $z\in\mathbb{F}_{2^{\gcd(t,7)}}=\F$ for $1\le t\le 6$, impossible; thus all six coefficients are nonzero. Since \eqref{eq:polar_lin} vanishes on the omitted pair $\{t,7-t\}$, $\mathcal{A}_{u,v}$ contains no rank-$2$ forms ($M_2 = 0$).

Fix any $x\in E\setminus\{0\}$ and consider the linear evaluation map $\Phi_x:\mathcal{A}_{u,v}\to x^\perp \cong \F^6$ sending $\beta\mapsto \beta(x,\cdot)$ (well-defined since $\beta(x,x)=0$). Restricted to the $7$-dimensional constant-rank-$6$ Gold hyperplane $\mathscr{H}_{\mathrm{G}}=\{c=0\}$, $\dim \mathscr{H}_{\mathrm{G}} = 7 > 6 = \dim x^\perp$ implies $\dim\ker(\Phi_x|_{\mathscr{H}_{\mathrm{G}}}) \ge 1$, so every $x\ne 0$ lies in the radical of at least one nonzero form in $\mathscr{H}_{\mathrm{G}}$. On the other hand, each of the $127$ nonzero rank-$6$ forms in $\mathscr{H}_{\mathrm{G}}$ has a $1$-dimensional radical ($1$ nonzero point), so the total number of radical pairs $(B,x)\in (\mathscr{H}_{\mathrm{G}}\setminus\{0\})\times(E\setminus\{0\})$ is $127$. Therefore every $x\ne 0$ occurs \emph{exactly once} in $\mathscr{H}_{\mathrm{G}}$, giving $\dim\ker(\Phi_x|_{\mathscr{H}_{\mathrm{G}}}) = 1$ and surjectivity of $\Phi_x|_{\mathscr{H}_{\mathrm{G}}}$. Extending to the $8$-dimensional space $\mathcal{A}_{u,v}$ preserves surjectivity onto $x^\perp$, forcing $\dim\ker(\Phi_x) = 8 - 6 = 2$ and hence $\rho_{\mathrm{rad}}(x) = 2^2 - 1 = 3$ for every $x\in E\setminus\{0\}$.

Each rank-$4$ form has a $3$-dimensional radical ($2^3-1=7$ nonzero points) and each rank-$6$ form has $1$ nonzero radical point. Double-counting radical pairs across $\mathcal{A}_{u,v}\setminus\{0\}$ gives
\[
  7 M_4 + M_6 = 127 \cdot 3 = 381, \qquad M_4 + M_6 = 255,
\]
uniquely forcing $M_4 = 21$ and $M_6 = 234$. By Lemma~\ref{lem:pol_spec}, the $21$ rank-$4$ cosets contribute $21\cdot 16 = 336$ codewords each at weights $48$ and $80$, the $234$ rank-$6$ cosets contribute $234\cdot 64 = 14{,}976$ codewords each at weights $56$ and $72$, and the remaining $65{,}536 - 2 - 2(336+14{,}976) = 34{,}910$ codewords have weight $64$. Evaluating the MacWilliams Krawtchouk coefficients $A_k^\perp = 2^{-16}\sum_w A_w K_k(w;128)$ gives $A_2^\perp = A_4^\perp = 0$ and $A_6^\perp = 169{,}344$ (all odd dual weights vanish since $\mathbf{1}_{128}\in V_{u,v}$), proving $d^\perp(V_{u,v})=6$.

\textbf{Part (b).} A hyperplane $\mathscr{H}_\lambda = \ker\lambda$ ($\lambda\in Q^*\setminus\{0\}$) has constant rank $6$ iff $\lambda(q)=1$ for all $q\in R_4$ (since $M_2=0$). Because $\mathscr{H}_{\mathrm{G}}=\{c=0\}$ gives one solution $\lambda_0$, all solutions form the affine coset $\lambda_0 + \langle R_4\rangle^\perp$ of cardinality $2^{8-\dim\langle R_4\rangle}$. Explicit linearly independent rank-$4$ basis certificates in $\F^8$ verify the exact spans:
(i)~for $(3,5)$, the $8$ augmented vectors $(b,1)\in R_4$ with $b\in\{2,4,6,13,16,35,41,81\}$ are linearly independent over $\F$ (also immediate from Step~1 below, since $U\times\{1\}$ spans $U\times\F$ and the seven cosets $\bar b_i$ span $W$), proving $\dim\langle R_4\rangle = 8$ and $N_{\mathrm{CR6}}(3,5)=1$;
(ii)~for $(9,5)$, the $8$ augmented vectors $(b,1)\in R_4$ with $b\in\{9,27,28,34,51,57,63,65\}$ are linearly independent over $\F$, proving $\dim\langle R_4\rangle = 8$ and $N_{\mathrm{CR6}}(9,5)=1$;
(iii)~for $(3,9)$, all $21$ elements of $R_4$ satisfy both $c=1$ and $\Tr(b)=0$ (hence $\dim\langle R_4\rangle \le 7$), while the $7$ augmented vectors $(b,1)\in R_4$ with $b\in\{8,10,30,36,42,46,64\}$ are linearly independent over $\F$, proving $\dim\langle R_4\rangle = 7$ and $N_{\mathrm{CR6}}(3,9)=2$ (hyperplanes $\{c=0\}$ and $\{c+\Tr(b)=0\}$, sharing $2^6-1=63$ nonzero rank-$6$ forms). Because $N_{\mathrm{CR6}}$ is invariant under rank-preserving linear equivalences of alternating-form spaces, $\mathcal{A}_{3,5} \not\simeq \mathcal{A}_{3,9}$.
\textbf{Part (c).} At $D=64$, Lemma~\ref{lem:pol_spec} gives $\Delta_{64}(q)=16$ for $q\in R_4$ ($21$ vectors) and $\Delta_{64}(q)=8$ for $q\in Q\setminus(R_4\cup\{0\})$ ($234$ vectors), so Proposition~\ref{prop:avg} immediately yields $\mu \ge \lceil (21\cdot 16 + 234\cdot 8)/128\rceil = \lceil 2208/128\rceil = 18$. We establish the sharp value $\mu(\mathrm{RM}(1,7),V_{3,5};64) = 23$ in four self-contained steps.

\emph{Step 1 (Explicit $3$-orbit and trace decomposition of $R_4$ for $V_{3,5}$).}
Fix $\mathbb{F}_{128} = \F[X]/(X^7+X+1)$ with $\alpha = X\bmod (X^7+X+1)$ and integer bit-representation $\sum_{j=0}^6 b_j 2^j \leftrightarrow \sum_{j=0}^6 b_j \alpha^j$. By Newton's identities for $X^7+X+1$, $\Tr(1)=1$ and $\Tr(\alpha^j)=0$ for $1\le j\le 6$, so the field trace $\Tr:\mathbb{F}_{128}\to\F$ simply extracts the constant bit $b_0$. For $(u,v)=(3,5)$, raising $L_{b,1}(x)=0$ to the fourth power gives $x^{16}+b^4 x^8+b^2 x^2+x=0$. Direct evaluation verifies three linearly independent roots in $\mathbb{F}_{128}$ for each of the three Frobenius orbit representatives:
$b=2$: $\{5,48,119\}$; $b=35$: $\{64,116,127\}$; $b=41$: $\{20,98,59\}$.
Since Frobenius squaring $b\mapsto b^2$ preserves rank, these three disjoint $7$-orbits exhaust all $M_4 = 21$ elements of $R_4 = \{(b,1):b\in S\}$:
\begin{align*}
  \mathcal{O}_1 &= \{2,4,16,6,20,22,18\} = U\setminus\{0\}, \\
  \mathcal{O}_2 &= \{35,29,87,115,123,59,91\}, \\
  \mathcal{O}_3 &= \{39,13,81,103,109,41,89\},
\end{align*}
where $U := \langle \alpha, \alpha^2, \alpha^4\rangle_{\F} = \langle 2,4,16\rangle_{\F} \subset \ker(\Tr)$ is a $3$-dimensional subspace of $\mathbb{F}_{128}$. Let $W := \mathbb{F}_{128}/U$ ($\dim W = 4$); since $U\subset\ker(\Tr)$, $\Tr$ descends to a nonzero functional $\varphi_0 \in W^*$. Crucially, $\mathcal{O}_2$ and $\mathcal{O}_3$ pair up into seven pairs $(b_i, b_i\oplus d_i)$:
$(35,39)$, $(29,13)$, $(87,81)$, $(115,103)$, $(123,109)$, $(59,41)$, $(91,89)$,
whose differences $d_i = 4,16,6,20,22,18,2$ exhaust $U\setminus\{0\}$ and whose seven cosets $\bar b_i := b_i + U \in W$ are pairwise distinct elements of the $8$-point affine hyperplane $A_1 := \{w\in W : \varphi_0(w) = 1\}$ (every $b\in \mathcal{O}_2\cup\mathcal{O}_3$ is odd, i.e., $\Tr(b)=1$).

\emph{Step 2 (Two-weight dual bound $\mu\ge 22$ and rigid column decomposition at $m=22$).}
Let $\tau:Q\to\F^m$ be any feasible linear tail map; represent its $m$ columns as linear functionals $h=(\ell,\epsilon)\in \operatorname{Hom}_{\F}(\mathbb{F}_{128},\F)\times\F$ (acting by $h(b,c)=\ell(b)\oplus\epsilon c$) with multiplicities $n_h\in\mathbb{Z}_{\ge 0}$, $\sum_h n_h = m$. Set $U_0 := (U\setminus\{0\})\times\{0\}$ ($\Delta_{64}=8$) and $U_1 := (U\setminus\{0\})\times\{1\}\subset R_4$ ($\Delta_{64}=16$), and define dual weights $y(q)=3/28$ on $U_0$, $y(q)=1/7$ on $U_1$, and $y(q)=0$ elsewhere. For every column functional $h=(\ell,\epsilon)$:
\begin{itemize}
  \item if $\ell|_U = 0$ and $\epsilon = 0$, then $\sum_{h(q)=1} y(q) = 0$;
  \item if $\ell|_U = 0$ and $\epsilon = 1$ (\emph{Type~I}), $h$ vanishes on $U_0$ and equals $1$ on all $7$ vectors of $U_1$, giving $\sum_{h(q)=1} y(q) = 7\cdot\frac{1}{7} = 1$;
  \item if $\ell|_U \ne 0$ and $\epsilon = 0$ (\emph{Type~II}), $h$ equals $1$ on $4$ vectors of $U_0$ and $4$ vectors of $U_1$, giving $\sum_{h(q)=1} y(q) = 4\cdot\frac{3}{28} + 4\cdot\frac{1}{7} = 1$;
  \item if $\ell|_U \ne 0$ and $\epsilon = 1$, $h$ equals $1$ on $4$ vectors of $U_0$ and on the $3$ vectors of $U_1$ with $\ell(u)=0$, giving $\sum_{h(q)=1} y(q) = 4\cdot\frac{3}{28} + 3\cdot\frac{1}{7} = \frac{6}{7} < 1$.
\end{itemize}
Summing over all columns yields
\begin{equation}
  \label{eq:quad_lb22}
  \begin{aligned}
    m = \sum_h n_h &\ge \sum_{q\in U_0\cup U_1} y(q)\,\wt(\tau(q)) \\
    &\ge \frac{3}{28}(7\cdot 8) + \frac{1}{7}(7\cdot 16) = 22.
  \end{aligned}
\end{equation}
Suppose now for contradiction that $m=22$. Equality holds throughout \eqref{eq:quad_lb22}: every column is either Type~I ($n_{\mathrm{I}}$ columns) or Type~II ($n_{\mathrm{II}}$ columns), and every $(u,0)\in U_0$ has exact weight $\wt(\tau(u,0))=8$. Since Type~I columns vanish on $U_0$, the $n_{\mathrm{II}}$ Type~II columns restrict to a constant-weight-$8$ linear code on the $3$-dimensional space $U$. By Walsh inversion on $U$, each of the $7$ nonzero restrictions $\lambda\in U^*\setminus\{0\}$ occurs with exact multiplicity $2$ among the Type~II columns, forcing $n_{\mathrm{II}} = 14$ and $n_{\mathrm{I}} = 22 - 14 = 8$.

\emph{Step 3 (Exclusion of $m=22$ via pair-sum counting, Griesmer bound, and Walsh orthogonality).}
Let $n_0$ be the multiplicity of the pure-$c$ column $h_0 := (0,1)$ among the $8$ Type~I columns. Fix any of the seven pairs $(b_i,1),(b_i\oplus d_i,1)\in R_4\setminus U_1$ ($i=1,\dots,7$). Every Type~I column vanishes on $U$ and therefore agrees on $(b_i,1)$ and $(b_i\oplus d_i,1)$; let $w_{\mathrm{I}}(i)\in\{0,\dots,8\}$ count Type~I columns evaluating to $1$ on $(b_i,1)$. Among the $14$ Type~II columns, the $8$ columns whose restriction $\lambda\in U^*\setminus\{0\}$ satisfies $\lambda(d_i)=1$ satisfy $h(b_i,1)+h(b_i\oplus d_i,1)=1$ (contributing $8$ to the pair sum), whereas the $6$ columns with $\lambda(d_i)=0$ agree on both elements; let $c_0(i)\in\{0,\dots,6\}$ count those evaluating to $1$. Since both elements have deficit $16$,
\[
  32 \le \wt(\tau(b_i,1)) + \wt(\tau(b_i\oplus d_i,1)) = 2w_{\mathrm{I}}(i) + 8 + 2c_0(i),
\]
forcing $w_{\mathrm{I}}(i) + c_0(i) \ge 12$ for all $i=1,\dots,7$, and hence $\sum_{i=1}^7 (w_{\mathrm{I}}(i) + c_0(i)) \ge 84$.
Now bound both sums from above:
(i)~each copy of $h_0=(0,1)$ hits all $7$ pairs, $h=(\varphi_0,1)$ hits $0$ pairs (since $\varphi_0(\bar b_i)=1$), and every other Type~I column $h=(\ell,1)$ with $\ell\in W^*\setminus\{0,\varphi_0\}$ is non-constant on the $8$-point affine hyperplane $A_1$, hence satisfies $\ell(\bar b_i)=0$ (i.e., $h(b_i,1)=1$) on at most $4$ of the $7$ points $\bar b_i\in A_1$; thus $\sum_{i=1}^7 w_{\mathrm{I}}(i) \le 7n_0 + 4(8-n_0) = 32 + 3n_0$.
(ii)~for each fixed $\lambda\in U^*\setminus\{0\}$, exactly $3$ indices $i$ satisfy $\lambda(d_i)=0$ (as $d_1,\dots,d_7$ exhaust $U\setminus\{0\}$), so each of the $14$ Type~II columns contributes at most $3$ to $\sum_{i=1}^7 c_0(i)$, giving $\sum_{i=1}^7 c_0(i) \le 42$.
Therefore $84 \le 32 + 3n_0 + 42 = 74 + 3n_0$, which forces $n_0 \ge 4$.

On the other hand, restricting $\tau$ to the $7$-dimensional subspace $\mathscr{H}_{\mathrm{G}} = \mathbb{F}_{128}\times\{0\}$ (where every nonzero vector has deficit $8$, so the restriction is injective) annihilates all $n_0$ copies of $h_0$, yielding a binary $[22-n_0, 7, \ge 8]$ linear code. By the Griesmer bound, $22-n_0 \ge g_2(7,8) = 18$, so $n_0 \le 4$, forcing $n_0 = 4$. Thus there are exactly $4$ non-pure Type~I columns $h_r = (\ell_r, 1)$ ($r=1,2,3,4$) with $\ell_r \in W^*$.
For any nonzero coset $b+U\in W\setminus\{0\}$, averaging $\wt(\tau(b\oplus u,0))$ over the $8$ vectors $u\in U$ gives $14\cdot\frac{1}{2} = 7$ from the $14$ Type~II columns plus the constant $w_{\mathrm{I},0}(b) := |\{r\in\{1,2,3,4\}:\ell_r(b)=1\}|$ from the $4$ non-pure Type~I columns. Since every $(b\oplus u,0)$ has weight $\ge 8$, we must have $w_{\mathrm{I},0}(b)\ge 1$ for every nonzero $b+U\in W$. Because $\dim W = 4$, $\{\ell_1,\ell_2,\ell_3,\ell_4\}$ must be a basis of $W^*$. Let $\{v_1,v_2,v_3,v_4\}\subset W$ be its dual basis, and choose representatives $\widetilde v_r\in\mathbb{F}_{128}$ with $\widetilde v_r + U = v_r$, so $w_{\mathrm{I},0}(\widetilde v_r)=1$. Then on each coset $\widetilde v_r+U$, the average weight is $7+1=8$, forcing every $(\widetilde v_r\oplus u,0)$ ($u\in U$) to have exact weight $7$ on the $14$ Type~II columns.

Pair the $14$ Type~II columns by their restriction $\lambda\in U^*\setminus\{0\}$ as $\{h_{\lambda,1}, h_{\lambda,2}\}$, and set $\psi_\lambda := h_{\lambda,1} \oplus h_{\lambda,2} \in W^*$. For any fixed $b\in\mathbb{F}_{128}$ and $u\in U$, the real integer sum $h_{\lambda,1}(b\oplus u)+h_{\lambda,2}(b\oplus u)\in\{0,1,2\}$ equals $1$ identically if $\psi_\lambda(b)=1$, and equals $1 - (-1)^{h_{\lambda,1}(b)\oplus\lambda(u)}$ if $\psi_\lambda(b)=0$. Summing over all $7$ nonzero $\lambda\in U^*\setminus\{0\}$ gives
\[
  \wt_{\mathrm{II}}(b\oplus u) = 7 - \sum_{\substack{\lambda\in U^*\setminus\{0\} \\ \psi_\lambda(b)=0}} (-1)^{h_{\lambda,1}(b)\oplus\lambda(u)}.
\]
By linear independence of the nontrivial Walsh characters $\{u\mapsto (-1)^{\lambda(u)}\}_{\lambda\in U^*\setminus\{0\}}$ on $U$, the weight $\wt_{\mathrm{II}}(b\oplus u)$ is identically $7$ on $b+U$ if and only if $\psi_\lambda(b)=1$ for all $\lambda\in U^*\setminus\{0\}$. Applying this to $b=\widetilde v_1,\widetilde v_2,\widetilde v_3,\widetilde v_4$ uniquely forces
\[
  \psi_\lambda = \ell_1 \oplus \ell_2 \oplus \ell_3 \oplus \ell_4 =: \psi \in W^*\setminus\{0\} \qquad \forall\,\lambda\in U^*\setminus\{0\}.
\]
Now if $\psi(\bar b_i) = 1$ for some $i\in\{1,\dots,7\}$, then for every one of the $3$ restrictions $\lambda$ with $\lambda(d_i)=0$, $h_{\lambda,1}(b_i)$ and $h_{\lambda,2}(b_i)$ differ, so exactly one equals $1$; hence $c_0(i)=3$ and $w_{\mathrm{I}}(i)+c_0(i) \le 8+3 = 11 < 12$, contradiction. Therefore $\psi(\bar b_i)=0$ for all $7$ points $\bar b_1,\dots,\bar b_7$ of the $8$-point affine hyperplane $A_1 = \{\varphi_0=1\}\subset W$. Yet any nonzero linear functional $\psi\in W^*\setminus\{0\}$ satisfies $|A_1\cap\ker\psi|\in\{0,4\}$, never $\ge 7$---contradiction! Hence $m=22$ is impossible, and $\mu \ge 23$.

\emph{Step 4 (Explicit $23$-bit attainment).}
Ordering the $8$ quadratic rows of $V_{3,5}$ by $b = 1, X, \dots, X^6$ ($T_0,\dots,T_6$) followed by $c=1$ ($T_7$), define the linear tail map $T(b,c) := \bigoplus_{j:b_j=1} T_j \oplus c T_7$ via the eight $23$-bit LSB-first hexadecimal rows
\texttt{1FC07F}, \texttt{1E3C00}, \texttt{19B300}, \texttt{1D3A78}, \texttt{14E980}, \texttt{172E66}, \texttt{11E3D5}, \texttt{603FFF}
(with zero tails on $\mathrm{RM}(1,7)$). Direct $255$-vector XOR/popcount evaluation certifies the exact restricted weight enumerators
\begin{align*}
  \sum_{q\in R_4} z^{\wt(T(q))} &= 21z^{16}, \\
  \sum_{q\notin R_4\cup\{0\}} z^{\wt(T(q))} &= 42z^8+56z^{10}+112z^{12}+8z^{14}+16z^{16}
\end{align*}
(aggregate weight $2944 = 23\cdot 128$), placing all $21$ vectors of $R_4$ at weight $16$ and all $234$ remaining vectors at weight $\ge 8$. By Lemma~\ref{lem:pol_spec} (independently confirmed by exact $2^{16}$ enumeration), this certifies $[151,16,64]$, proving \eqref{eq:exact_mu23}.
\end{proof}

Across all three exponent pairs, our quadratic $\mathrm{RM}(2,7)$ subcode family yields $15$ standalone lower bounds ($5$ by $+2$, all $2^{16}$-enumerated): $10$ unpunctured zero-affine-tail completions ($n\in\{141..145,147..149,151,152\}$, $d\in\{58..64\}$, including $[147,16,61]$ via $V_{3,9}$), $2$ unpunctured affine-tail completions at $D=66 > d(\mathrm{RM}(1,7))$ ($[159,16,66]$ $+2$ via $V_{9,5}$, and $[160,16,66]$), and $3$ punctured descendants ($[140,16,57]$, $[150,16,63]$, $[158,16,65]$).

\medskip
\noindent\emph{Transition to Track~II.} In Sections~\ref{sec:simplex}--\ref{sec:quad}, the algebraic structure acts on the \emph{primal} quotient $V/K$ to determine exact distance deficits $\Delta_D(q)$. In Sections~\ref{sec:cyclic}--\ref{sec:carve}, we shift to the \emph{dual} perspective on classical cyclic, BCH, and Goppa scaffolds, where low-dimensional parity interfaces $M$ and dual-support constraints govern exact syndrome optimization, sharp interface-length ceilings, and bounded-loss coordinate carving.

\section{Parity-Interface Extensions and Twin Sharpness on Primitive BCH $[127,78,15]$}
\label{sec:cyclic}

\begin{figure}[htbp]
  \centering
  \includegraphics[width=\textwidth]{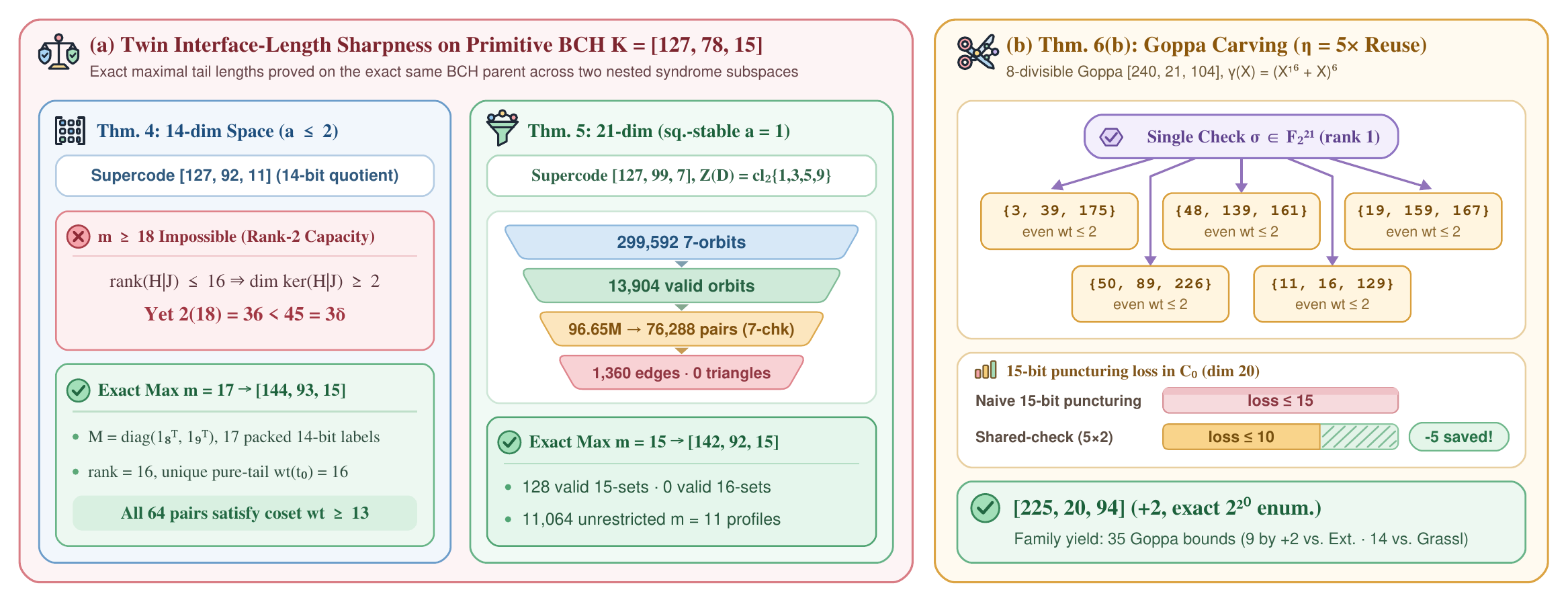}
  \vspace{-4pt}
  \caption{Left: Twin interface-length sharpness theorems on the exact same primitive BCH $[127,78,15]$ parent---$m=17$ via rank-$2$ local capacity in the $14$-dimensional subspace (Theorem~\ref{thm:sharp17}) and $m=15$ via cyclic window bisection and triangle-free orbit-graph pruning in the $21$-dimensional subspace (Lemma~\ref{lem:bisect} and Theorem~\ref{thm:sharp15}). Right: Dual-parity carving and shared-check reuse ($\eta=5$) on $8$-divisible Goppa $[240,21,104]$ yielding $[225,20,94]$ ($+2$, Theorem~\ref{thm:carve}).}
  \label{fig:twin_carve}
\end{figure}

We now turn to Track~II---classical cyclic, primitive BCH, and Goppa scaffolds---beginning with outward parity-interface extensions governed by Proposition~\ref{prop:ext} and overall parity-check extensions ($110$ verified bounds across four families), and culminating in two sharp interface-length maxima on the exact same primitive BCH parent $K = [127,78,15]$ (Fig.~\ref{fig:twin_carve}, left).

\subsection{Four Outward Extension Families ($110$ Verified Bounds)}

Notice that Proposition~\ref{prop:ext}(a) preserves $K\times\{0\}\subseteq K'$, so $d(K')\le \delta$; fixed-length augmentations ($m=0$, $\ker g = W$) use Proposition~\ref{prop:ext}(b), while lifting an odd distance $\delta\to\delta+1$ breaks the zero-tail embedding via an overall parity-check extension outside Proposition~\ref{prop:ext}. Together, these mechanisms govern four outward families:

\emph{1) Single-row exact coset-weight layering ($15$ entries).}
For a parent $K=\ker H\le \F^N$ with redundancy $\rho=N-\kappa$, computing cumulative syndrome balls $L_0=\{0\}$ and $L_t = L_{t-1}\cup \bigcup_{j=1}^N (L_{t-1}\oplus h_j)$ deterministically classifies all $2^\rho$ cosets by exact coset weight $\cwt_K(s)$ \cite{cohen1997covering}. Scanning $1{,}713$ Magma \texttt{BKLC} \cite{bosma1997magma} parents ($1{,}845$ target parameter pairs) up to $\rho\le 40$ locates sparse deep cosets via $m=0$ or $m=1$ single-row extensions, yielding $15$ unique improved bounds (with three additional parameter pairs $[76,45]$, $[77,46]$, $[79,47]$ reaching distance $12$ via the multi-column BCH-$63$ interfaces below).
Qualifying cosets can be extraordinarily sparse: for the fixed-length augmentation $[78,45,12]\to[78,46,12]$ ($m=0$ in Proposition~\ref{prop:ext}(b)), exhaustive enumeration over all $2^{33}$ syndromes shows that only $3$ cosets have weight $\ge 12$ (density $p = 3/2^{33} = 3.49\times 10^{-10}$), explaining why randomized search misses them.
Moreover, for zero-coordinate padding $K^{(m)} := K\oplus \mathbf{0}^m$, the coset-weight enumerator satisfies $A_{K^{(m)}}(z) = A_K(z)(1+z)^m$ and $R(K^{(m)}) = R(K)+m$. Exact layering proves $R=13$ (with exactly $511 = 7\cdot 73$ weight-$13$ cosets) for the cyclic $[73,36,16]$ code; appending a single row $(u,1)$ with $u\in\F^{73+m}$ at distance $d_H(u,K^{(m)})=13+m$ (final length $73+m+1$) lifts $m=1,2$ to $[75,37,15]$ and $[76,37,16]$.

\emph{2) Hidden primitive BCH-$63$ cores and CRT-reconstructed tails ($26$ entries).}
Shortening the stored \texttt{BKLC} matrices $[71,42,11]$ and $[80,42,13]$ on their trailing $8$ and $17$ coordinates reveals exact primitive BCH cores $[63,36,11]$ and $[63,29,14]$ (octal generator polynomials \texttt{1746105753} dividing \texttt{335005702701}). Coupling new columns through shared parity checks in Proposition~\ref{prop:ext}(a) together with overall parity extensions yields $24$ bounds, including seven $+2$ gains over the external public baseline ($[76,45,12]$, $[77,46,12]$, $[78,47,12]$, $[79,47,12]$, $[80,48,12]$, $[81,49,12]$, $[82,50,12]$) and $[84,45,14]$.
Using the nested primitive BCH chain $[63,29,14]\subset [63,44,8]$ (LSB-first generators $g = 29663659457$ of degree $34$ and $f = 698363$ of degree $19$, giving exact prefix projection rank $44$) with CRT-reconstructed $21$-bit tails and cyclic window bisection yields two additional bounds: $[84,46,13]$---whose $2$-dimensional pure-tail subcode has nonzero weights $\{13,14,15\}$, consistent with $g_2(2,13)=20\le 21$---and overall parity-extended $[85,46,14]$ (pure-tail weights $\{14,14,16\}$).

\emph{3) Primitive BCH-$127$ shared-check syndrome interfaces ($35$ entries).}
On $[127,92,11]$ ($17$ entries), $16$ columns sharing one check yield $[143,107,11]$ and overall parity-extended $[144,107,12]$ ($+2$), while two $9$-column groups yield $[145,108,11]$. On $[127,78,15]$, restricting columns of $X$ to the $14$-dimensional syndrome space of $[127,92,11]$ ($6$ entries) achieves $[144,93,15]$ and $[145,93,16]$, whereas widening to the $21$-dimensional syndrome space of $[127,99,7]$ ($12$ entries across $n=138..146$, $k=88..94$) reaches $[145,94,15]$ and $[146,94,16]$ (analyzed in detail in Sections~\ref{subsec:sharp17}--\ref{subsec:sharp15}).

\emph{4) Two-quotient and folded Construction~X ($34$ entries).}
On nested length-$127$ cyclic parents $C_4\subset C_2,C_3\subset C_1$ from Duplichan's database \cite{duplichan2026database} with independent left/right quotient generators spanning a direct sum modulo $C_4$, disjoint tails give $28$ bounds. Folding the two tails to share $h\in\{1,3,5\}$ XOR coordinates ($6$ entries) saves $h$ bits of length whenever the mixed tail distance remains sufficient: for example, $(50,27)\subset(57,23),(57,23)\subset(64,21)$ with $(4,7)$ quotient rows and $[8,4,4],[12,7,4]$ tails folded at $h=1$ achieves $[146,61,\ge 27]$ via $d\ge\min(27,23+4,23+4,21+4+4-2)=27$, while $(71,19)\subset(78,14),(78,15)\subset(85,13)$ pairing $(78,14)$ with $[14,5,6]$ and $(78,15)$ with $[12,7,4]$ at $h=5$ (exhaustively checking all $3{,}937$ mixed pairs $\ge 6$) yields $[148,83,\ge 19]$ via $d\ge\min(19,14+6,15+4,13+6)=19$, alongside $[147,82,\ge 19]$ and overall parity extensions (all conditional on parent distances in \cite{duplichan2026database}).

\subsection{14-Dimensional Subspace: Rank-Two Local Capacity ($m\le 17$)}
\label{subsec:sharp17}

We now prove the first sharp interface-length ceiling on $K = [127,78,15]$, stating the exact fixed-parent optimization domain explicitly.

\begin{theorem}[Rank-Two Local Capacity and $17$-Column Sharpness]
\label{thm:sharp17}
Let $K' = \ker H'$ be any binary linear code with minimum distance $\delta$, and let $H_{J_{\mathrm{tail}}}$ denote the column submatrix of $H'$ restricted to any subset $J_{\mathrm{tail}}$ of $m$ coordinates. If $2m < 3\delta$ (equivalently, $m < g_2(2,\delta)$), then $\dim\ker H_{J_{\mathrm{tail}}} \le 1$ (equivalently, $\rank(H_{J_{\mathrm{tail}}}) \ge m-1$).

Consequently, over the fixed-parent interface class of Proposition~\ref{prop:ext}(a) with $K = \mathrm{BCH}(127,78,15)$, columns of $X$ restricted to the $14$-dimensional syndrome subspace $S_{14} := H(D_{92})$ of $D_{92} = \mathrm{BCH}(127,92,11)$ (realized via polynomial-remainder syndromes modulo $g_{78}(x)$), and at most $a\le 2$ auxiliary parity rows $M\in\F^{a\times m}$, the column count $m = 17$ (attaining $[144,93,15]$) is the exact maximum: no $m\ge 18$-column extension in this interface class achieves $d(K')\ge 15$.
\end{theorem}

\begin{proof}
Suppose for contradiction that $\dim\ker H_{J_{\mathrm{tail}}} \ge 2$; then $K'$ contains two linearly independent nonzero codewords $u, v$ with supports $U, W \subseteq J_{\mathrm{tail}}$. Every coordinate in $U\cup W$ belongs to exactly two of the three supports $U, W, U\triangle W$, contributing $2$ to $\wt(u)+\wt(v)+\wt(u+v)$. Hence
\[
  3\delta \le \wt(u) + \wt(v) + \wt(u+v) = 2|U\cup W| \le 2m,
\]
contradicting $2m < 3\delta$ (a localized dimension-$2$ Griesmer bound \cite{griesmer1960bound}).

Now specialize to $K = [127,78,15]$ ($\delta = 15$), columns of $X$ in $S_{14}$ ($\dim S_{14} = 14$), and $a\le 2$. If $m\ge 18$, select any $18$-column subset $J_{\mathrm{tail}}$ of the $m$ new columns. The corresponding stacked check submatrix $H_{J_{\mathrm{tail}}} = \bigl[\begin{smallmatrix}X_{J_{\mathrm{tail}}}\\ M_{J_{\mathrm{tail}}}\end{smallmatrix}\bigr]$ maps $\F^{18}$ into $S_{14}\times\F^a$, which has dimension $14+a \le 16$. Therefore $\rank(H_{J_{\mathrm{tail}}}) \le 16$ and $\dim\ker H_{J_{\mathrm{tail}}} \ge 18 - 16 = 2$, violating $\dim\ker H_{J_{\mathrm{tail}}} \le 1$ because $2(18) = 36 < 45 = 3\delta$. Thus $m \le 17$.

Conversely, $m=17$ is explicitly attained at $a=2$ with $M = \operatorname{diag}(\mathbf{1}_8^\top, \mathbf{1}_9^\top)$ (an $8$-column block and a $9$-column block). Under the polynomial-remainder syndrome realization $H: a(x)\mapsto a(x)\bmod g_{78}(x)$, represent each column of $X$ as $q_j(x)g_{92}(x)\bmod g_{78}(x)$, where $g_{78} = \texttt{0x292C316EEA273}$ and $g_{92} = \texttt{0xE11CA9B57}$ (LSB-first hexadecimal), using the $17$ explicit $14$-bit hex quotients:
\begin{itemize}
  \item \emph{Group~1 ($8$ columns):} \texttt{0000}, \texttt{2D27}, \texttt{0089}, \texttt{019B}, \texttt{0336}, \texttt{06E5}, \texttt{0DCA}, \texttt{1B1D};
  \item \emph{Group~2 ($9$ columns):} \texttt{0000}, \texttt{2EC6}, \texttt{272D}, \texttt{1C45}, \texttt{388A}, \texttt{2302}, \texttt{2824}, \texttt{1933}, \texttt{12F0}.
\end{itemize}
Because every column lies in $H(D_{92})$ and $d(D_{92})=11$, every nonzero syndrome $\bigoplus_{j\in T} x_j$ automatically satisfies $\cwt_K(\bigoplus_{j\in T} x_j)\ge 11$, which suffices for every even-block subset $T$ of size $|T|\ge 4$ ($|T|+11\ge 15$). Direct Gaussian elimination over $\F$ (archived in the supplementary verifier) verifies $\rank\bigl[\begin{smallmatrix}X\\ M\end{smallmatrix}\bigr] = 16$ with unique pure-tail kernel vector $t_0 = (1^8, 1^8, 0)$ ($\wt(t_0) = 16 \ge 15$), so $\dim K' = 78 + 17 - 2 = 93$. Finally, checking all $\binom{8}{2}+\binom{9}{2}=64$ admissible weight-$2$ subsets verifies $\cwt_K(x_i\oplus x_j)\ge 13$ for every pair, certifying $[144,93,15]$ by Proposition~\ref{prop:ext}(a).
\end{proof}
Note the sharp scope boundary of Theorem~\ref{thm:sharp17}: the ceiling $m\le 17$ holds for the fixed $14$-dimensional syndrome subspace $S_{14}$ with $a\le 2$, and does \emph{not} preclude larger extensions when the syndrome subspace is widened---indeed, widening to $21$ dimensions immediately produces $m=18$ ($[145,94,15]$) below.

\subsection{21-Dimensional Subspace: Cyclic Window Bisection and $15$-Column Orbit Sharpness}
\label{subsec:sharp15}

To widen $K = [127,78,15]$ to a $21$-dimensional syndrome space over $\mathbb{F}_{128}=\F[x]/(x^7+x+1)$ ($\alpha = x\bmod (x^7+x+1)$), take the nested cyclic pair $K = [127,78,15]\subset D = [127,99,7]$ with defining sets $Z(K) = \operatorname{cl}_2\{1,3,5,7,9,11,13\}$ and $Z(D) = \operatorname{cl}_2\{1,3,5,9\}$ (LSB-first generator polynomials $g_{78} = 724316554437235$ and $g_{99} = 307085203$). Then $Z(K)\setminus Z(D) = C_7\cup C_{11}\cup C_{13}$ ($21$ bits), so the evaluation map
\[
  L(a) := \bigl(a(\alpha^7),\, a(\alpha^{11}),\, a(\alpha^{13})\bigr) \in \mathbb{F}_{128}^3 \cong \F^{21}
\]
satisfies $\rank(L|_D) = 21$ and $\ker(L|_D) = K$. Define the quotient-restricted truncated depth
\[
  d_{13}(s) := \min\Bigl\{13,\; \min_{\substack{u\in D\\ L(u)=s}} \wt(u)\Bigr\} \qquad (s\in \F^{21}).
\]
Computing $d_{13}(s)$ exactly across all $2^{21}-1 = 2{,}097{,}151$ nonzero syndromes---far beyond naive codeword enumeration of $|D| = 2^{99}$---is made completely deterministic by the following elementary combinatorial lemma.

\begin{lemma}[Cyclic Window Bisection]
\label{lem:bisect}
Let $N$ be a positive odd integer and let $S\subseteq \mathbb{Z}/N\mathbb{Z}$ be any nonempty subset of cardinality $w = |S|$. Then there exists a cyclic window $W_i := \{i, i+1, \dots, i+(N-1)/2\}\pmod N$ of length $(N+1)/2$ starting at some $i\in S$ that contains \emph{exactly} $\lceil w/2\rceil$ elements of $S$.
\end{lemma}

\begin{proof}
If $w=1$ (or $N=1$), the unique anchor $i\in S$ satisfies $|S\cap W_i| = 1 = \lceil w/2\rceil$. For $w\ge 2$ and odd $N$, the two cyclic arcs between any unordered pair $\{a,b\}\subset S$ have lengths summing to $N$, so exactly one reaches the other within forward distance $(N-1)/2$. Summing $|S\cap W_i|$ over all $i\in S$ counts each element $i\in S$ once (at offset $0$) and each unordered pair $\{a,b\}\subset S$ exactly once:
\[
  \frac{1}{w}\sum_{i\in S} |S\cap W_i| = \frac{w + \binom{w}{2}}{w} = \frac{w+1}{2}.
\]
Hence $\min_{i\in S}|S\cap W_i| \le \lfloor(w+1)/2\rfloor = \lceil w/2\rceil \le \max_{i\in S}|S\cap W_i|$. Moving the anchor $i$ clockwise to the next element $i'\in S$ removes $i$ from the window and cannot remove any other element of $S$, so $|S\cap W_{i'}| \ge |S\cap W_i| - 1$. By discrete intermediate value around the cycle $S$ (a cyclic sequence cannot decrease by more than $1$ per step while passing from its maximum to its minimum), some $i\in S$ attains $|S\cap W_i| = \lceil w/2\rceil$.
\end{proof}

Applying Lemma~\ref{lem:bisect} at $N=127$ splits every codeword $u\in D$ of weight $w\in\{7..12\}$---after a cyclic shift placing the bisecting anchor $i\in\supp(u)$ at coordinate $0$---into a left half on $\{0..63\}$ of weight $\lceil w/2\rceil$ (containing $0$) and a right half on $\{64..126\}$ of weight $\lfloor w/2\rfloor$. Enumerating \emph{all} matching left/right pairs colliding in each polynomial-remainder bucket modulo $g_{99}$ (retaining every collision so no distinct $L(u)$ value is lost) and propagating by cyclic rotation deterministically produces the exact table of $d_{13}(s)$ for all $2^{21}-1$ nonzero syndromes:
\begin{itemize}
  \item depth $7$: $93$ cyclic-shift orbits of size $127$ ($11{,}811$ labels);
  \item depth $11$: $10{,}332$ orbits ($1{,}312{,}164$ labels);
  \item depth $13$: $6{,}088$ orbits ($773{,}176$ labels).
\end{itemize}
(Exact enumeration confirms that all $2^{21}-1$ nonzero syndromes fall exclusively into truncated depths $\{7,11,13\}$.)

\begin{theorem}[Orbit-Graph Sharpness and $15$-Column Maximum]
\label{thm:sharp15}
Fix $K = [127,78,15]\subset D = [127,99,7]$ with evaluation map $L:D\to\F^{21}$. A single-group even-weight label set $S = \{v_1,\dots,v_m\}\subset\F^{21}$ ($a=1$, $M=\mathbf{1}_m^\top$) yields $d(K') = 15$ if and only if $v_1,\dots,v_m$ are pairwise distinct and satisfy the exact feasibility predicate
\begin{equation}
  \label{eq:feas15}
  d_{13}\!\Bigl(\bigoplus_{v\in T} v\Bigr) \ge 15 - |T| \quad \forall\, T\subseteq S,\ 0 < |T| < 15,\ |T|\text{ even}.
\end{equation}
Over the optimization domain of single-group ($a=1$) label sets $S\subset\F^{21}$ closed under componentwise Frobenius squaring $(y_1,y_2,y_3)\mapsto (y_1^2,y_2^2,y_3^2)$:
\begin{enumerate}
  \item[(a)] Under squaring, $\F^{21}$ decomposes into $8$ fixed points ($\F^3$) and $(2^{21}-8)/7 = 299{,}592$ Frobenius $7$-orbits, of which exactly $13{,}904$ $7$-orbits satisfy \eqref{eq:feas15}.
  \item[(b)] Across all $\binom{13904}{2} = 96{,}653{,}656$ unordered pairs $(a,b)$ of feasible $7$-orbits, Frobenius invariance reduces pairwise $|T|=2$ testing to the $7$ checks $d_{13}(a_k\oplus b_0)\ge 13$ ($k=0,\dots,6$), losslessly filtering to $76{,}288$ surviving pairs; full \eqref{eq:feas15} testing leaves exactly $1{,}360$ feasible $14$-point orbit unions.
  \item[(c)] The resulting $13{,}904$-vertex, $1{,}360$-edge compatibility graph is \emph{triangle-free}; augmenting all $1{,}360$ edges with Frobenius fixed points yields $128$ feasible $15$-point sets and $0$ feasible $16$-point sets. Consequently, $m = 15$ ($[142,92,15]$) is the exact maximum in the square-stable single-group family.
\end{enumerate}
\end{theorem}

\begin{proof}
Pairwise distinctness is necessary and sufficient to exclude weight-$2$ pure-tail codewords, and \eqref{eq:feas15} is Proposition~\ref{prop:ext}(a) specialized to $M=\mathbf{1}_m^\top$ (since $d_{13}(s)=13$ already forces $|T|+\cwt_K(s)\ge 15$ for all even $|T|\ge 2$, while every even $|T|\ge 16$ automatically has tail weight $\ge 16 > 15$).

For the sharpness domain of square-stable sets $S$: componentwise squaring has order $7$ on $\mathbb{F}_{128}^3$ with fixed-point subfield $\F^3$ of size $8$, partitioning $\F^{21}\setminus\F^3$ into $299{,}592$ disjoint $7$-orbits, and preserves $d_{13}$ because $D$ and $K$ are binary cyclic codes (Frobenius squaring acts on coordinates via the permutation $j\mapsto 2j\pmod{127}$). Any feasible square-stable set $S$ is a disjoint union of $p$ feasible $7$-orbits (each necessarily satisfying \eqref{eq:feas15}, and every pair necessarily forming an edge of the compatibility graph) plus $f\le 8$ fixed points. Deterministic C++17 execution (archived with independent verification scripts in the supplementary bundle) over all $299{,}592$ orbits certifies $13{,}904$ feasible $7$-orbits; lossless $7$-check cross-pair filtering across all $96{,}653{,}656$ pairs yields $76{,}288$ candidates and $1{,}360$ exact edges; exact adjacency intersection verifies $0$ triangles ($p\le 2$); and exhaustive augmentation of all $1{,}360$ edges by subsets of $\F^3$ yields $128$ feasible $15$-sets ($p=2, f=1$) and $0$ feasible $16$-sets ($p=2, f=2$). By heredity of \eqref{eq:feas15} under subset deletion, any feasible set with $p=2, f\ge 2$ would contain a feasible $16$-set, which is impossible. Finally, for $p\le 1$, any square-stable set has cardinality at most $7 + 8 = 15$. Thus no square-stable single-group set of size $m\ge 16$ exists. Conversely, $m=15$ ($[142,92,15]$) is explicitly attained by packing $L(a)$ as $(a(\alpha^7)\ll 14)\mid (a(\alpha^{11})\ll 7)\mid a(\alpha^{13})$ with two $7$-orbits plus the fixed point $1$:
\begin{align*}
  &\{136780,1057840,1576990,1969234,1024866, \\
  &\quad 1227388,603950\} \cup \{56081,83207,287253, \\
  &\quad 129047,360211,382211,323077\} \cup \{1\}.
\end{align*}
\end{proof}

\emph{Dual-distance tail invariance and unrestricted multiplicity.}
Because $K^\perp$ has defining set $Z(K^\perp) \supseteq \{0,1,\dots,14\}$ ($15$ consecutive roots), the BCH bound \cite{macwilliams1977theory} gives $d^\perp(K)\ge 16$ (and $0\in Z(K^\perp)$ ensures every word in $K^\perp$ has even weight). Moreover, after overall parity extension to $\overline{K} = \{(c,\operatorname{par}(c)):c\in K\}$ (with the overall parity bit grouped into the $128$-bit prefix), its dual is $\overline{K}^\perp = (K^\perp,0)\cup (K^\perp+\mathbf{1}_{127}, 1)$. Since $K^\perp + \langle\mathbf{1}_{127}\rangle$ is the cyclic code with defining set $Z(K^\perp)\setminus\{0\} \supseteq \{1,\dots,14\}$ ($14$ consecutive roots), every odd-weight word $u+\mathbf{1}_{127}$ has weight $\ge 15$, hence $\wt(u+\mathbf{1}_{127},1)\ge 16$, proving $d^\perp(\overline{K})\ge 16$. Every single-group check ($m\le 15$) and two-group check ($9$ per block in $m=18, a=2$---where both $9$-column groups remain square-stable, $7$-orbit plus $2$ fixed points, so breaking past $m=15$ to $[145,94,15]$ and $[146,94,16]$ arises strictly from increasing $a=1\to 2$) has weight $\le 15 < 16$. Because every dual word of the extended code restricts on the prefix to $K^\perp$ (resp.\ $\overline{K}^\perp$), all weight-$<16$ dual words are supported purely on the tail and cover every tail coordinate, making the tail partition and the joint $(\wt(t), d_{13})$ histogram strict coordinate-permutation invariants. On $\overline{K}$, every admissible tail has even weight, so the extended truncated depth $\overline{d}_{14}(s) := \min\{\cwt_{\overline{K}}(s), 14\} = 2\lceil d_{13}(s)/2\rceil$ maps $(0,7,11,13)\mapsto (0,8,12,14)$, preserving full distinguishability. Deterministic searches (archived with histogram fingerprints in the supplementary bundle) at $m\in\{11,12,13,14,15\}$ and two-group $m=18$ thereby certify at least $11{,}064$, $3{,}042$, $548$, $202$, $16$, and $108$ pairwise non-equivalent improved codes across our $[127+m, 78+m-a, 15]$ and $[128+m, 78+m-a, 16]$ families (including the $12$ $21$-dimensional BCH-$127$ ledger entries).

\section{Inward Dual-Parity Carving and Low-Rank Constraint Reuse}
\label{sec:carve}

Complementary to outward parity-interface extensions, inward carving starts from a large algebraic parent $C\le \F^n$, restricts to a low-codimension subcode $C_0\subseteq C$, and bounds the weight lost on a deleted coordinate block $B$ via Proposition~\ref{prop:proj_ceil}: $\wt(c_B) \le |B| - d_H(\mathbf{1}_B, \pi_B(C_0))$.
When $B$ is partitioned into $t$ disjoint odd-sized blocks $B_1,\dots,B_t$, forcing $\wt(c_{B_i})$ to be even on each $B_i$ guarantees $d_H(\mathbf{1}_{B_i}, \pi_{B_i}(C_0)) \ge 1$ simultaneously on every block, saving at least $t$ units of distance relative to naive puncturing. The key engineering question is the \emph{dimension cost} $r_\sigma$ required to impose all $t$ even-parity checks simultaneously: whenever the block column sums $\sigma_i := \sum_{j\in B_i} g_j \in \F^k$ exhibit strong linear dependence, a single shared parity check can activate multiple disjoint odd blocks at once (Fig.~\ref{fig:twin_carve}, right).

\subsection{General Dual-Parity Carving and Reuse Theorem}

\begin{theorem}[Dual-Parity Carving and Shared-Check Constraint Reuse]
\label{thm:carve}
Let $C \le \F^n$ be a binary $[n,k]$ code with generator matrix $G = [g_1 \mid \dots \mid g_n] \in \F^{k\times n}$ and minimum distance $d(C)$. For any $J\subseteq \{1,\dots,n\}$, let $G_J$ be the column submatrix of $G$ on $J$.
\begin{enumerate}
  \item[(a)] \emph{(Dual-support mixed carving.)} Let $y\in C^\perp\setminus\{0\}$ have support $S = J\sqcup R$. Then every $c\in \Short_J(C)$ has even weight on $R$, and puncturing $R$ yields
  \begin{equation}
    \label{eq:carve_single}
    d\bigl(\Punct_R(\Short_J(C))\bigr) \ge d(C) - 2\lfloor |R|/2\rfloor.
  \end{equation}
  In particular, $|R|=0$ gives $\sum_{j\in J} g_j = 0$, hence $\rank(G_J) \le |J|-1$ and $\dim\Short_J(C) = k - \rank(G_J) \ge k - |J| + 1$ (saving at least one dimension over generic shortening); while $|R|=3$ deletes $3$ coordinates losing at most $2$ in distance.
  \item[(b)] \emph{(Shared-check multi-block puncturing.)} Let $B_1,\dots,B_t\subset \{1,\dots,n\}$ be pairwise disjoint odd-sized coordinate blocks with column sums $\sigma_i := \sum_{j\in B_i} g_j \in \F^k$ spanning a subspace of dimension $r_\sigma := \rank[\sigma_1,\dots,\sigma_t] > 0$. Define the subcode $C_0 := \{uG : u\cdot\sigma_i = 0\ \forall\, i=1,\dots,t\}$ ($\dim C_0 = k - r_\sigma$) and $B := \bigcup_{i=1}^t B_i$. Then every $c\in C_0$ has even weight on every block $B_i$, so
  \begin{equation}
    \label{eq:carve_multi}
    d\bigl(\Punct_B(C_0)\bigr) \ge d(C) - \sum_{i=1}^t (|B_i| - 1),
  \end{equation}
  activating $t$ simultaneous distance-saving constraints at dimension cost $r_\sigma$ (reuse efficiency $\eta := t/r_\sigma$). Whenever $d(C) > \sum_{i=1}^t(|B_i|-1)$, $\Punct_B|_{C_0}$ is injective and $\dim\Punct_B(C_0) = k - r_\sigma$; in general $\dim\Punct_B(C_0) = (k - r_\sigma) - \dim(C_0\cap\F^B)$.
\end{enumerate}
\end{theorem}

\begin{proof}
(a) For any $c\in C$ vanishing on $J$, orthogonality $y\cdot c = 0$ over $\F$ forces $\sum_{j\in R} c_j = \sum_{j\in S} c_j = 0$, so $\wt(c_R)$ is even and therefore at most $2\lfloor |R|/2\rfloor$. Deleting $J$ (where $c_J=0$) and puncturing $R$ loses at most $2\lfloor |R|/2\rfloor$ from $\wt(c)\ge d(C)$, yielding \eqref{eq:carve_single}. When $|R|=0$, $y\cdot G^\top = 0$ translates directly to $\sum_{j\in J} g_j = 0$, capping $\rank(G_J)\le |J|-1$.

(b) For $c = uG \in C_0$, the parity of $\wt(c_{B_i})$ equals $\sum_{j\in B_i} (u\cdot g_j) = u\cdot \sigma_i = 0$ for each $i=1,\dots,t$. Since every $|B_i|$ is odd, an even weight on $B_i$ is at most $|B_i|-1$. Summing across the pairwise disjoint blocks $B_1,\dots,B_t$ gives $\wt(c_B) \le \sum_{i=1}^t (|B_i|-1)$, proving \eqref{eq:carve_multi}. If $d(C) > \sum_{i=1}^t(|B_i|-1)$, no nonzero $c\in C_0$ can have $\supp(c)\subseteq B$, so $\ker(\Punct_B|_{C_0}) = C_0\cap\F^B = \{0\}$ and $\dim\Punct_B(C_0) = \dim C_0 = k - r_\sigma$.
\end{proof}

\subsection{Goppa Shared-Check Reuse ($\eta = 5$, $35$ Bounds, $9$ by $+2$ vs.\ External)}
\label{subsec:goppa}

Our highest constraint-reuse efficiency arises on the classical $8$-divisible binary Goppa code \cite{berlekamp1973goppa}
\[
  C = \Gamma(\mathcal{L}, \gamma) = [240, 21, 104],
\]
defined over $\mathbb{F}_{256} = \F[x]/(x^8+x^4+x^3+x^2+1)$ (primitive polynomial \texttt{0x11d}, primitive element $\beta = x$) with locator set $\mathcal{L} = \{\beta^i : 0\le i\le 254,\; i\not\equiv 0\pmod{17}\} = \mathbb{F}_{256}\setminus \mathbb{F}_{16}$ ordered by increasing $i$ ($|\mathcal{L}|=240$, parity-check column $i$ stacking $\beta^{ji}/\gamma(\beta^i)$ for $j=0,\dots,95$) and Goppa polynomial $\gamma(X) = (X^{16}+X)^6$ (subfield subcode of a generalized Reed--Solomon code \cite{delsarte1975subfield}). Full $2^{21}$ weight enumeration certifies its exact $8$-divisible weight enumerator:
\[
  A_0 = A_{240} = 1, \quad A_{104} = A_{136} = 143{,}640,
\]
\[
  A_{112} = A_{128} = 408{,}255, \quad A_{120} = 993{,}360.
\]
Under this exact $0$-based locator ordering, a single nonzero column sum $\sigma \in \F^{21}$ ($r_\sigma = 1$) collides identically across $t = 5$ pairwise disjoint coordinate triples:
\begin{align*}
  B &= \{3,39,175\} \sqcup \{48,139,161\} \sqcup \{19,159,167\} \\
    &\quad \sqcup \{50,89,226\} \sqcup \{11,16,129\} \qquad (|B| = 15),
\end{align*}
achieving reuse efficiency $\eta = t/r_\sigma = 5/1 = 5$. By Theorem~\ref{thm:carve}(b), restricting to the single hyperplane $C_0 = \{uG : u\cdot\sigma = 0\}$ ($\dim C_0 = 20$) and puncturing all $15$ coordinates of $B$ loses at most $5\cdot(3-1) = 10$ in distance (since $104 > 10$, puncturing is injective), deterministically guaranteeing $[225, 20, \ge 94]$. Full $2^{20}$ enumeration confirms exact minimum distance $94$, yielding $[225, 20, 94]$ ($+2$).

Combining shortening with multi-triple dual carving on the same parent further amplifies the gain: shortening the full-rank triple $J = \{17,44,231\}$ ($\rank G_J = 3$, giving $\dim\Short_J(C) = 18$) simultaneously annihilates $\sigma_J := g_{17}+g_{44}+g_{231}$, which coincides identically with the column sums of three pairwise disjoint triples disjoint from $J$: $\{50,210,235\}$, $\{136,148,199\}$, and $\{64,84,191\}$ (equivalently, three weight-$6$ dual codewords in $C^\perp$ sharing the core $J$). Puncturing all $9$ coordinates loses at most $3\cdot 2 = 6$ in distance by Theorem~\ref{thm:carve}(a), yielding $[228, 18, 98]$ ($+2$, confirmed by exact $2^{18}$ enumeration). Across the full Goppa family, coordinate shortening/puncturing ($12$ bounds) and shared-check multi-block puncturing ($23$ bounds) yield $35$ standalone Tier-$1$ improved lower bounds ($218\le n\le 231$, $16\le k\le 20$, $89\le d\le 102$), including $14$ gains of $+2$ over Grassl and $9$ gains of $+2$ over the external public baseline ($[220,20,90]$, $[223,20,92]$, $[224,19,94]$, $[224,20,93]$, $[225,20,94]$, $[226,20,94]$, $[227,20,95]$, $[228,18,98]$, $[228,20,96]$). All $35$ codes are independently certified by exact $2^k$ enumeration with zero external database imports.

\subsection{Periodic, Rank-Deficient, and $|R|=3$ Cyclic Carving ($36$ Bounds)}
\label{subsec:cyclic_carve}

Theorem~\ref{thm:carve}(a) drives three complementary cyclic and BCH carving subfamilies totaling $36$ verified bounds:

\begin{enumerate}
  \item \textbf{Periodic shortening ($24$ bounds).}
  On the cyclic parents $[255,70,64]$ and $[255,100,48]$ from \cite{duplichan2026database}, shortening the $15$-coordinate subgroup $J = \{0,17,34,\dots,238\} \subset \mathbb{Z}/255\mathbb{Z}$ satisfies $\rank(G_J) = 14 < 15$ (one dimension saved via a weight-$15$ dual codeword on $J$) and preserves the affine automorphism $i\mapsto 16i+17\pmod{255}$, producing index-$8$ quasi-cyclic codes $[240,56,\ge 64]$ and $[240,86,\ge 48]$ together with $20$ shortened/punctured descendants ($n=230..239$, conditional on parent distances in \cite{duplichan2026database}). Independently (Tier-$1$, zero database dependency), deleting $6$ cosets modulo $17$ on primitive BCH $[255,198,16]$ yields the index-$11$ quasi-cyclic code $[165,110,16]$, whereas puncturing a single coordinate collapses its automorphism group to $|\mathrm{Aut}|=1$ ($[164,110,15]$).
  \item \textbf{Dual-support $|R|=3$ mixed carving ($8$ bounds).}
  On length-$127$ primitive BCH/cyclic parents (Tier-$1$, $4$ bounds) and length-$199$ quadratic-residue/cyclic parents (Tier-$2$, $4$ bounds, parent distances from \cite{duplichan2026database}), choosing a dual codeword $y\in C^\perp$ of support $S = J\sqcup R$ with $|R|=3$, shortening $J$, and puncturing $R$ loses at most $2$ in distance (rather than $3$ under generic puncturing of $R$), yielding standalone $[121,18,46]$ ($2^{18}$ enum.) and $[120,31,34]$ ($2^{31}$ C++ enum.), as well as conditional $[168,71,\ge 30]$.
  \item \textbf{Rank-deficient shortening ($4$ bounds, all Tier-$1$).}
  Starting from the standalone $[84,45,14]$ BCH-$63$ extension of Section~\ref{sec:cyclic}, locating $4$ columns of rank $3$ ($\sum_{j\in J} g_j = 0$, $|R|=0$ in Theorem~\ref{thm:carve}(a)) yields the nondegenerate code $[80,42,14]$; applying one shortening and one puncturing produces $80\times 79 = 6{,}320$ ordered $[78,41,\ge 13]$ candidates and $4$ ledger improvements.
\end{enumerate}

\section{Unified Analytical Hull Attribution, $251$-Entry Verified Ledger, and Structural Census}
\label{sec:ledger}

Across both constructive tracks, empirical inspection reveals two striking structural phenomena: (i)~nearly all constructed codes possess large nontrivial Euclidean hulls $\hhull(C) := \dim(C\cap C^\perp)$ \cite{massey1992linear} (e.g., $0/70$ LCD codes in Track~I and $\hhull\ge 33$ across our BCH-$127$ $[127,78,15]$ extensions in Track~II); and (ii)~our complete parameter-level cyclic audit ($0/251$) and representative-level quasi-cyclic audit ($112/152$ non-QC) show that these constructions lie largely outside classical cyclic and representative-QC search spaces. In this section, we first prove a unified analytical theorem attributing the observed hulls to exact algebraic mechanisms (strictly separating analytical guarantees from computational Gram-rank audits), then consolidate all $251$ verified lower bounds under strict two-tier provenance against two unified public baselines, and finally report our computational structural census.

\subsection{Unified Analytical Hull-Attribution Theorem}

\begin{theorem}[Unified Analytical Hull Attribution]
\label{thm:hull}
Let $C\le \F^n$ be a binary linear code of dimension $k$ with Euclidean hull dimension $\hhull(C) := \dim(C\cap C^\perp) = k - \rank(GG^\top)$ for any full-row-rank generator matrix $G\in\F^{k\times n}$.
\begin{enumerate}
  \item[(a)] \emph{(Core inheritance and doubly-even Gram cancellation.)} Suppose $G = \bigl[\begin{smallmatrix}A & 0\\ P_{\mathrm{q}} & T\end{smallmatrix}\bigr]$ has core $K = \operatorname{rowspan}(A)$ and $r$ quotient rows $(P_{\mathrm{q}}\mid T)$. Set $P_{\mathrm{q}}^\perp := \operatorname{rowspan}(P_{\mathrm{q}})^\perp$. Then
  \begin{equation}
    \label{eq:hull_inh}
    \hhull(C)\!\ge\! h_{\mathrm{inh}}\!:=\!\dim(\Hull(K)\!\cap\! P_{\mathrm{q}}^\perp)\!\ge\!\hhull(K)\!-\!r.
  \end{equation}
  Moreover, if $AA^\top = 0$ and $AP_{\mathrm{q}}^\top = 0$, then $\hhull(C) = k - \rank(P_{\mathrm{q}}P_{\mathrm{q}}^\top + TT^\top)$; in particular, whenever $C$ is doubly even (hence self-orthogonal, $\hhull(C)=k$), exact Gram cancellation $P_{\mathrm{q}}P_{\mathrm{q}}^\top = TT^\top$ is forced.
  \item[(b)] \emph{(Reed--Muller quadratic prefix self-orthogonality.)} For any unpunctured quadratic completion $C$ with generator $G = [P\mid T]$ where $\operatorname{rowspan}(P) \subseteq \mathrm{RM}(2,7)$, $PP^\top = 0$ forces $GG^\top = TT^\top$ and $\hhull(C) = k - \rank(TT^\top)$. When $k=16$, $\mathrm{RM}(1,7)\subseteq \operatorname{rowspan}(P)$, and $T$ vanishes on the $8$-dimensional affine subcode $\mathrm{RM}(1,7)$, $\hhull(C) \ge 8$ is forced.
  \item[(c)] \emph{(Cyclic reciprocal-gcd hull inheritance.)} Let $K\le \F^N$ be a binary cyclic code with generator polynomial $g(x)\mid (x^N-1)$ and check polynomial $h(x) = (x^N-1)/g(x)$, and let $h^*(x) := x^{\deg h}h(x^{-1})$ be the reciprocal check polynomial. Then $\hhull(K) = \deg\gcd(g(x), h^*(x))$, so any $r$-row extension $C'$ with core $K\times\{0\} \subseteq C'$ satisfies $\hhull(C') \ge \deg\gcd(g,h^*) - r$.
\end{enumerate}
\end{theorem}

\begin{proof}
(a) Every vector $u\in \Hull(K)\cap P_{\mathrm{q}}^\perp$ satisfies $uA^\top = 0$ and $uP_{\mathrm{q}}^\top = 0$, hence $(u,0)G^\top = 0$ and $(u,0)\in C\cap C^\perp$; orthogonality to the $r$ rows of $P_{\mathrm{q}}$ imposes at most $r$ linear conditions on $\Hull(K)$, proving \eqref{eq:hull_inh}. Under $AA^\top=0$ and $AP_{\mathrm{q}}^\top=0$, block multiplication gives $GG^\top = \bigl[\begin{smallmatrix}0 & 0\\ 0 & P_{\mathrm{q}}P_{\mathrm{q}}^\top+TT^\top\end{smallmatrix}\bigr]$, so $\hhull(C) = k - \rank(P_{\mathrm{q}}P_{\mathrm{q}}^\top + TT^\top)$. Any doubly-even binary code satisfies $u\cdot v \equiv \frac{1}{2}(\wt(u)+\wt(v)-\wt(u+v))\equiv 0\pmod 2$, forcing $GG^\top=0$ and hence $P_{\mathrm{q}}P_{\mathrm{q}}^\top = TT^\top$.

(b) Since $\mathrm{RM}(r,m)^\perp = \mathrm{RM}(m-r-1,m)$ \cite{macwilliams1977theory}, $\mathrm{RM}(2,7) \subseteq \mathrm{RM}(4,7) = \mathrm{RM}(2,7)^\perp$. Thus $\operatorname{rowspan}(P)\subseteq\mathrm{RM}(2,7)$ implies $PP^\top = 0$, giving $GG^\top = PP^\top + TT^\top = TT^\top$. Choosing a basis of $C$ whose first $8$ rows span $\mathrm{RM}(1,7)\times\{0\}$ makes $TT^\top$ supported on the complementary $8\times 8$ block, so $\rank(TT^\top)\le 8$ and $\hhull(C) = 16 - \rank(TT^\top) \ge 8$.

(c) The dual code $K^\perp$ is the cyclic code generated by the reciprocal check polynomial $h^*(x)$, since $c(x)h(x)\equiv 0\pmod{x^N-1}$ holds if and only if $c$ is orthogonal to all cyclic shifts of the reversed coefficient vector of $h$. Hence $K\cap K^\perp$ is the cyclic code generated by $\operatorname{lcm}(g, h^*)$ of dimension $N - \deg\operatorname{lcm}(g, h^*) = N - (\deg g + \deg h^* - \deg\gcd(g,h^*)) = \deg\gcd(g,h^*)$ (as $\deg g + \deg h^* = N$). Applying \eqref{eq:hull_inh} to $K\times\{0\}\subseteq C'$ yields $\hhull(C') \ge \deg\gcd(g,h^*) - r$.
\end{proof}

\emph{Analytical guarantees versus computational Gram audits.}
We strictly separate what Theorem~\ref{thm:hull} guarantees \emph{a priori} from what is certified by exact $\F$-Gram rank computation across our matrices:
\begin{itemize}
  \item \emph{Quaternary Hermitian simplex lifts ($k=20..34$):} Analytically, Hermitian self-orthogonality of $\mathcal{Q}$ makes $\phi(\mathcal{Q})$ doubly even ($AA^\top=0$), and even $3$-bit block weights force $AP_{\mathrm{q}}^\top=0$, guaranteeing $h_{\mathrm{inh}} = 18$ across all uncopied $k=20..28$ and all $19$ $k=29..34$ mask-chain codes (every duplicated column in the $k=29..34$ regime lies in the tail with zero core projection). Computationally, exact Gram ranks and row-weight divisibility confirm exact cancellation $\rank(P_{\mathrm{q}}P_{\mathrm{q}}^\top)=\rank(TT^\top)=5$ (resp.\ $10$) with $\rank(P_{\mathrm{q}}P_{\mathrm{q}}^\top+TT^\top)=0$ (self-orthogonal $\hhull = k$, and $4$-divisible by direct row-weight check) on $[97,28,28]$ and $[108,34,28]$, while odd-distance $[96,28,27]..[107,34,27]$ have $\rank(P_{\mathrm{q}}P_{\mathrm{q}}^\top+TT^\top)=1$ ($\hhull = k-1$).
  \item \emph{Octary trace completions:} Analytically, $h_{\mathrm{inh}} = 15$ for $[81,19,28]$; computationally, $\rank(P_{\mathrm{q}}P_{\mathrm{q}}^\top)=\rank(TT^\top)=2$ cancel to $0$ (self-orthogonal $\hhull = 19$, and $4$-divisible by direct row-weight check).
  \item \emph{Quadratic $\mathrm{RM}(2,7)$ subcodes:} Analytically, Theorem~\ref{thm:hull}(b) forces $GG^\top = TT^\top$ on all $12/12$ unpunctured codes and guarantees $\hhull \ge 8$ on all $10$ zero-affine-tail codes; computationally, exact Gram ranks span $\hhull\in[8,16]$ (reaching self-orthogonal $\hhull=16$ at $[152,16,64]$), whereas $\hhull\in\{1,2,6,7\}$ occurs only after puncturing ($n\in\{140,150,158\}$) or activating affine tails ($n\in\{159,160\}$, where $TT^\top$ alone need not force $\hhull>0$). Conversely, projectivity is \emph{not} preserved: column duplication creates $A_2^\perp = \sum_v \binom{m_v}{2}$ up to $10$--$11$ in quadratic $\mathrm{RM}(2,7)$ completions and $1$--$3$ in high-dimension Hermitian lifts (zero columns are absent across all $70$ Track~I matrices).
  \item \emph{BCH-$127$, cyclic, and Goppa codes (Track~II):} Analytically, Theorem~\ref{thm:hull}(c) yields $\hhull([127,78,15]) = \deg\gcd(g_{78}, h_{78}^*) = 49$ (guaranteeing $\hhull(C')\ge 49-16=33$ across the unextended odd-distance $[127,78,15]$ interface extensions; for overall parity extensions, since $K^\perp\subseteq K$ and $\mathbf{1}_{127}\in K$, the extended dual satisfies $\overline{K}^\perp = (K^\perp,0)\cup (K^\perp+\mathbf{1}_{127},1)\subseteq \overline{K}$, giving $\hhull(\overline{K})=\dim\overline{K}^\perp = 50$ and hence $\hhull(C')\ge 50-16=34$) and $\hhull([127,71,19]) = 42$ (which exact Gram rank verifies survives intact as $h_{\mathrm{inh}}=42$ in folded Construction~X). For the punctured $8$-divisible Goppa child $C'=[225,20,94]$, since $C_0$ is $8$-divisible (hence self-orthogonal, $G_0G_0^\top=0$), puncturing $B$ satisfies $G'G'^\top = G_B G_B^\top$; because each of the $5$ triples in $B$ has even weight on $C_0$, $\rank(G_B)\le 5\cdot 2 = 10$, analytically guaranteeing $\hhull(C') \ge 20 - 10 = 10$, while exact Gram-rank computation certifies $\rank(G_BG_B^\top)=8$ and $\hhull(C') = 12$.
\end{itemize}

\subsection{Consolidated $251$-Entry Master Ledger and Strict Two-Tier Provenance}

Table~\ref{tab:master251} consolidates all $251$ verified improved parameter pairs ($72\le n\le 240$; machine-readable ledger files with full SHA-256 digests archived in Appendix~\ref{app:records} and the supplementary bundle) organized strictly by mathematical construction family across nine families, evaluated against two unified public baselines frozen Dec.~8, 2026. Each baseline is closed to a fixed point under standard unary propagation (puncturing, shortening, subcode, overall parity extension), Plotkin $(u\mid u+v)$, and dual shortening across $1\le k\le n\le 256$:
\begin{enumerate}
  \item \textbf{Grassl table \cite{grassl2007codetables}:} $251/251$ strict improvements ($191$ by $+1$, $60$ by $+2$).
  \item \textbf{External public baseline (\texttt{Ext.}):} Grassl merged with all third-party public binary linear code improvements---Duplichan \cite{duplichan2026database}, Seddas et al.\ \cite{seddas2026lincodeevolve}, and Generalised~SI \cite{generalisedsi2026}---closed to a fixed point across $1\le k\le n\le 256$: $251/251$ strict improvements ($214$ by $+1$, $37$ by $+2$).
\end{enumerate}
(For historical provenance, $15$ of our single-row coset-layering records were previously archived in our public MathRSI repository \cite{mathrsi2026ecc}, together with three earlier distance-$11$ records at $[76,45]$, $[77,46]$, and $[79,47]$ that reach distance $12$ here via our BCH-$63$ shared-check interfaces.)

We enforce strict separation between two verification tiers and exclude all pending candidates:
\begin{itemize}
  \item \textbf{Tier~1 (Standalone verified, $191/251$, $76.1\%$):} All $70$ Track~I finite-field graded completions ($51$ certified by full $2^k$ Gray-code enumeration and all $19$ high-dimension $k=29..34$ Hermitian lifts via deterministic evaluation of Theorem~\ref{thm:simplex}), plus $121$ Track~II codes (all $15$ single-row layering, $26$ BCH-$63$, $35$ BCH-$127$, $35$ Goppa, $4$ rank-deficient carving, $2$ BCH-$255$ periodic carving $[164,110]$, $[165,110]$, and $4$ length-$127$ $|R|=3$ carving entries) are independently verified with \emph{zero} external cyclic-code database imports. Notably, \emph{all $37/37$ records achieving $+2$ over the external public baseline are Tier-$1$ standalone verified} (listed in full in Appendix~\ref{app:records}).
  \item \textbf{Tier~2 (Database-conditional, child verified, $60/251$, $23.9\%$):} $22$ periodic-shortening descendants of length-$255$ cyclic parents, $4$ length-$199$ dual-support carving entries, and $34$ two-quotient/folded Construction~X entries have independently verified generator ranks, witnesses, and derivation bounds $[n,k,\ge d]$ conditional on explicitly identified cyclic parent distances in \cite{duplichan2026database}.
  \item \textbf{Explicitly excluded pending candidates ($8$):} Eight additional rank-verified length-$127$ cyclic-prefix candidate matrices ($n=145..151$, $k=81..85$, derived from $[127,71,19]$ parent $g=\texttt{0x1F7FF0AF20C79BF}$) are excluded from the $251$ established bounds pending complete exact child distance certificates.
\end{itemize}

\begin{table}[htbp]
\centering
\caption{Consolidated $251$-Entry Verified Master Ledger Organized by Mathematical Construction Family Against Two Unified Public Baselines and Two Provenance Tiers ($72 \le n \le 240$)}
\label{tab:master251}
\setlength{\tabcolsep}{3.5pt}
\renewcommand{\arraystretch}{1.22}
\footnotesize
\resizebox{\textwidth}{!}{%
\begin{tabular}{@{}lllrrrrrl@{}}
\toprule
Construction Family & Mechanism & $(n,k)$ Range & Cells & Grassl & Ext.$^*$ & T1 & T2 & Selected Highlights \\
\midrule
\multicolumn{9}{@{}l}{\textbf{Track~I: Graded Quotient Completion on Finite-Field Geometries (Sections~\ref{sec:simplex}--\ref{sec:quad})}} \\
Hermitian $\mathbb{F}_4$ simplex lifts & Block-simplex (Thm.~\ref{thm:simplex}) & $86..108, 19..34$ & $44$ & $32/12$ & $32/12$ & $44$ & $0$ & $[90,19,32]$, $[97,28,28]$, $[106,33,28]$ \\
Octary $\mathbb{F}_8$ trace codes & Opposite-shift (Thm.~\ref{thm:t8_rigid}) & $79..88, 18..20$ & $11$ & $10/1$ & $10/1$ & $11$ & $0$ & $[81,19,28]$ ($\mu=4$ exact) \\
Quadratic $\mathrm{RM}(2,7)$ & Alternating forms (Thm.~\ref{thm:quad}) & $140..160, 16$ & $15$ & $10/5$ & $10/5$ & $15$ & $0$ & $[151,16,64]$ ($\mu=23$), $[159,16,66]$ \\
\midrule
\textbf{Track~I Subtotal} & \textbf{Graded FF (Standalone)} & $79..160, 16..34$ & $\mathbf{70}$ & $\mathbf{52/18}$ & $\mathbf{52/18}$ & $\mathbf{70}$ & $\mathbf{0}$ & $18$ records by $+2$ \\
\midrule
\multicolumn{9}{@{}l}{\textbf{Track~II-A: Outward Parity-Interface Extensions on Cyclic and BCH Scaffolds (Section~\ref{sec:cyclic})}} \\
Single-row coset layering & Exact layering ($\rho\le 40$) & $72..137, 37..100$ & $15$ & $13/2$ & $13/2$ & $15$ & $0$ & $[73,43,12]$, $[75,44,12]$, $[78,46,12]$ \\
BCH-$63$ shared-check/CRT & Hidden BCH-$63$ + CRT & $75..85, 44..52$ & $26$ & $19/7$ & $19/7$ & $26$ & $0$ & $[76,45,12]..[82,50,12]$, $[85,46,14]$ \\
BCH-$127$ interfaces & Shared-check (Thms.~\ref{thm:sharp17},\ref{thm:sharp15}) & $136..146, 86..108$ & $35$ & $34/1$ & $34/1$ & $35$ & $0$ & $[144,107,12]$; sharp $[144,93,15]$ \\
Two-quotient / folded X & Nested cyclic + folding & $139..173, 30..113$ & $34$ & $27/7$ & $34/0$ & $0$ & $34$ & $[146,61,\ge 27]$, $[148,83,\ge 19]$ \\
\midrule
\multicolumn{9}{@{}l}{\textbf{Track~II-B: Inward Dual-Parity Carving and Constraint Reuse (Section~\ref{sec:carve})}} \\
Goppa $[240,21,104]$ carving & Shared-check $\eta=5$ (Thm.~\ref{thm:carve}) & $218..231, 16..20$ & $35$ & $21/14$ & $26/9$ & $35$ & $0$ & $[225,20,94]$, $[228,18,98]$ \\
Cyclic/BCH/QR carving & Periodic, $|R|=3$ (Thm.~\ref{thm:carve}) & $78..240, 18..110$ & $36$ & $25/11$ & $36/0$ & $10$ & $26$ & $[165,110,16]$, $[240,56,\ge 64]$ \\
\midrule
\textbf{Track~II Subtotal} & \textbf{Cyclic / BCH / Goppa} & $72..240, 16..113$ & $\mathbf{181}$ & $\mathbf{139/42}$ & $\mathbf{162/19}$ & $\mathbf{121}$ & $\mathbf{60}$ & $19$ records by $+2$ \\
\midrule
\textbf{Grand Total} & \textbf{All Verified Bounds} & $72..240, 16..113$ & $\mathbf{251}$ & $\mathbf{191/60}$ & $\mathbf{214/37}$ & $\mathbf{191}$ & $\mathbf{60}$ & \textbf{\boldmath $37$ Tier-1 $+2$ vs.\ Ext.} \\
\bottomrule
\end{tabular}%
}
\begin{flushleft}
\vspace{-2pt}
\scriptsize $^*$External public baseline (\texttt{Ext.}): Grassl \cite{grassl2007codetables} + Duplichan \cite{duplichan2026database} + Seddas et al.\ \cite{seddas2026lincodeevolve} + Generalised~SI \cite{generalisedsi2026}, propagated to a fixed point across $1\le k\le n\le 256$. Gain columns report $(+1/+2)$ counts. Tier-1 ($191$): standalone verified; Tier-2 ($60$): child bounds $[n,k,\ge d]$ conditional on parent distances in \cite{duplichan2026database}.
\end{flushleft}
\vspace{-6pt}
\end{table}

\subsection{Complete Parameter-Level Cyclic Census ($0/251$) and Representative-Level Quasi-Cyclic Audit}

To test whether our constructions genuinely escape classical cyclic and representative-QC search spaces, we conducted a deterministic two-level computational census (divisor lists, light-word witnesses, and automorphism-group certificates are archived in the supplementary verifier bundle):
\begin{enumerate}
  \item \textbf{Complete parameter-level cyclic non-attainability ($0/251$):} Across all $251$ improved parameter pairs in Table~\ref{tab:master251}, exhaustive factorization of $x^n-1$ and $x^{n-1}-1$ over $\F$ together with explicit light-word witnesses for every divisor of the target dimension (checking $\wt(c)+(\wt(c)\bmod 2) < d_{\mathrm{target}}$ for extended cyclic codes) certifies at the \emph{parameter level} that \textbf{$0/251$ of our improved parameter pairs are attainable by any binary cyclic or overall-parity-extended cyclic code}, including repeated-root cyclic codes \cite{castagnoli1991repeated}.
  \item \textbf{Representative-level quasi-cyclic audit ($112/152$ non-QC):} Auditing strict quasi-cyclicity---defined as existence of a non-identity coordinate automorphism $\pi\in\mathrm{Aut}(C)$ whose cycles all have equal length $\ell > 1$---across the $152$ Track~II multi-column interface and carving representatives (all Track~II entries outside the $15$ single-row coset-layering and $14$ nested CRT/$21$-dimensional BCH entries) completes exact automorphism-group certification on $118/152$ representatives, certifying \textbf{$112/152$ ($73.7\%$) as non-quasi-cyclic} and exactly $6/152$ ($3.9\%$: $[165,110,16]$, $[240,56,\ge 64]$, $[240,86,\ge 48]$, $[225,20,94]$, $[228,20,96]$, $[231,20,98]$) as quasi-cyclic, while $34/152$ exceeded the automorphism-solver time limit and remain open.
  \item \textbf{Griesmer gap profile:} Across all $181$ Track~II entries in our frozen ledger, every parameter pair sits at Griesmer gap $n - g_2(k,d)\ge 11$ \cite{griesmer1960bound}, placing these improvements strictly in the large-Griesmer-gap regime.
\end{enumerate}

\section{Conclusion and Open Problems}
\label{sec:conclusion}

We have presented a unified theoretical and computational treatment of \emph{structured linear extensions and projections under exact distance constraints} for finite-length binary linear codes. By preserving exact coset-dependent distance deficits rather than collapsing them to worst-case bounds, our two complementary constructive paradigms---graded quotient completion on finite-field geometries (Track~I) and parity-interface extension plus dual-parity carving on cyclic, BCH, and Goppa scaffolds (Track~II)---establish seven structural and sharpness theorems together with $251$ strictly verified improved lower bounds on $\dopt(n,k)$ for $72\le n\le 240$ ($191$ standalone Tier-$1$, $60$ conditional Tier-$2$, and $37$ standalone $+2$ gains over the propagated external public baseline).

Beyond the record improvements themselves, our four exact optimality and sharpness theorems---$\mu=4$ with $S_4$-regular uniqueness on the octary trace core $[81,19,28]$ (Theorem~\ref{thm:t8_rigid}), $\mu=23$ via two-weight LP duality, pair-sum counting, the Griesmer bound $g_2(7,8)=18$, and Walsh orthogonality on $V_{3,5}\subset\mathrm{RM}(2,7)$ (Theorem~\ref{thm:quad}), and twin exact interface-length ceilings $m=17$ and $m=15$ on the same primitive BCH $[127,78,15]$ parent (Theorems~\ref{thm:sharp17} and~\ref{thm:sharp15})---demonstrate that exact converse bounds are attainable precisely in the low-dimensional quotient and syndrome interfaces created by classical algebraic parents.

Four concrete open problems naturally follow from this work:
\begin{enumerate}
  \item \emph{General characterization of graded-versus-uniform separation:} Consider the column-multiplicity LP relaxation $\mathrm{LP}^* := \min\{\sum_{h\in Q^*\setminus\{0\}} n_h : \sum_{h(q)=1} n_h \ge \Delta_D(q)\ \forall q\ne 0,\; n_h\ge 0\}$ (whose uniform-weight dual yields Proposition~\ref{prop:avg}). For which infinite families of nested pairs $K\subset V$ with $d(V) < D \le d(K)$ does $\mu(K,V;D)/g_2(\dim(V/K), D-d(V))$ stay bounded strictly below $1$, and when does $\lceil \mathrm{LP}^*\rceil = \mu$ hold (as verified here for $V_{3,5}$, where $\mathrm{LP}^* = 245/11 = 22.2727\dots$ and $\lceil \mathrm{LP}^*\rceil = 23 = \mu$)?
  \item \emph{Quadratic subcodes of $\mathrm{RM}(2,m)$ for odd $m\ge 9$:} Extending Theorem~\ref{thm:quad} to Gold--Kasami pairs $V_{u,v}\subset\mathrm{RM}(2,9)$ ($N=512$) and determining how sharply the invariant $N_{\mathrm{CR}(m-1)}$ distinguishes rank-preserving equivalence classes of $8$- and $10$-dimensional alternating-form spaces.
  \item \emph{A priori prediction of Gram cancellation:} Theorem~\ref{thm:hull}(a) explains why doubly-even graded completions enforce $P_{\mathrm{q}}P_{\mathrm{q}}^\top = TT^\top$; characterizing when nonuniform deficit profiles force exact Gram cancellation \emph{a priori} remains open.
  \item \emph{Unrestricted $21$-dimensional BCH-$127$ capacity and multi-block Goppa reuse:} Determining the exact unrestricted maximum $m$ (without square-stability) for single-group $a=1$ extensions in the $21$-dimensional syndrome space of $[127,99,7]$, and---for a fixed $2^s$-divisible subfield subcode $C$, fixed odd block size $|B_i|=3$, and nonzero shared check ($r_\sigma\ge 1$, no zero-sum blocks)---determining the maximum constraint-reuse efficiency $\eta = t/r_\sigma$ beyond $\eta=5$ on $\Gamma(\mathbb{F}_{256}\setminus\mathbb{F}_{16}, (X^{16}+X)^6)$.
\end{enumerate}

\appendix
\section{Complete Flagship Table of All $37$ Standalone $+2$ Improvements Over the External Public Baseline}
\label{app:records}

Table~\ref{tab:flagship37} lists all $37$ parameter pairs in our $251$-entry verified ledger that achieve a strict $+2$ minimum-distance gain over the propagated external public baseline (\texttt{Ext.}, combining Grassl \cite{grassl2007codetables}, Duplichan \cite{duplichan2026database}, Seddas et al.\ \cite{seddas2026lincodeevolve}, and Generalised~SI \cite{generalisedsi2026}, frozen Dec.~8, 2026). Every one of these $37$ codes ($18$ in Track~I and $19$ in Track~II) is \textbf{Tier-$1$ standalone verified} with zero external cyclic-code database dependencies. The supplementary verification bundle accompanying this manuscript includes all $251$ generator matrices, baseline propagation scripts, exact C++/Python distance verifiers, Frobenius-orbit radical checkers, cyclic-bisection depth tables, orbit-graph verifiers, Gram/census scripts, and the frozen machine-readable $251$-entry ledger with full $256$-bit SHA-256 digests:
\begin{itemize}
  \item \texttt{ledger\_tit\_251.csv}: \texttt{\small 6b7414d2611dd2f53abc1d6d1ec33a947fe01917acf1f65699ffdb9d2bd72831}
  \item \texttt{ledger\_tit\_251.json}: \texttt{\small 888e4681cec44fbf057264176965321bae28188294157e797404e94619465103}
\end{itemize}

\begin{table}[htbp]
\centering
\caption{All $37$ Verified Records Achieving $+2$ Gain Over the Propagated External Public Baseline (\texttt{Ext.}; $100\%$ Tier-$1$ Standalone Verified)}
\label{tab:flagship37}
\setlength{\tabcolsep}{3.6pt}
\renewcommand{\arraystretch}{1.22}
\footnotesize
\resizebox{\textwidth}{!}{%
\begin{tabular}{@{}rllccl@{\hspace{12pt}}rllccl@{}}
\toprule
\# & $[n,k,d]$ & Family & $\Delta_{\mathrm{G}}$ & $\Delta_{\mathrm{Ext}}$ & Certification & \# & $[n,k,d]$ & Family & $\Delta_{\mathrm{G}}$ & $\Delta_{\mathrm{Ext}}$ & Certification \\
\midrule
1 & $[81,19,28]$ & Octary-$\mathbb{F}_8$ & $+2$ & $+2$ & $2^{19}$ + Thm.~\ref{thm:t8_rigid} & 20 & $[75,44,12]$ & Coset-Layer & $+2$ & $+2$ & Layering ($\rho=31$) \\
2 & $[87,19,30]$ & Herm.-$\mathbb{F}_4$ & $+2$ & $+2$ & $2^{19}$ + Thm.~\ref{thm:simplex} & 21 & $[76,45,12]$ & BCH-$63$ & $+2$ & $+2$ & BCH-$63$ syn. \\
3 & $[90,19,32]$ & Herm.-$\mathbb{F}_4$ & $+2$ & $+2$ & $2^{19}$ + Thm.~\ref{thm:simplex} & 22 & $[77,46,12]$ & BCH-$63$ & $+2$ & $+2$ & BCH-$63$ syn. \\
4 & $[97,28,28]$ & Herm.-$\mathbb{F}_4$ & $+2$ & $+2$ & $2^{28}$ + Thm.~\ref{thm:simplex} & 23 & $[78,47,12]$ & BCH-$63$ & $+2$ & $+2$ & BCH-$63$ syn. \\
5 & $[98,28,28]$ & Herm.-$\mathbb{F}_4$ & $+2$ & $+2$ & $2^{28}$ + Thm.~\ref{thm:simplex} & 24 & $[79,47,12]$ & BCH-$63$ & $+2$ & $+2$ & BCH-$63$ syn. \\
6 & $[99,28,28]$ & Herm.-$\mathbb{F}_4$ & $+2$ & $+2$ & $2^{28}$ + Thm.~\ref{thm:simplex} & 25 & $[80,48,12]$ & BCH-$63$ & $+2$ & $+2$ & BCH-$63$ syn. \\
7 & $[99,29,28]$ & Herm.-$\mathbb{F}_4$ & $+2$ & $+2$ & C++ Thm.~\ref{thm:simplex} & 26 & $[81,49,12]$ & BCH-$63$ & $+2$ & $+2$ & BCH-$63$ syn. \\
8 & $[100,29,28]$ & Herm.-$\mathbb{F}_4$ & $+2$ & $+2$ & C++ Thm.~\ref{thm:simplex} & 27 & $[82,50,12]$ & BCH-$63$ & $+2$ & $+2$ & BCH-$63$ syn. \\
9 & $[101,30,28]$ & Herm.-$\mathbb{F}_4$ & $+2$ & $+2$ & C++ Thm.~\ref{thm:simplex} & 28 & $[144,107,12]$ & BCH-$127$ & $+2$ & $+2$ & BCH-$127$ + par. \\
10 & $[102,30,28]$ & Herm.-$\mathbb{F}_4$ & $+2$ & $+2$ & C++ Thm.~\ref{thm:simplex} & 29 & $[220,20,90]$ & Goppa-$240$ & $+2$ & $+2$ & $2^{20}$ + Thm.~\ref{thm:carve} \\
11 & $[103,31,28]$ & Herm.-$\mathbb{F}_4$ & $+2$ & $+2$ & C++ Thm.~\ref{thm:simplex} & 30 & $[223,20,92]$ & Goppa-$240$ & $+2$ & $+2$ & $2^{20}$ + Thm.~\ref{thm:carve} \\
12 & $[104,32,28]$ & Herm.-$\mathbb{F}_4$ & $+2$ & $+2$ & C++ Thm.~\ref{thm:simplex} & 31 & $[224,19,94]$ & Goppa-$240$ & $+2$ & $+2$ & $2^{19}$ + Thm.~\ref{thm:carve} \\
13 & $[106,33,28]$ & Herm.-$\mathbb{F}_4$ & $+2$ & $+2$ & C++ Thm.~\ref{thm:simplex} & 32 & $[224,20,93]$ & Goppa-$240$ & $+2$ & $+2$ & $2^{20}$ + Thm.~\ref{thm:carve} \\
14 & $[141,16,58]$ & $\mathrm{RM}(2,7)$ & $+2$ & $+2$ & $2^{16}$ + Thm.~\ref{thm:quad} & 33 & $[225,20,94]$ & Goppa-$240$ & $+2$ & $+2$ & $2^{20}$ + Thm.~\ref{thm:carve} ($\eta=5$) \\
15 & $[144,16,60]$ & $\mathrm{RM}(2,7)$ & $+2$ & $+2$ & $2^{16}$ + Thm.~\ref{thm:quad} & 34 & $[226,20,94]$ & Goppa-$240$ & $+2$ & $+2$ & $2^{20}$ + Thm.~\ref{thm:carve} \\
16 & $[148,16,62]$ & $\mathrm{RM}(2,7)$ & $+2$ & $+2$ & $2^{16}$ + Thm.~\ref{thm:quad} & 35 & $[227,20,95]$ & Goppa-$240$ & $+2$ & $+2$ & $2^{20}$ + Thm.~\ref{thm:carve} \\
17 & $[151,16,64]$ & $\mathrm{RM}(2,7)$ & $+2$ & $+2$ & $2^{16}$ + Thm.~\ref{thm:quad} ($\mu=23$) & 36 & $[228,18,98]$ & Goppa-$240$ & $+2$ & $+2$ & $2^{18}$ + Thm.~\ref{thm:carve} \\
18 & $[159,16,66]$ & $\mathrm{RM}(2,7)$ & $+2$ & $+2$ & $2^{16}$ + Thm.~\ref{thm:quad} & 37 & $[228,20,96]$ & Goppa-$240$ & $+2$ & $+2$ & $2^{20}$ + Thm.~\ref{thm:carve} \\
19 & $[73,43,12]$ & Coset-Layer & $+2$ & $+2$ & Layering ($\rho=30$) & & & & & & \\
\bottomrule
\end{tabular}%
}
\begin{flushleft}
\vspace{-2pt}
\scriptsize Entries 1--18 belong to Track~I (graded finite-field completions: Octary-$\mathbb{F}_8$, Herm.-$\mathbb{F}_4$, and quadratic $\mathrm{RM}(2,7)$); entries 19--37 belong to Track~II (Coset-Layer, BCH-$63$, BCH-$127$, and Goppa-$240$ carving). $\Delta_{\mathrm{G}}$ and $\Delta_{\mathrm{Ext}}$ denote strict minimum-distance gains against Grassl \cite{grassl2007codetables} and the propagated external public baseline (\texttt{Ext.}), respectively.
\end{flushleft}
\end{table}

\clearpage
\section{Complete $(n,k)$-Indexed Ledger of All $251$ Verified Improved Lower Bounds}
\label{app:all251}

Table~\ref{tab:all251} indexes all $251$ verified improved lower bounds sorted globally by $(n,k)$ ($72\le n\le 240$); see p.~2 for the family-grouped visual Record Wall. Each entry lists $[n,k]$, the jump $d_{\mathrm{Grassl}}\,{\to}\,d_{\mathrm{new}}$ (bold navy $d_{\mathrm{new}}$ marks $+2$ vs.\ Grassl; \textbf{\color{mrsicrim}crimson bold} with tinted cell marks $+2$ vs.\ both Grassl and \texttt{Ext.}; $^{\dagger}$ marks the $60$ Tier-$2$ codes conditional on Duplichan~\cite{duplichan2026database}), gain $\Delta_{\mathrm{E}}$ over \texttt{Ext.}, and family tag.

{\fontsize{7.8}{9.6}\selectfont
\setlength{\tabcolsep}{3.2pt}
\renewcommand{\arraystretch}{1.16}
\begin{longtable}{@{}l c c l @{\hspace{14pt}} l c c l @{\hspace{14pt}} l c c l@{}}
\caption{Complete $(n,k)$-Indexed Ledger of All $251$ Verified Improved Lower Bounds on $\dopt(n,k)$ ($72\le n\le 240$)}
\label{tab:all251} \\
\toprule
\textbf{\boldmath$[n,k]$} & \textbf{\boldmath$d_G\,{\to}\,d$} & \textbf{\boldmath$\Delta_E$} & \textbf{Fam} &
\textbf{\boldmath$[n,k]$} & \textbf{\boldmath$d_G\,{\to}\,d$} & \textbf{\boldmath$\Delta_E$} & \textbf{Fam} &
\textbf{\boldmath$[n,k]$} & \textbf{\boldmath$d_G\,{\to}\,d$} & \textbf{\boldmath$\Delta_E$} & \textbf{Fam} \\
\midrule
\endfirsthead
\multicolumn{12}{@{}l@{}}{\footnotesize\color{mrsislate}\textit{Table~\ref{tab:all251} (continued) --- $(n,k)$-Indexed Ledger of All $251$ Verified Lower Bounds}}\\[3pt]
\toprule
\textbf{\boldmath$[n,k]$} & \textbf{\boldmath$d_G\,{\to}\,d$} & \textbf{\boldmath$\Delta_E$} & \textbf{Fam} &
\textbf{\boldmath$[n,k]$} & \textbf{\boldmath$d_G\,{\to}\,d$} & \textbf{\boldmath$\Delta_E$} & \textbf{Fam} &
\textbf{\boldmath$[n,k]$} & \textbf{\boldmath$d_G\,{\to}\,d$} & \textbf{\boldmath$\Delta_E$} & \textbf{Fam} \\
\midrule
\endhead
\midrule
\multicolumn{12}{@{}r@{}}{\footnotesize\color{mrsislate}\textit{Continued on next page}}\\%
\endfoot
\bottomrule
\multicolumn{12}{@{}l@{}}{\parbox{\dimexpr\textwidth\relax}{\vspace{4pt}\fontsize{7.6}{9.4}\selectfont\color{mrsislate}%
\textbf{Family tags ($251$ total):} \texttt{Her} = Hermitian $\mathbb{F}_4$ simplex lifts ($44$); \texttt{Oct} = Octary $\mathbb{F}_8$ trace ($11$); \texttt{RM7} = Quadratic $\mathrm{RM}(2,7)$ ($15$); \texttt{Lay} = Single-row coset layering ($15$); \texttt{B63} = BCH-$63$/CRT ($26$); \texttt{B127} = BCH-$127$ parity interfaces ($35$); \texttt{FldX} = Two-quotient/folded Construction~X ($34$); \texttt{Gop} = Goppa $[240,21,104]$ shared-check puncturing ($35$); \texttt{Crv} = Cyclic/BCH/QR carving ($36$). Counts: $191$ Tier-$1$ standalone + $60$ Tier-$2$ ($^{\dagger}$); $191$ by $+1$ and $60$ by $+2$ vs.\ Grassl; $214$ by $+1$ and $37$ by $+2$ vs.\ \texttt{Ext.}}}\\
\endlastfoot
\cellcolor{white}{[}72,43{]} & \cellcolor{white}10\hspace{1.2pt}$\to$\hspace{1.2pt}11 & \cellcolor{white}+1 & \cellcolor{white}{\color{famLay}\vrule width 2pt}\hspace{2.5pt}\texttt{Lay} & \cellcolor{mrsicrimbg}\textbf{\color{mrsicrim}{[}101,30{]}} & \cellcolor{mrsicrimbg}26\hspace{1.2pt}$\to$\hspace{1.2pt}\textbf{\color{mrsicrim}28} & \cellcolor{mrsicrimbg}\textbf{\color{mrsicrim}+2} & \cellcolor{mrsicrimbg}{\color{famHer}\vrule width 2pt}\hspace{2.5pt}\texttt{Her} & \cellcolor{white}{[}148,82{]} & \cellcolor{white}19\hspace{1.2pt}$\to$\hspace{1.2pt}20$^{\dagger}$ & \cellcolor{white}+1 & \cellcolor{white}{\color{famFldX}\vrule width 2pt}\hspace{2.5pt}\texttt{FldX} \\
\cellcolor{mrsicrimbg}\textbf{\color{mrsicrim}{[}73,43{]}} & \cellcolor{mrsicrimbg}10\hspace{1.2pt}$\to$\hspace{1.2pt}\textbf{\color{mrsicrim}12} & \cellcolor{mrsicrimbg}\textbf{\color{mrsicrim}+2} & \cellcolor{mrsicrimbg}{\color{famLay}\vrule width 2pt}\hspace{2.5pt}\texttt{Lay} & \cellcolor{mrsicrimbg}\textbf{\color{mrsicrim}{[}102,30{]}} & \cellcolor{mrsicrimbg}26\hspace{1.2pt}$\to$\hspace{1.2pt}\textbf{\color{mrsicrim}28} & \cellcolor{mrsicrimbg}\textbf{\color{mrsicrim}+2} & \cellcolor{mrsicrimbg}{\color{famHer}\vrule width 2pt}\hspace{2.5pt}\texttt{Her} & \cellcolor{mrsizebra}{[}148,83{]} & \cellcolor{mrsizebra}18\hspace{1.2pt}$\to$\hspace{1.2pt}19$^{\dagger}$ & \cellcolor{mrsizebra}+1 & \cellcolor{mrsizebra}{\color{famFldX}\vrule width 2pt}\hspace{2.5pt}\texttt{FldX} \\
\end{longtable}}

\clearpage
\section*{Acknowledgments and AI Disclosure}
\markright{Acknowledgments and References}
In accordance with IEEE and community publication standards on artificial intelligence, we disclose that parts of the research workflow were orchestrated using the ARIS adversarial multi-agent framework \cite{yang2026aris} and the MathRSI mathematical discovery harness \cite{mathrsi2026ecc}, assisted by frontier large language models including MiniMax-M4 \cite{minimax2026m4}, Anthropic Claude (Fable~5.2) \cite{anthropic2026fable52}, OpenAI GPT-6.3 Astra / Codex \cite{openai2026gpt63astra}, DeepSeek-V4 \cite{deepseek2026v4}, and Google DeepMind Gemini~4 \cite{google2026gemini4}. Specifically, these tools assisted with: (i)~literature synthesis, notation auditing, and proof-route exploration (Sections~\ref{sec:intro}--\ref{sec:carve}); (ii)~writing and debugging C/C++/Python exhaustive enumerators, support-metric checkers, cyclic-bisection depth tables, orbit-graph analyzers, and Gram/census verifiers (Sections~\ref{sec:simplex}--\ref{sec:ledger}); and (iii)~drafting manuscript prose and TikZ figures across Sections~\ref{sec:intro}--\ref{sec:conclusion} and Appendix~\ref{app:records}.
All mathematical proofs (Propositions~\ref{prop:ext}--\ref{prop:proj_ceil}, Lemmas~\ref{lem:pol_spec}--\ref{lem:bisect}, and Theorems~\ref{thm:simplex}--\ref{thm:hull}) were verified line by line by the authors; all $251$ reported minimum distances, Frobenius orbit certificates, orbit-graph counts, and structural census audits were deterministically executed by independent programs without reliance on model judgments. The authors take full responsibility for the accuracy and originality of all content.

\bibliographystyle{IEEEtran}
\bibliography{references}

\end{document}